\documentclass[superscriptaddress,amsmath,amssymb,aps,prb,reprint,floatfix]{revtex4-2}

\usepackage[english]{babel}
\usepackage{graphicx} 
\usepackage{dcolumn}  
\usepackage{multirow} 
\usepackage{bm}       
\usepackage{braket}
\usepackage{siunitx}
\usepackage[version=3]{mhchem}
\usepackage[dvipsnames]{xcolor}
\usepackage[normalem]{ulem}
\usepackage[colorlinks=true,urlcolor=magenta,linkcolor=cyan,citecolor=magenta]{hyperref}

\graphicspath{{figures/}}

\newcommand{\mr}[1]{\mathrm{#1}} 
\newcommand{\p}{^\prime} 
\newcommand{\pp}{^{\prime\prime}} 
\newcommand{\im}{i} 
\newcommand{\vv}[1]{{\texorpdfstring{\bm{#1}}{#1}}} 

\newcommand{\expr}[1]{e^{#1}}
\newcommand{\expi}[1]{e^{\im\, #1}}
\newcommand{\expii}[1]{e^{-\im\, #1}}

\newcommand{\uproman}[1]{\uppercase\expandafter{\romannumeral#1}}

\begin{document}

\title{Efficient Wannier interpolation for transition metal dichalcogenide homobilayers over a wide range of twist angles}

\author{Ruven Hübner}
\affiliation{Institute for Physics, Faculty V, Carl von Ossietzky University Oldenburg, 26129 Oldenburg, Germany}

\author{Matthias Florian}
\affiliation{Department of Electrical Engineering and Computer Science, University of Michigan, Ann Arbor, MI, USA}

\author{Alexander Steinhoff}
\affiliation{Institute for Physics, Faculty V, Carl von Ossietzky University Oldenburg, 26129 Oldenburg, Germany}

\begin{abstract}
The rich moiré physics emerging in twisted bilayer transition metal dichalcogenides is usually approached computationally, with few tight-binding-based exceptions, either in the continuum limit valid for small twist angles or by using density functional theory (DFT) for the entire moiré supercell. Here, we bridge these two extreme cases by combining Wannier interpolation between a few DFT calculations for high-symmetry stackings with a systematic truncation scheme for interlayer coupling in reciprocal space. In this way, we not only find a compromise between predictive power and computational effort, but also provide physical insight into moiré effects in terms of on- and off-site hopping between mini-Brillouin zones (mBZs) in the extended zone scheme. We apply our method to the prototypical bilayer \ce{MoSe2} from large twist angles towards the limit of the untwisted bilayer, highlighting the role of effective band structures in the original monolayer Brillouin zones (BZs). For large angles, we find nontrivial moiré-induced hybridization effects at specific effective momenta, which can be understood geometrically in the extended zone scheme. For small angles, we demonstrate that the emergence and structure of minibands around the Q- and $\Gamma$-points can be well described even in the absence of reconstruction effects by including first-order relaxation effects of the interlayer distance.
\end{abstract}

\maketitle

\section{Introduction}

Van der Waals (vdW) heterostructures of twisted or lattice-mismatched transition metal dichalcogenide (TMD) layers exhibiting laterally modulated electronic and excitonic moiré potentials~\cite{PhysRevLett.118.147401,yu2017moire, tong_topological_2017, wu2018hubbard, wu2018theory} have emerged in recent years as a versatile platform for studies of many-particle and correlated electron phenomena~\cite{li_imaging_2021,zhou_bilayer_2021,kennes_moire_2021,wilson_excitons_2021,qi_competition_2026}. The latter originate from carrier localization due to flat bands of moiré superlattices, with recent examples including Hubbard model physics~\cite{wu2018hubbard,pan_quantum_2020,tang_simulation_2020,gotting_moire-bose-hubbard_2022,morales-duran_nonlocal_2022,gao_excitonic_2024,schutte_effective_2026}, correlation-induced magnetism~\cite{tang_simulation_2020}, Mott insulating states~\cite{regan_mott_2020,wang_correlated_2020,shimazaki_strongly_2020,gao_excitonic_2024,fowler-gerace_transport_2024}, quantum anomalous Hall effect~\cite{li_continuous_2021}, and generalized Wigner crystals~\cite{zhou_bilayer_2021,regan_mott_2020}.
\\
\\To describe the electronic properties of twisted vdW bilayers, the methodological approaches can be broadly classified into two limiting cases. On the one hand, there is the possibility to perform density functional theory (DFT)~\cite{li2021imaging,venkateswarlu2020electronic,xian2021realization,geng2020angle,PhysRevLett.121.266401} or density functional tight binding (DFTB)~\cite{ARNOLD202496} calculations for the whole supercell defined by the long-range moiré periodicity.
While this approach is, in principle, the most accurate to date, it has the drawback to scale very badly with the size of the supercell. This drawback becomes particularly evident in the poorly behaved untwisted limit: As the twist angle approaches zero, the supercell size diverges and the corresponding mBZ in reciprocal space shrinks to a single point, even though from a physical perspective this limit should correspond to an untwisted bilayer---a system that is well understood and requires only modest computational effort. On the other hand, we can start explicitly with the band structure of a bilayer in the limit of vanishing twist angle, which, in addition to the original crystal momentum $\bm{k}$, is also taken to be approximately diagonal in the continuous real-space coordinate $\bm{r}$, specifying the relative position within the (diverging) supercell.
Within such a continuum model, one considers position-dependent band structures, typically evaluated at a single $\bm{k}$-point and resulting in energy modulations of the form $\varepsilon_{\bm{k}\lambda}(\bm{r})$~\cite{wu2018theory,wu2018hubbard,brem_tunable_2020,knorr_exciton_2022,villafane2023twist,jurgens_theory_2024}.
Clearly, $\bm{k}$ and $\bm{r}$ cannot be simultaneously defined with arbitrary precision but must instead be smeared out in accordance with the uncertainty principle $\Delta r_i \Delta k_i \geq \tfrac{1}{2}$.
Assuming a well-defined crystal momentum with relatively small $\Delta k_i$, this entails a sufficiently large $\Delta r_i$. Thus, when approaching the untwisted limit, there exists a critical angle at which the size of the supercell crosses a threshold. At this point, the relative uncertainty $\Delta r_i / a_\mr{m}(\theta)$ is small enough for the relative position vector $\vv{r} / a_\mr{m}(\theta)$ to serve as a meaningful coordinate within the supercell.
\\
\\While the continuum approach is limited to small twist angles 
and even then must be applied with care, since it does not resolve the system at the atomistic level, its appeal is clear: By starting with particles that effectively experience a spatially resolved potential as they move through the supercell, we arrive at a simplified one-particle description on a smooth energy landscape that allows for a drastic reduction in the underlying basis states needed to capture the relevant moiré effects. Crucially, this moiré potential can be parametrized using only a few independent DFT calculations, each performed for an untwisted bilayer with a specific stacking. Thus, the computationally expensive part, namely the DFT calculation, is entirely decoupled from the twist angle.
\\
\\In this work, we provide a formalism for the description of both laterally shifted and twisted TMD homobilayers based on the projection of DFT results onto localized Wannier functions that combines the advantages of both of the above approaches: We retain atomistic resolution for all twist angles, while still relying purely on independent DFT calculations performed for the untwisted system. In contrast to the continuum model based on moiré potentials, we do not combine the DFT calculations at the level of eigenenergies, but at the level of hopping matrix elements. Thereby, we retain much of the microscopic details contained in the DFT Bloch functions, albeit discretized in the usual tight-binding (TB) sense through a minimal set of localized Wannier functions. 
The Wannier projection ensures DFT-level accuracy of intralayer coupling processes, while interlayer coupling effects are extracted by virtue of a Fourier interpolation between independent Wannier projections, consistent with the crystal symmetries present even in generalized (twisted) structures.
Our model has been designed to meet the following objectives:
\begin{itemize}
\item[(A)] minimalistic, easy to implement and analyze
\item[(B)] fully atomistic, applicable to all twist angles
\item[(C)] ab-initio based, no empirical fit parameters for small twist angles, minor Slater-Koster-based corrections at large twist angles
\item[(D)] accurate untwisted limit, i.e., all relevant bands (including high-lying conduction bands) must be consistent with DFT calculations across the entire (untwisted) BZ
\end{itemize}
While these model assumptions will be discussed in detail in the following section, some comments are required here. The spirit of objective (A) is to provide an easily analyzable reference model that reveals intrinsic moiré effects arising solely from the idealized geometry of twisted bilayers. It is important to develop a solid understanding of such mechanisms before addressing more intricate phenomena, such as reconstructions of the monolayer geometry, which become particularly relevant at small twist angles and (nearly) matching lattice constants of the individual monolayers~\cite{ARNOLD202496,schutte_effective_2026,nielsen2023accurate,li2024relaxation,cao2022interlayer,rupp2023imaging,zhao2023excitons,rosenberger2020twist}. Objective (D) constitutes a simple benchmark, which reveals the weakness of currently available Slater-Koster-based TB models for twisted TMD bilayers. While especially the model of Vitale et al.~\cite{vitale2021flat} has shown remarkable progress in the description of interlayer Slater-Koster (SK) parameters, it still shows drastic deviations when compared to DFT band structures for untwisted bilayers.
Around the band edge, these deviations manifest most prominently near the Q-valley of the conduction band (CB), and they become even more pronounced for high-lying CBs throughout most of the BZ. This suggests that the discrepancies could be reduced simply by enlarging the set of underlying TB parameters used to describe the individual monolayers, since this would allow for a much more accurate tuning of the energetic position of, for example, the Q-valley.
One might therefore be tempted to incorporate such improvements by restricting the Slater-Koster parametrization exclusively to the interlayer Hamiltonian, while taking the intralayer Hamiltonian directly from a Wannier projection.
This approach, however, comes with the drawback of introducing a hybrid description whose internal consistency is not controlled a priori, since it is not clear to what extent these two distinct descriptions are compatible with each other. In particular, the SK scheme relies on the assumption of atomic-like orbitals whose angular part is modeled in terms of spherical harmonics, while a Wannier projection allows for deviations from this idealized case. The ad hoc combination of both techniques can obscure band modulations, i.e., relative changes in energy across different stackings, even if the absolute band energies are improved drastically.
In this work, we retain the general TB picture while using the Wannier projection technique consistently throughout the entire model, such that the Slater-Koster scheme is not required for the calculation of electronic properties in large supercells.
The presented model becomes especially useful for the accurate description of moiré effects throughout the entire original monolayer BZs over a broad energy range, not restricted to the band edge. This is particularly important near the monolayer K-points, where stacking-dependent energy modulations are not determined exclusively by interlayer distance variations, but also by more subtle symmetry-induced effects that play an important role in accurately capturing moiré potentials~\cite{wang2017interlayer,ruiz2019interlayer}.
Consequently, current TB models for twisted bilayers focus strongly on minibands derived from the valence band (VB) maximum at the monolayer $\Gamma$-point, where the moiré potential is more comprehensively explained in terms of the spatially varying interlayer distance~\cite{vitale2021flat}.
Further recent model developments include mapped Wannier functions applied to twisted bilayer graphene~\cite{servati2023real}, an effective 3-band TB model based on the $C_3$ symmetry~\cite{crepel2024bridging}, and a TB model that similarly relies on Wannier projections but focuses on machine-learning approaches for relaxed geometries~\cite{yu2025general}.

\section{Theory}

\subsection{Model assumptions and key concepts}

\begin{figure*}[t]
\centering
\includegraphics[width=\textwidth]{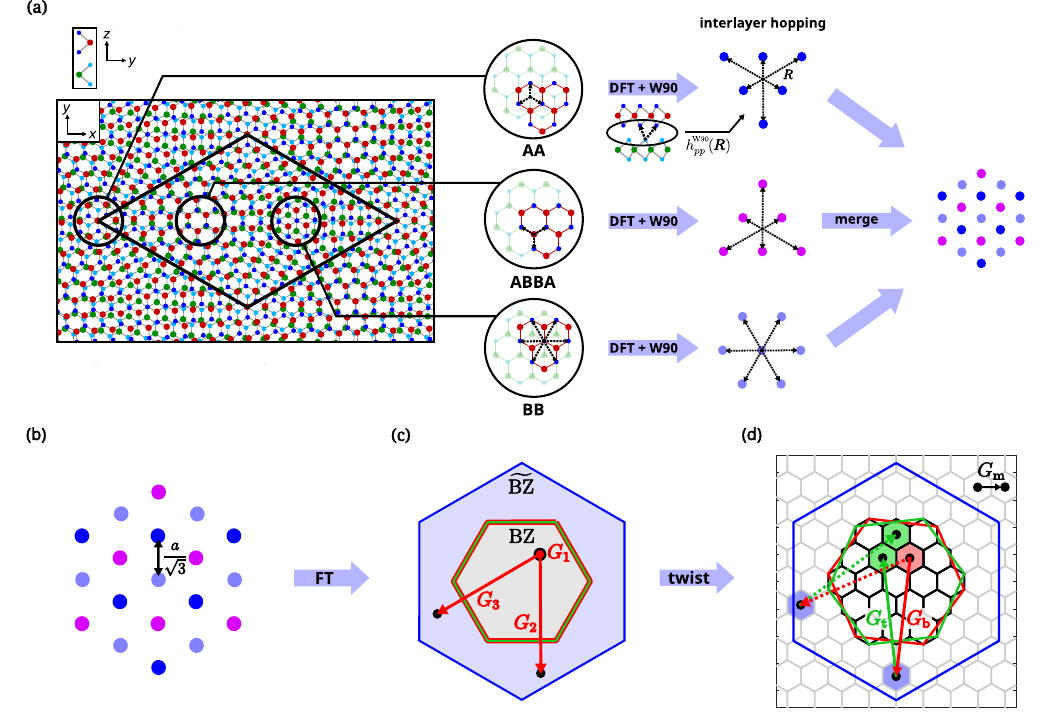}
\caption{\textbf{Schematic of the underlying building blocks of the model.}\\
Panel (a) shows the top view of a twisted TMD homobilayer in the H-type regime, with an exemplary twist angle $\theta \approx \SI{6}{\degree}$. The black parallelogram marks the supercell of the moiré lattice. The zoom-ins to the right illustrate the high-symmetry stackings realized locally within the supercell.
The configurations correspond to laterally displaced bilayers, each of which is described by an independent DFT calculation and subsequent Wannier projection using Wannier90. The projection maps DFT-based Bloch functions onto real-space interlayer hopping matrix elements, whose associated hopping vectors are characteristic of each stacking, as shown by the blue, magenta, and light-blue sublattices on the right-hand side of panel (a). For clarity, the patterns are only shown for interlayer hopping between adjacent chalcogen layers, corresponding to $p$-orbitals, in the direction $\mr{bot} \rightarrow \mr{top}$. The model itself, however, remains fully general and includes interlayer hopping between all Wannier orbitals.\\
Panel (b) shows the hexagonal lattice that results from merging the three sublattices, as indicated on the right-hand side of panel (a). Due to the merging procedure, the resulting lattice has a reduced lattice constant compared to each individual untwisted bilayer, given by $\frac{a}{\sqrt{3}}$.\\
Panel (c) shows the geometric construction of a subsequent interpolation scheme in reciprocal space via Umklapp processes by reciprocal lattice vectors $\vv{G}_i$, as physically realized by continuously shifted homobilayers. The spacing between the grid points in panel (b) leads to the enlarged $\widetilde{\mr{BZ}}$ in panel (c), which has three times the area of the monolayer BZ.\\
Panel (d) shows the generalization of this interpolation scheme to twisted homobilayers, expressed by Umklapp processes between two twisted monolayer BZs (shown as red and green hexagons), as first proposed by Koshino~\cite{koshino2015interlayer}. Due to the twist between the reciprocal lattice vectors of the top and bottom layer, denoted $\vv{G}_\mr{t}$ and $\vv{G}_\mr{b}$, respectively, the Umklapp processes of the twisted bilayer couple distinct crystal momenta of the monolayers that are separated by reciprocal moiré lattice vectors $\vv{G}_\mr{m}$. The corresponding mBZs are shown in an extended zone scheme as black hexagons.}
\label{fig:scheme}
\end{figure*}

The model objective (A) of \textit{simplicity}, as defined in the Introduction, entails a set of assumptions, which can be summarized as follows:
\begin{itemize}
\item[(\uproman{1})] fixed Wannier orbitals and idealized monolayer geometry for all twist angles, which excludes intralayer relaxation or reconstructions
\item[(\uproman{2})] simple modulation of interlayer distance within the moiré supercell: the modulation follows directly from the untwisted DFT calculations, while a simple reduction of the modulation amplitude accounts for the impact of the monolayer stiffness in small supercells
\item[(\uproman{3})] minimal amount of DFT calculations: the model relies only on the three high-symmetry stackings of an untwisted TMD bilayer for a given stacking type (R- or H-type)
\end{itemize}
These assumptions still retain a clear physical interpretation, which we briefly summarize before turning to the detailed discussion of the interpolation scheme in Sections~\ref{ssec:interpolation_scheme_1}-\ref{ssec:twisted_TB_1}.
In particular, we rely on model assumption (\uproman{1}) in order to retain the appealing connection between TB approaches and the general vision of tailoring van der Waals materials by making use of the stacking degree of freedom. A TB approach fits this vision particularly well, since expressing the electronic Hamiltonian in terms of hopping processes provides a natural way of decomposing any bilayer (or multilayer) Hamiltonian into parts describing the individual monolayers and interlayer terms that couple different monolayers.
In order to obtain accurate intralayer terms, we project the Kohn-Sham Bloch states obtained from a DFT calculation for an untwisted bilayer onto a minimal basis set of atomic orbitals---a standard procedure implemented in the Wannier90 (W90) code~\cite{pizzi_wannier90_2020}.\\
\\
As constrained by model assumption (\uproman{1}), the entire stacking dependence of the bilayer Bloch states must arise from interlayer hopping. In this respect, the TB view is helpful, since the stacking dependence translates directly into a dependence of the interlayer hopping matrix elements on the hopping vectors connecting the two atoms under consideration. The hopping vectors, in turn, depend on the stacking of the bilayer. In the general case of a twisted bilayer, this stacking dependence is highly non-trivial, since one has to consider all possible interatomic connections between atoms of the two layers that arise within a single supercell. Beyond that, they are bounded only by an upper cutoff in the interatomic distance, beyond which the hopping matrix elements are sufficiently small to be neglected.
However, even in a twisted bilayer there is further guidance for obtaining systematic access to such interlayer hoppings, which results from considering the (approximate) interatomic registry in different local regions of the supercell. As shown in the left half of Fig.~\ref{fig:scheme}(a), one finds three different local regions that exhibit approximately the three high-symmetry stackings of an untwisted bilayer in the respective stacking regime, i.e., near $0$ or $60$ degree. This property of moiré bilayers is well known and serves as the basis for deriving effective moiré potentials that can be used to calculate moiré Bloch states from a continuum rather than a microscopic perspective.\\
\\
The key idea of our model is not to consider individual valley energies for the three high-symmetry stackings, but rather the three corresponding sets of interlayer hopping vectors, as shown in the right half of Fig.~\ref{fig:scheme}(a) for the example of $pp$-hopping between adjacent chalcogen layers. They form three hexagonal sublattices that are identical up to a shift, such that they can be combined into a new hexagonal lattice with a reduced lattice constant, as illustrated in panel (b). Crucially, three independent DFT+W90 calculations for the three untwisted high-symmetry bilayers provide access to all interlayer hopping matrix elements on this new hexagonal lattice.
For instance, let us assume that we want to obtain a TB Hamiltonian for an untwisted bilayer with a generic interlayer shift, i.e., a bilayer that does not correspond to a high-symmetry stacking. In that case, we clearly need access to interlayer hopping matrix elements evaluated for hopping vectors that are again arranged on a hexagonal lattice, but now shifted such that they no longer coincide with any of the lattice points of panel (b), for which the hopping matrix elements are known at this stage. In principle, we address this issue by a discrete Fourier interpolation on the given hexagonal lattice.
However, as it turns out, a full Fourier interpolation is not required, since we can make use of the reciprocal-space formulation for interlayer hopping introduced by Koshino~\cite{koshino2015interlayer}. In this formulation, the discrete Fourier interpolation reduces to a discrete Fourier transformation that maps the original set of high-symmetry interlayer hoppings in real space onto a corresponding set of discretized points in reciprocal space, restricted to the region denoted $\widetilde{\mr{BZ}}$ in panel (c). This is highly instructive, since the Fourier-transformed hoppings can then be used directly to construct the interlayer Hamiltonian in reciprocal space by simply summing over the dominant Umklapp processes illustrated by the red arrows in panel (c).\\
\\
Furthermore, in reciprocal space, the impact of the symmetry properties of the combined set of matrix elements in panel (b) becomes more apparent. In real space, the interlayer hoppings must reflect the crystal symmetries of the high-symmetry stackings.
Similarly, in reciprocal space, such symmetries relate certain momenta within $\widetilde{\mr{BZ}}$. In contrast to real space, however, the corresponding symmetry relations in reciprocal space manifest themselves for any momentum within $\widetilde{\mr{BZ}}$, rather than only for the discrete set of points shown in panel (b).
This symmetry enforcement for arbitrary interlayer hopping momenta becomes especially useful once we turn to the description of twisted bilayers. Once again, the reciprocal-space formulation of Koshino can be maintained in the twisted case, as illustrated in panel (d). In principle, one has to evaluate Umklapp processes very similar to those already present in the untwisted case. The key difference is that the individual Umklapp processes do not simply add up in terms of a Fourier sum, but instead constitute coupling terms between different mBZs in the extended zone scheme, as discussed in more detail in Section~\ref{ssec:twisted_TB_1}. In the example illustrated in panel (d), the red moiré cell couples to two green moiré cells via two distinct Umklapp processes, which make use of interlayer hopping matrix elements evaluated within the two blue moiré cells. The discussed symmetry enforcement ensures that symmetry-related crystal momenta of the individual monolayers are coupled in a way that is consistent with the symmetry properties of the emergent moiré system.\\
\\
While model assumption (\uproman{1}) does not allow for a general account of reconstruction effects, which are present in large supercells, we note that model assumption (\uproman{2}) still allows atomic relaxation effects to manifest themselves in terms of interlayer hopping, since the associated hopping strength is drastically influenced by spatial modulations of the interlayer distance. In Section~\ref{ssec:small_twist_angles}, we provide evidence that relevant aspects of the reconstruction physics at small twist angles can indeed be captured even within model assumptions (\uproman{1}) and (\uproman{2}). Beyond that, we outline the possibility of accounting for additional intralayer reconstruction effects at the end of the manuscript, although the actual implementation of such effects is beyond the scope of this work.
In the following, we discuss our interpolation scheme in detail.

\subsection{Wannier interpolation scheme}
\label{ssec:interpolation_scheme_1}
\begin{figure*}[t]
\centering
\includegraphics[width=\textwidth]{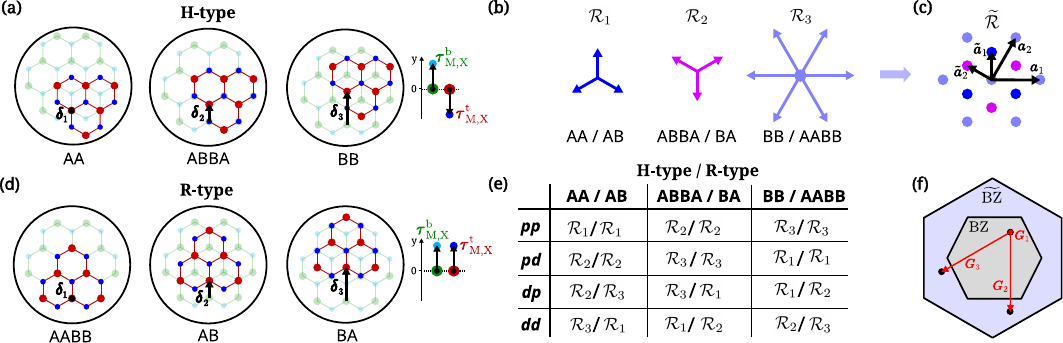}
\caption{\textbf{Illustration of the six high-symmetry stackings and their corresponding interlayer hopping vectors.}\\
Panel (a) and (d) show the three high-symmetry stackings for H- and R-type, respectively, generated by three collinear stacking vectors $\vv{\delta}_i$. Large (small) dots depict transition metal atoms (chalcogen atoms). The orientation of the atomic basis vectors $\vv{\tau}_\nu^l$ for each stacking type is shown on the right. In this convention, the transition metal atoms are located at the origin.\\
Panel (b) shows the resulting interlayer hopping vectors, exemplarily for $pp$-hopping, which yields the three sublattices $\mathcal{R}_i$. Overall, the same hopping vectors can be found for the three high-symmetry stackings in both cases, H- and R-type. The corresponding assignment of the stackings is given at the bottom of the panel, for both cases (in the format H-type/R-type).\\
Panel (e) summarizes the assignment introduced in panel (b) for all possible hopping terms, i.e., the different combinations of $p$- and $d$-orbitals.\\
Panel (c) shows the union of the three sublattices $\mathcal{R}_i$, which remains a hexagonal lattice, but with a reduced lattice constant, as can be seen from the old and new basis vectors $\vv{a}_i$ and $\vv{\tilde{a}}_i$, respectively.\\
Panel (f) shows the BZ of an untwisted bilayer, as well as the enlarged BZ ($\widetilde{\mr{BZ}}$), which corresponds to the lattice $\mathcal{\widetilde{R}}$ of panel (e) in reciprocal space.
The three reciprocal lattice vectors $\vv{G}_i$ translate a generic crystal momentum from BZ to $\widetilde{\mr{BZ}}$.}
\label{fig:merging_figure_1}
\end{figure*}\noindent
As known from the continuum model, at least for small twist angles, many electronic properties of the twisted bilayer can be traced back to those of the untwisted bilayer, which is characterized by the stacking vector $\vv{\delta}$ as illustrated in Fig.~\ref{fig:merging_figure_1}(a) and (d) for H- and R-type, respectively. Thus, before constructing the moiré Wannier model for arbitrary twist angles, we focus on the stacking dependence of the untwisted bilayer. 
\\
\\The stacking vector defines a translation between the two monolayers, starting from a reference stacking (AA for H-type, AABB for R-type), which itself is specified by the atomic basis vectors $\vv{\tau}_\alpha$, where $\alpha$ denotes atomic orbitals. 
In the following, we take into account 22 Wannier orbitals for each monolayer (d$_{z^2}$, d$_{xz}$, d$_{yz}$, d$_{x^2-y^2}$ and d$_{xy}$ for Mo and p$_x$, p$_y$ and p$_z$ for Se with spin-up and spin-down polarization, respectively).
The unit cell of an untwisted TMD bilayer contains six atoms, four of which are (generally) distinguishable by their in-plane components, which we denote as $\vv{\tau}^\mr{t}_\nu$ and $\vv{\tau}^\mr{b}_\nu$ for the top and bottom layer, respectively. The index $\nu \in \{\mr{M},\mr{X}\}$ can take two values, specifying either a transition metal atom (M) or a chalcogen atom (X). Note that the indices $\nu$ and $l$ implcitly depend on $\alpha$, such that $\vv{\tau}^l_\nu=\vv{\tau}_{\alpha}$. We choose $\vv{\tau}^l_\mr{M} = \vv{0}$ for both layers and the two remaining vectors $\vv{\tau}^l_\mr{X}$ to be anti-aligned and aligned for H- and R-type, respectively, as illustrated on the right of Fig.~\ref{fig:merging_figure_1}(a) and (d). Hence, while in both reference configurations the metal atoms are located on top of each other, H- and R-type are distinguished by the $\vv{\tau}^l_\mr{X}$. In the following, the atomic basis vectors $\vv{\tau}_\alpha$ always refer to the reference configuration, for which $\vv{\delta} = \vv{0}$. For the other configurations, we define the stacking vector to point from the bottom to the top layer, such that the general atomic basis for the top layer is given by $\vv{\tau}^\mr{t}_\nu + \vv{\delta}$, while the atomic basis of the bottom layer is directly given by $\vv{\tau}^\mr{b}_\nu$.\\
Based on model assumption (\uproman{1}), the dependence of the bilayer Hamiltonian on the stacking vector must be implemented entirely via the interlayer Hamiltonian $h^\mr{tb}_{\alpha\beta}(\vv{k},\vv{\delta})$, which describes hopping from the (Fourier-transformed) orbital $\beta$ of the bottom layer (b) to the orbital $\alpha$ of the top layer (t). Then, the total (untwisted) bilayer Hamiltonian takes the form
\begin{align}
h_\mr{bi}(\vv{k},\vv{\delta}) = 
\begin{bmatrix}
h^\mr{t}(\vv{k}) & h^\mr{tb}(\vv{k},\vv{\delta}) \\
(h^\mr{tb}(\vv{k},\vv{\delta}))^\dagger & h^\mr{b}(\vv{k})
\end{bmatrix} \,,
\label{eq:h_bi_1}
\end{align}
where the intralayer Hamiltonians $h^\mr{t}(\vv{k})$ and $h^\mr{b}(\vv{k})$ account for the on-site energies as well as the hopping within the top and bottom layers, respectively~\cite{cappelluti2013tight}. We derive these intralayer Hamiltonians directly from the corresponding intralayer hopping matrix elements. These are obtained from a DFT calculation for the untwisted bilayer followed by a Wannier projection using W90~\cite{pizzi_wannier90_2020}. Details on the DFT+W90 calculations are provided in Section~\ref{SI:DFT_W90_1} of the Appendix. The major advantage of the TB framework is that the interlayer matrix elements $h^\mr{tb}_{\alpha\beta}(\vv{k},\vv{\delta})$ become geometrically interpretable if we express them in terms of real-space hopping matrix elements $h^\mr{tb}_{\alpha\beta}(\vv{r})$, connected via the \textit{atomic} discrete Fourier transform
\begin{align}
h^\mr{tb}_{\alpha\beta}(\vv{k},\vv{\delta}) = \sum_\vv{R} h^\mr{tb}_{\alpha\beta}(\vv{R} + \vv{\delta} + \vv{\tau}_\alpha - \vv{\tau}_\beta) \, \expii{\vv{k} \cdot (\vv{R} + \vv{\delta} + \vv{\tau}_\alpha - \vv{\tau}_\beta)} \,.
\label{eq:h_inter_1}
\end{align}
The term \textit{atomic} indicates that the atomic phases $\expii{\vv{k} \cdot (\vv{\delta} + \vv{\tau}_\alpha - \vv{\tau}_\beta)}$ are included, constituting the only difference to a conventional discrete Fourier transform. Thus, for fixed $\alpha,\beta$ and $\vv{\delta}$, the matrix elements $h^\mr{tb}_{\alpha\beta}(\vv{r})$ are evaluated only for interlayer hopping vectors which we define as
\begin{align}
\vv{R}_{\alpha\beta}(\vv{\delta}) := \vv{R} + \vv{\delta} + \vv{\tau}_\alpha - \vv{\tau}_\beta \,.
\label{eq:R_inter_1}
\end{align}
We now consider homobilayers consisting of two honeycomb lattices that are shifted by one of three high-symmetry stacking vectors $\vv{\delta}_i$, as defined in Fig.~\ref{fig:merging_figure_1}(a) and (d) for H- and R-type, respectively. All possible combinations of $\alpha,\beta$ and $\vv{\delta}_i$ result in only three distinct sets of interlayer hopping vectors. For instance, these three sublattices are already exhausted when focusing, e.g., only on $pp$-hopping between adjacent chalcogen layers. They are shown in Fig.~\ref{fig:merging_figure_1}(b) by blue, magenta, and light-blue vectors, respectively. Panel (b) also introduces the notation $\mathcal{R}_i$ with $i=1,2,3$ for the three sublattices, while the corresponding stackings (AA/AB etc.), listed at the bottom of the panel, are specific to our example of $pp$-hopping.
More generally, for a continuous stacking vector $\vv{\delta}$, the interlayer hopping vectors form three sublattices $\mathcal{R}_i(\vv{\delta}) := \{\vv{R}_{\alpha\beta}(\vv{\delta})\}_{\alpha,\beta,\vv{\delta}}$ with $i \in \{1,2,3\}$ being a function of $\alpha,\beta$. In this notation, all quantities that appear as indices after the curly brackets must be held constant, while the specified sublattice is spanned by running over all $\vv{R}$. The orbital combination $(\alpha,\beta)$ determines the atomic types $\nu(\alpha)$ and $\nu(\beta)$ between which the interlayer hopping vectors must be constructed. Clearly, for a generic $\vv{\delta}$, the sublattices $\mathcal{R}_i(\vv{\delta})$ may reach points that cannot be constrained a priori. However, specifically for a high-symmetry stacking, i.e., for $\vv{\delta} = \vv{\delta}_j$, the three sublattices $\mathcal{R}_i$ are recovered, although their order, i.e., the mapping between $i$ and $j$, may be permuted depending on the specific $\vv{\delta}_j$ under consideration.
Thus, for high-symmetry stackings, a change of $\vv{\delta}_j$ can be expressed as a permutation of the sublattice index:
\begin{align}
\mathcal{R}_i(\vv{\delta}_j) = \mathcal{R}_{((i-1+j-1)\,\mr{mod}\,3)+1}(\vv{0}) =: \mathcal{R}_m \,.
\end{align}
Since $i(\alpha,\beta)$ depends on the orbitals under consideration, the final resulting sublattice index is given by a function $m(\alpha,\beta,j) \in \{1,2,3\}$.
This dependence, i.e., the corresponding sublattice for any given combination of orbitals and stacking, is summarized in Fig.~\ref{fig:merging_figure_1}(e).
Consequently, taking the union set of the three sublattices, corresponding to the three high-symmetry stackings, yields
\begin{align}
\mathcal{\widetilde{R}} := \mathcal{R}_1 \cup \mathcal{R}_2 \cup \mathcal{R}_3 \,,
\label{eq:R_union_set_1}
\end{align}
independent of the orbitals $\alpha,\beta$ under consideration. $\mathcal{\widetilde{R}}$ contains all interlayer hopping vectors $\vv{R}_{\alpha\beta}(\vv{\delta}_i)$, arising from the three high-symmetry stackings, for any combination of $\alpha,\beta$, which allows us to write $\mathcal{\widetilde{R}} = \{ \vv{R}_{\alpha\beta}(\vv{\delta}_i) \}$.
Notably, the union set $\mathcal{\widetilde{R}}$ forms itself a hexagonal lattice with a reduced lattice constant $\tilde{a} = a/\sqrt{3}$, as illustrated in Fig.~\ref{fig:merging_figure_1}(c). The new basis vectors can, for example, be chosen as $\vv{\tilde{a}}_1 = \vv{\delta}_2$ and $\vv{\tilde{a}}_2 = R_{\pi/3}\,\vv{\delta}_2$ with the rotation matrix $R_\theta$. Since $\mathcal{\widetilde{R}}$ is composed entirely of interlayer hopping vectors of the three high-symmetry stackings, we get access to all interlayer hopping matrix elements $h^\mr{tb}_{\alpha\beta}(\vv{\tilde{R}})$ with $\vv{\tilde{R}} \in \mathcal{\widetilde{R}}$ by combining the interlayer hopping matrix elements $h^\mr{tb}_{\alpha\beta}(\vv{R}_{\alpha\beta}(\vv{\delta}_i))$ for $i=1,2,3$. These matrix elements, in turn, are directly accessible via three independent DFT calculations with subsequent Wannier projections, one for each high-symmetry stacking $\vv{\delta}_i$ of the untwisted bilayer, as illustrated in Fig.~\ref{fig:scheme}(a).\\
So far, we have combined three honeycomb sublattices to form one hexagonal lattice, formally defined without any atomic basis, but instead with a reduced lattice constant. Thus, the real-space hopping matrix elements $h^\mr{tb}_{\alpha\beta}(\vv{\tilde{R}})$ can be expressed in reciprocal space by a conventional discrete Fourier transform, without explicit atomic phases as in Eq.~(\ref{eq:h_inter_1}):
\begin{align}
\tilde{h}^\mr{tb}_{\alpha\beta}(\vv{q}) = \sum_\vv{\tilde{R}} h^\mr{tb}_{\alpha\beta}(\vv{\tilde{R}}) \, \expii{\vv{q} \cdot \vv{\tilde{R}}} \,.
\label{eq:h_union_1}
\end{align}
Based on the fact that no atomic phases appear in (\ref{eq:h_union_1}) and that Wannier interpolations are commonly applied without atomic phases, since these would merely result in a trivial unitary transformation of the $\vv{k}$-diagonal Hamiltonian, one might be tempted to neglect atomic phases also for the intralayer Hamiltonians $h^\mr{t}(\vv{k})$ and $h^\mr{b}(\vv{k})$ within our model (\ref{eq:h_bi_1}). While this is possible in principle, such a convention would introduce additional atomic phases in the following analysis of the interlayer Hamiltonian that do not have any straightforward physical interpretation. Rather, they would have to be chosen carefully in order to match the atomic basis vector conventions implicit in the individual intralayer Hamiltonians, since one may choose to rotate the atomic basis vectors $\vv{\tau}_\nu^l$ within each layer by multiples of $\frac{2\pi}{3}$. Therefore, it is more convenient to include the atomic phases in the intralayer Hamiltonians from the outset. Only then can the interlayer Hamiltonian be constructed independently of the intralayer Hamiltonians. The following analysis is valid only within this gauge convention.\\
Although in Eq.~(\ref{eq:h_union_1}) we have switched to reciprocal space, the quantity $\tilde{h}^\mathrm{tb}_{\alpha\beta}(\vv{q})$ is not identical to $h^\mathrm{tb}_{\alpha\beta}(\vv{k},\vv{\delta})$ of Eq.~(\ref{eq:h_inter_1}), since the stacking vector $\vv{\delta}$ no longer appears and $\vv{q}$ is instead defined on an enlarged domain.
This domain is simply given by the enlarged BZ, denoted $\widetilde{\mr{BZ}}$ in the following, which corresponds to the reciprocal lattice $\mathcal{\widetilde{G}}$ derived from $\mathcal{\widetilde{R}}$. Both the original and the enlarged BZ are shown in Fig.~\ref{fig:merging_figure_1}(f). While $\tilde{h}^\mr{tb}_{\alpha\beta}(\vv{q})$ represents the conventional discrete Fourier transform of $h^\mr{tb}_{\alpha\beta}(\vv{\tilde{R}})$, the actual interlayer Hamiltonian $h^\mr{tb}_{\alpha\beta}(\vv{k},\vv{\delta})$ can be interpreted as a partial discrete Fourier transform, in which the stacking vector $\vv{\delta}$ is left out during the summation, since this vector is fixed by the physically realized bilayer geometry. By inserting the inverse transformation of Eq.~(\ref{eq:h_union_1}) into Eq.~(\ref{eq:h_inter_1}), we can express the interlayer Hamiltonian as
\begin{align}
h^\mathrm{tb}_{\alpha\beta}(\vv{k},\vv{\delta}) = \frac{1}{3} \sum_{\vv{G} \in \{\vv{G}_{1,2,3}\}_\vv{k}} \tilde{h}^\mr{tb}_{\alpha\beta}(\vv{k} + \vv{G}) \, \expi{\vv{G} \cdot (\vv{\delta} + \vv{\tau}_\alpha - \vv{\tau}_\beta)} \,,
\label{eq:h_inter_2}
\end{align}
where the summation runs over a subset of reciprocal lattice vectors, as explained below, and the prefactor ensures normalization.
Thus, the interlayer Hamiltonian specific to the stacking $\vv{\delta}$ can be recovered from the stacking-independent matrix elements $\tilde{h}^\mr{tb}_{\alpha\beta}(\vv{q})$ by performing the partial discrete Fourier transform directly in reciprocal space, i.e., by summing only over $\vv{G}$ within the coordinate $\vv{q} = \vv{k}+\vv{G}$ while keeping the crystal momentum $\vv{k}$ fixed.
Since, by ansatz, $\tilde{h}^\mathrm{tb}_{\alpha\beta}(\vv{q})$ contains only information about three independent high-symmetry stackings, specified by $\vv{\delta}_i$, the sum in Eq.~(\ref{eq:h_inter_2}) runs over only three reciprocal lattice vectors. They must be constructed such that $\vv{q} = \vv{k} + \vv{G}$ lies within the enlarged BZ, i.e., $\vv{q} \in \widetilde{\mr{BZ}}$. For \textit{almost all} $\vv{k}$, this condition is satisfied by only three distinct reciprocal lattice vectors $\vv{G}_i$, which are collected in the set denoted $\{\vv{G}_{1,2,3}\}_\vv{k}$ and illustrated by the red arrows in Fig.~\ref{fig:merging_figure_1}(f) for a generic $\vv{k}$-point. More than three interlayer hopping processes are found only in edge cases, i.e., when some of the constructed $\vv{q}$ lie on the edge of $\widetilde{\mr{BZ}}$. This is the case if $\vv{k}$ lies on the $\Gamma$-M high-symmetry line, in which case one generally finds four allowed hopping processes. Exactly at the $\Gamma$-point, this number increases to seven. In order not to introduce artificial discontinuities due to these edge cases, we introduce a decay function that smears out the edge of $\widetilde{\mr{BZ}}$, as explained in Section~\ref{SI:decay_function_1} of the Appendix. The key idea of our scheme is that Eq.~(\ref{eq:h_inter_2}) not only exactly reproduces the original interlayer Hamiltonian $h^\mathrm{tb}_{\alpha\beta}(\vv{k},\vv{\delta})$ for $\vv{\delta} = \vv{\delta}_i$, i.e., the three stackings for which independent DFT calculations were performed, but can be used as an interpolation. 
As long as model assumption (\uproman{1}) holds, Eq.~(\ref{eq:h_inter_2}) allows to construct the bilayer Hamiltonian in Eq.~(\ref{eq:h_bi_1}) \textit{for an arbitrary stacking vector} $\vv{\delta}$. The resulting eigenenergies $\varepsilon_{\vv{k}\lambda}(\vv{\delta})$ provide access to moiré potentials formed between arbitrary bands, with high accuracy and without requiring any fitting parameters that would otherwise be necessary in analytic models of the moiré potential, many of which originate from symmetry considerations along the lines of Ref.~\cite{wang2017interlayer}.

\subsection{R- and H-type}
\label{ssec:stacking_type_trafos_1}
The approach of the previous section to construct the Hamiltonian of an untwisted bilayer (with arbitrary stacking) by merging interlayer matrix elements of high-symmetry stacking is applicable equally well to R-type and H-type bilayers. Both cases result in the same union set $\mathcal{\widetilde{R}}$ and thus one would hope to derive (approximately) identical combined interlayer Hamiltonians for both cases. This would be true, if the three original interlayer Hamiltonians would correspond to the same interlayer distance. However, for relaxed untwisted bilayers, which are considered for the three high-symmetry stackings, this is generally not the case. Instead, there is significant modulation in the interlayer distance---an effect that is known to be responsible for much of the moiré potential, at least in TMD homobilayers~\cite{villafane2023twist}. This does not disvalidate our merging procedure of three independent interlayer Hamiltonians, but it implies a strict correlation between the stacking vector and the interlayer distance. As a result, we obtain two distinct combined interlayer Hamiltonians for R- and H-type.
Thus, in order to describe untwisted bilayers for both stacking types by one unified set of matrix elements, we have to generalize the combined interlayer matrix elements $h^\mr{tb}_{\alpha\beta}(\vv{\tilde{R}})$ of Eq.~(\ref{eq:h_union_1}) to explicitly include the interlayer distance $d$, which might be denoted as $h^\mr{tb}_{\alpha\beta}(\vv{\tilde{R}},d)$. Then, R- and H-type might be naturally reproduced by the functional dependence of the interlayer distance on the in-plane hopping vector, $d = d^S_{\alpha\beta}(\vv{\tilde{R}})$, which follows from the fact that the stacking vector $\vv{\delta}$ can be deduced from $\alpha$,$\beta$ and $\vv{\tilde{R}}$ along with the stacking type $S \in \{\mr{R},\mr{H}\}$.
While the functional dependence $d^S_{\alpha\beta}(\vv{\tilde{R}})$ is, in general, different for both stacking types, there are nevertheless many values of $\alpha$, $\beta$ and $\vv{\tilde{R}}$ which yield (approximately) identical interlayer distances for both stacking types $S$. We refer to Section~\ref{SI:h_inter_1} of the Appendix for a detailed discussion of all combinations of relevant Wannier orbitals
from a geometric perspective. As it turns out, $pp$-hopping is universal across both stacking types, i.e., the pattern $d_{pp}(\vv{\tilde{R}})$ is identical for R- and H-type. In contrast, $pd$- and $dp$-hopping is almost universal, up to symmetry transformations that have to be applied to map some hopping matrix elements from one stacking type to the other (see Appendix). Finally, $dd$-hopping contains some matrix elements which correspond to genuinely different interlayer distances $d^S_{\alpha\beta}(\vv{\tilde{R}})$ when comparing $S=\mr{R}$ and $S=\mr{H}$. However, interlayer hopping between $d$-orbitals is generally weakest due to the large out-of-plane separation, so that these matrix elements have a less pronounced effect on the electronic properties~\cite{cappelluti2013tight,roldan2014tight,fang2015tight,silva2016tight}. Hence, since there is no unique connection between stacking type and interlayer distance pattern, it is not possible to define a generalized set of combined matrix elements $h^\mr{tb}_{\alpha\beta}(\vv{\tilde{R}},d^S_{\alpha\beta}(\vv{\tilde{R}}))$ that incorporates the Wannier projections from six independent DFT calculations, i.e., three for each stacking type. Instead, for many of the dominant hopping matrix elements, one has to decide whether to incorporate the R- or H-derived data. For the untwisted bilayer this decision is rather trivial, since each stacking can be uniquely assigned to either R- or H-type.
However, once we move on to twisted bilayers, this issue becomes more severe, as one should expect a smooth transition between the two stacking regimes around a twist angle of $\SI{30}{\degree}$. If it turns out that the R- and H-derived combined interlayer Hamiltonians differ significantly, even for fixed values of $\alpha$, $\beta$, $\vv{\tilde{R}}$, and $d$, this would imply that the distinct electronic properties of both stacking types are not merely the result of spatially rearranged Wannier orbitals, but rather that the Wannier orbitals themselves change with the stacking type.
If this were the case, it would constrain the applicable twist-angle range of our model to angles near $\SI{0}{\degree}$ or $\SI{60}{\degree}$. Both of these constrained regimes would then have to be characterized by independently combined interlayer Hamiltonians, and there would be no straightforward way to extrapolate to $\sim\SI{30}{\degree}$, as orbital deformations become important in this regime, which constitutes the transition from R- to H-type. In Section~\ref{ssec:stacking_type_trafos_2}, we carry out this analysis explicitly for bilayer \ce{MoSe2} in order to show that orbital relaxations can be neglected, to a good approximation.
We do this by calculating the electronic properties of different stackings of the untwisted H-type homobilayer starting from a combined interlayer Hamiltonian derived exclusively from R-type DFT calculations. We compare the band structures predicted by our model with DFT band structures that have been calculated directly for the H-type homobilayer. The good agreement validates our procedure to combine different Wannier Hamiltonians and allows us to calculate the electronic properties of twisted bilayer \ce{MoSe2} in Sections~\ref{ssec:bands_large_twist_1} and \ref{ssec:bands_small_twist_1} for large and small twist angles, respectively. To this end, we generalize the Wannier interpolation scheme to twisted bilayers in the following.\\

\subsection{Implementation for twisted homobilayers}
\label{ssec:twisted_TB_1}
\begin{figure}[t]
\centering
\includegraphics[width=\columnwidth]{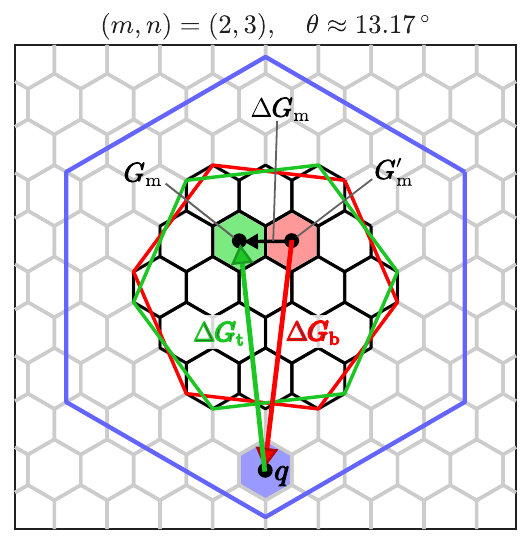}
\caption{\textbf{Illustration of interlayer moiré off-site hopping.} The red and green hexagons show the twisted BZ of the bottom and top layer, respectively. The black hexagons represent the mBZ in an extended zone scheme such that they cover the monolayer BZ, up to non-trivial edge cases. We refer to the covered region as $\mr{mBZ}_\mr{ext}$, while all mBZs outside this region are shown in light gray. The blue hexagon shows the enlarged $\widetilde{\mr{BZ}}$, which contains the accessible momenta of non-vanishing interlayer coupling within our interpolation scheme. The arrows illustrate, as an example, one moiré off-site hopping process that governs the structure of the interlayer Hamiltonian in reciprocal space. The hopping process couples two original crystal momenta $\vv{k}_\mr{m} + \vv{G}\p_\mr{m}$ and $\vv{k}_\mr{m} + \vv{G}_\mr{m}$, which are separated by $\Delta\vv{G}_\mr{m} = \Delta\vv{G}_\mr{b} + \Delta\vv{G}_\mr{t}$ and indicated by filled red and green hexagons, respectively. Since in this example we specifically consider interlayer hopping from the bottom to the top layer, the mediating interlayer hopping momentum is located at $\vv{q} = \vv{k}_\mr{m} + \vv{G}\p_\mr{m} + \Delta\vv{G}_\mr{b}$, indicated by a filled blue hexagon.}
\label{fig:hopping_scheme_1}
\end{figure}
In order to generalize the Wannier interpolation scheme to twisted homobilayers, we make use of a basis transformation introduced in Ref.~\cite{koshino2015interlayer}, which can be formally understood as two separate Fourier transformations of the real-space TB basis of the moiré supercell, each associated with one of the two layers.
This enables us to maintain the structure of the intralayer Hamiltonians of both monolayers individually, while interlayer hopping is implemented via a generalized Umklapp process that couples specific crystal momenta of the monolayers.
The moiré supercell, as shown in Fig.~\ref{fig:scheme}(a), comprises atomic sites belonging to either the top or the bottom monolayer, i.e., the atomic positions within the supercell are given by the combined set $\{\vv{R}_\mr{t} + \vv{\tau}^\mr{t}_\alpha\} \cup \{\vv{R}_\mr{b} + \vv{\tau}^\mr{b}_\alpha\}$, where $\vv{R}_l$ denotes the monolayer lattice vectors (constrained to one supercell) and $\vv{\tau}_\alpha^l$ denotes the atomic positions within each respective monolayer unit cell, which depend on the orbital type.
The two layer-dependent Fourier transformations, applied to a TB model for the supercell spanned in real space by the monolayer orbitals $\alpha$ located at the atomic positions described above, can be expressed as the unitary transformation
\begin{equation}
U_{\vv{G}_\mr{m} \vv{R}_{l(\alpha)}}^{\alpha\beta}(\vv{k}_\mr{m}) = \frac{1}{\sqrt{N}} \delta_{\alpha\beta} \, \expii{ (\vv{k}_\mr{m}+\vv{G}_\mr{m}) \cdot (\vv{R}_{l(\alpha)}+\vv{\tau}^{l(\alpha)}_\alpha) } \,.
\label{eq:unitary_moire_1}
\end{equation}
Here, $\vv{k}_\mr{m}$ is the crystal momentum of the moiré Bloch states and is constrained to the mBZ, while $N$ denotes the number of monolayer unit cells contained in one supercell. The monolayer lattice vectors and the respective atomic basis vectors are indexed by the function $l(\alpha)$, which takes the value $\mr{t}$ ($\mr{b}$) for an orbital $\alpha$ belonging to the top (bottom) layer. The unitary transformation (\ref{eq:unitary_moire_1}) maps both sets of monolayer lattice vectors onto a \textit{common} set of points in reciprocal space, i.e., $\{\vv{R}_\mr{t}\} \rightarrow \{\vv{G}_\mr{m}\}$ and $\{\vv{R}_\mr{b}\} \rightarrow \{\vv{G}_\mr{m}\}$. Here, $\vv{G}_\mr{m}$ denotes a reciprocal lattice vector of the superlattice, while the set $\{\vv{G}_\mr{m}\}$ is constrained to the monolayer BZ, as illustrated by the mBZs in Fig.~\ref{fig:hopping_scheme_1}. For the original intralayer Hamiltonians $h^l_{\alpha\beta}(\vv{k})$, this basis transformation leads to a reduced zone scheme, in which the Bloch states are labeled by $\vv{k}_\mr{m} \in \mr{mBZ}$:
\begin{equation}
h^l_{\vv{G}_\mr{m}\vv{G}_\mr{m}\p\alpha\beta}(\vv{k}_\mr{m}) = \delta_{\vv{G}_\mr{m}\vv{G}_\mr{m}\p} h^l_{\alpha\beta}(R_{-\theta_l}(\vv{k}_\mr{m}+\vv{G}_\mr{m}))\,,
\label{eq:h_intra_moire_1}
\end{equation}
where we again made use of the rotation matrix $R$ and $\theta_l$ is the twist angle of layer $l$, as specified below. Since the intralayer Hamiltonian is diagonal in $\vv{G}_\mr{m}$, each of its eigenvectors can be uniquely assigned to one specific $\vv{G}_\mr{m}$, which allows us to recover the ordinary monolayer band structure $\varepsilon_{\vv{k}_l\lambda}$ as the corresponding eigenvalues defined on $\vv{k}_l \in \mr{BZ}_l$. Here, $\mr{BZ}_l$ denotes the monolayer BZ of layer $l$ in the coordinate system of the twisted bilayer, depicted as green and red hexagons in Fig.~\ref{fig:hopping_scheme_1} for the two monolayers, respectively. For a given relative twist angle $\theta$, we introduce a symmetric twist of $\theta_\mr{t} = \frac{\theta}{2}$ and $\theta_\mr{b} = -\frac{\theta}{2}$. This convention for the twist angle applies to all layer-indexed vectors, i.e., $\vv{R}_l$, $\vv{G}_l$ and $\vv{\tau}^l_\alpha$ are generated from the corresponding monolayer-related vectors by applying $R_{\theta_l}$. We note that Eq.~(\ref{eq:h_intra_moire_1}) merely accounts for the twisted orientation of the lattice geometry, while the orbitals themselves are not rotated separately. This implies that the orbitals in the top and bottom layer are each aligned with their respective layer, so that orbitals in adjacent layers are rotated with respect to each other. Within a Slater-Koster-based TB model, one would normally compensate for this relative orientation mismatch by applying appropriate unitary rotation matrices to the intralayer Hamiltonians, such that the interlayer Hamiltonian can be constructed for orbitals that share a common alignment~\cite{cappelluti2013tight,amorim2018general}. While we keep this simple construction scheme for the interlayer Hamiltonian, we do not have a straightforward way of applying the compensating rotation discussed above to the orbitals entering the intralayer Hamiltonian in Eq.~(\ref{eq:h_intra_moire_1}), since it is not constrained by the SK scheme. Neglecting such intralayer orbital rotations becomes a very good approximation for small twist angles, while we verified that their impact remains modest even for the largest twist angle considered, $\theta \approx \SI{22}{\degree}$, which corresponds to a neglected orbital rotation in each layer of $|\theta_l| \approx \SI{11}{\degree}$.
Clearly, interlayer hopping must break the original translation symmetry of the individual monolayers and thereby couple different $\vv{G}_\mr{m}$. Indeed, the discussed basis transformation applied to the interlayer Hamiltonian yields:
\begin{equation}
h^\mr{tb}_{\vv{G}_\mr{m}\vv{G}_\mr{m}\p\alpha\beta}(\vv{k}_\mr{m}) =
\begin{cases}
\frac{1}{3} \tilde{h}^\mr{tb}_{\alpha\beta}(\vv{q})
\expii{\left( \Delta\vv{G}_\mr{t} \cdot \vv{\tau}^\mr{t}_\alpha + \Delta\vv{G}_\mr{b} \cdot \vv{\tau}^\mr{b}_\beta \right)}\,, \\
\quad \text{if}\quad \vv{q} = \vv{k}_\mr{m} + \vv{G}\p_\mr{m} + \Delta\vv{G}_\mr{b} \in \widetilde{\mr{BZ}} \\
0 \,, \quad\text{otherwise} \,.
\end{cases}
\label{eq:h_inter_moire_1}
\end{equation}
Here, we defined $\Delta\vv{G}_l \in \{\vv{G}_l\}$ as a function $\Delta\vv{G}_l(\Delta\vv{G}_\mr{m})$ with $\Delta\vv{G}_\mr{m}: = \vv{G}_\mr{m} - \vv{G}_\mr{m}\p\in \{\vv{G}_\mr{m}\}$.
It unambiguously maps any reciprocal moiré lattice vector $\vv{G}_\mr{m} \in \{\vv{G}_\mr{m}\}$ to its generating reciprocal lattice vector $\vv{G}_l$ such that $\Delta\vv{G}_\mr{t}(\vv{G}_\mr{m}) + \Delta\vv{G}_\mr{b}(\vv{G}_\mr{m}) = \vv{G}_\mr{m}$.
Fig.~\ref{fig:hopping_scheme_1} illustrates two of the three contributing interlayer hopping processes of Eq.~(\ref{eq:h_inter_moire_1}) for a fixed momentum $\vv{k}_\mr{m} + \vv{G}_\mr{m}\p$ of the bottom layer (red mBZ) coupling to two distinct momenta $\vv{k}_\mr{m} + \vv{G}_\mr{m}$ of the top layer (green mBZs). In both cases, $\Delta\vv{G}_\mr{m}$ connects nearest neighbours in the reciprocal lattice of the moiré supercell. We refer to these two hopping processes as \textit{moiré off-site hopping}. The third allowed hopping process is characterized by $\vv{G}_\mr{m}\p = \vv{G}_\mr{m}$ with trivial generating vectors of the vanishing hopping distance $\Delta\vv{G}_\mr{m} = \vv{0}$, given by $\Delta\vv{G}_l(\vv{0}) = \vv{0}$, and is not shown in the figure. We refer to this trivial hopping process as \textit{moiré on-site hopping}, since it couples only identical monolayer crystal momenta $\vv{k}_t = \vv{k}_b$. The two non-trivial vectors $\Delta\vv{G}_\mr{b}$ are shown as red arrows in Fig.~\ref{fig:hopping_scheme_1}.
Starting from $\vv{k}_\mr{m} + \vv{G}_\mr{m}\p$ these red arrows must remain inside $\widetilde{\mr{BZ}}$ to contribute according to Eq.~(\ref{eq:h_inter_moire_1}). We denote these reached points inside $\widetilde{\mr{BZ}}$ by $\vv{q} = \vv{k}_\mr{m} + \vv{G}\p_\mr{m} + \Delta\vv{G}_\mr{b}$, with the corresponding mBZ colored blue in the hopping process shown as an example in Fig.~\ref{fig:hopping_scheme_1}. The combined interlayer Hamiltonian, given by Eq.~(\ref{eq:h_union_1}), must be evaluated at these momenta $\vv{q} \in \widetilde{\mr{BZ}}$, in close analogy to the interlayer Hamiltonian (\ref{eq:h_inter_2}) of the untwisted bilayer illustrated in Fig.~\ref{fig:scheme}(c). Similarly, the phase factor in Eq.~(\ref{eq:h_inter_moire_1}) has the same origin as the phase factor in Eq.~(\ref{eq:h_inter_2}) and is important for capturing the varying stacking across the supercell. However, unlike Eq.~(\ref{eq:h_inter_2}), no stacking vector $\vv{\delta}$ enters, since all stackings can be found at different positions in the supercell. The phase factor reflects the stacking at the origin of the supercell, i.e., at $\vv{R}_\mr{t} = \vv{R}_\mr{b} = \vv{0}$, where the local stacking is given directly by $\vv{\tau}^\mr{t}_\alpha$ and $\vv{\tau}^\mr{b}_\beta$ without any additional shift. It is worth noting, that the three contributing vectors $\Delta\vv{G}_\mr{b}$ are not necessarily associated with neighboring mBZs $\vv{G}_\mr{m}$ and $\vv{G}_\mr{m}\p$. Instead, the dominant coupling of \textit{reciprocal nearest neighbors} is a property of a special group of commensurate twist angles, characterized by $|n-m| = 1$, where $n$ and $m$ denote the integers that generate any commensurate twist angle $\theta$ via~\cite{moon2013optical}
\begin{equation}
\cos\theta = \frac{1}{2} \frac{m^2 + n^2 + 4mn}{m^2 + n^2 + mn} \,.
\label{eq:com_angles_1}
\end{equation}
For larger values of $|n-m|$, one generally finds the strongest coupling between mBZs that are no direct neighbors in reciprocal space. This is a consequence of approximate translation symmetries which can be found on length scales shorter than the true supercell. Although the presented framework applies equally well to such cases, in this work we restrict our discussion to commensurate twist angles with $|n-m| = 1$.
\\
\\Furthermore, we introduce a useful approximation for the interlayer Hamiltonian Eq.~(\ref{eq:h_inter_moire_1}), in which we neglect any moiré off-site hopping, i.e., we keep only the trivial hopping process with $\Delta\vv{G}_l = \vv{0}$. In fact, one can generally expect this hopping process to exhibit the largest matrix elements, since $\tilde{h}^\mr{tb}_{\alpha\beta}(\vv{q})$ decays with increasing $|\vv{q}|$. In this approximation, which we refer to as the \textit{on-site approximation}, the diagonality in $\vv{G}_\mr{m}$ not only holds for the intralayer Hamiltonian (Eq.~(\ref{eq:h_intra_moire_1})) but also for the interlayer Hamiltonian (Eq.~(\ref{eq:h_inter_moire_1})). Consequently, there is no need to diagonalize the resulting twisted bilayer Hamiltonian in the mBZ and we might switch back to the extended zone scheme. Then, the twisted bilayer Hamiltonian maintains the same size as the Hamiltonian (\ref{eq:h_bi_1}) of the untwisted bilayer, while its structure must be adapted according to
\begin{equation}
h_\mr{bi}^{\mr{on},\theta}(\vv{k}) = 
\begin{bmatrix}
h^\mr{t}(R_{-\theta/2}\vv{k}) & \frac{1}{3} \tilde{h}^\mr{tb}(\vv{k}) \\
\frac{1}{3} \left(\tilde{h}^\mr{tb}(\vv{k})\right)^\dagger & h^\mr{b}(R_{\theta/2}\vv{k})
\end{bmatrix} \,.
\label{eq:h_on_site_1}
\end{equation}
The domain of $\vv{k}$ must be restricted in accordance with the extended zone scheme, i.e., $\vv{k} \in \mr{mBZ}_\mr{ext}$, where we define $\mr{mBZ}_\mr{ext} := \{\vv{k}_\mr{m} + \vv{G}_\mr{m} \mid \vv{k}_\mr{m} \in \mr{mBZ},\ \vv{G}_\mr{m} \in \{\vv{G}_\mr{m}\}\}$ as the region covered by the black hexagons in Fig.~\ref{fig:hopping_scheme_1}. It is important to note that the resulting band structure does not continue periodically when $\vv{k}$ leaves this domain, since the Hamiltonian (\ref{eq:h_on_site_1}) does not carry the periodicity of any one of the two individual monolayers.
\\
\\In order to construct the full moiré Hamiltonian including moiré off-site hopping, there are two natural ways to span the basis. The straightforward approach corresponds to a perspective of coupled monolayers. In this view, we construct the Hamiltonian matrix in terms of intra- and interlayer blocks, given by Eq.~(\ref{eq:h_intra_moire_1}) and Eq.~(\ref{eq:h_inter_moire_1}), respectively. Each block is associated with two layer indices $l,l\p \in \{\mr{t},\mr{b}\}$ and two vectors $\vv{G}_\mr{m},\vv{G}_\mr{m}\p \in \{\vv{G}_\mr{m}\}$. The block itself is spanned by orbitals $\alpha \in \{\alpha\}_\mr{l}$ and $\beta \in \{\beta\}_\mr{l\p}$, where, e.g., the set $\{\alpha\}_\mr{l}$ contains only the Wannier orbitals of layer $l$ (22 Wannier orbitals, since we include spin). The alternative approach corresponds to the coupling of Bloch states from the on-site approximation. In this view, the Hamiltonian matrix is built from blocks of the form (\ref{eq:h_on_site_1}), evaluated at different momenta $\vv{k} = \vv{k}_\mr{m} + \vv{G}_\mr{m}$. The advantage of this approach is that the layer index is already absorbed into the definition of the individual blocks, and the block arrangement itself can be fully specified by iterating merely over $\vv{G}_\mr{m},\vv{G}_\mr{m}\p$:
\begin{equation}
\begin{aligned}
h^{\mr{m},\theta}_{\vv{G}_\mr{m} \vv{G}_\mr{m}\p}(\vv{k}_\mr{m}) 
&=\delta_{\vv{G}_\mr{m} \vv{G}_\mr{m}\p} h_\mr{bi}^{\mr{on},\theta}(\vv{k}_\mr{m}+\vv{G}_\mr{m})\\
&\quad+ h^{\mr{tb},\mr{off}}_{\vv{G}_\mr{m} \vv{G}_\mr{m}\p}(\vv{k}_\mr{m})
+ \left( h^{\mr{tb},\mr{off}}_{\vv{G}_\mr{m} \vv{G}_\mr{m}\p}(\vv{k}_\mr{m}) \right)^\dagger \,.
\end{aligned}
\label{eq:hamiltonian_blocks}
\end{equation}
For clarity, we have omitted the orbital indices $\alpha,\beta$, which span each individual $44\times 44$ block. The quantity $h^{\mr{tb},\mr{off}}_{\vv{G}_\mr{m} \vv{G}_\mr{m}\p}(\vv{k}_\mr{m})$ can be assigned to moiré off-site hopping and is defined analogously to Eq.~(\ref{eq:h_inter_moire_1}) if we restrict the contributing matrix elements, characterized by $\vv{q} = \vv{k}_\mr{m} + \vv{G}\p_\mr{m} + \Delta\vv{G}_\mr{b}$, exclusively to $\vv{q} \in \widetilde{\mr{BZ}} \setminus \mr{mBZ}_\mr{ext}$, such that moiré on-site hopping is excluded. As previously discussed, given the restriction $|n-m| = 1$, the moiré off-site hopping structure is particularly simple in the sense that only directly neighboring momenta $\vv{G}_\mr{m}$ (restricted to the grid $\{\vv{G}_\mr{m}\}$) are allowed to couple. This gives rise to a banded structure of the matrix $h^{\mr{m},\theta}_{\vv{G}_\mr{m} \vv{G}_\mr{m}\p}(\vv{k}_\mr{m})$ and motivates a truncation scheme in which we restrict the momentum basis $\{\vv{G}_\mr{m}\}$ to a local region within the twisted monolayer BZ --- an approach that becomes especially useful for small twist angles, where the original set $\{\vv{G}_\mr{m}\}$ becomes very large.
To do so, we might define an expansion center $\vv{G}_\mr{m}^0$ and a number of $\vv{G}_\mr{m}$-shells that are taken into account around this center, resulting in a truncated set $\{\vv{G}_\mr{m}\}_{\vv{G}_\mr{m}^0}$. Then, due to locality in reciprocal space, we can expect the resulting moiré Bloch states to be accurate eigenstates of the full moiré Hamiltonian as long as their dominantly contributing momentum weights $w_{\vv{G}_\mr{m}}$ are well localized in the interior of the truncated region $\{\vv{G}_\mr{m}\}_{\vv{G}_\mr{m}^0}$. This enables us to diagonalize the moiré Hamiltonian for a pre-selected region within the monolayer BZ. For example, when choosig $\vv{G}_\mr{m}^0 = \vv{0}$, we refer to the resulting eigenstates as $\Gamma$-derived. The momentum weights $w_{\vv{G}_\mr{m}}$ can be obtained directly from a given eigenstate $c_{\vv{G}_\mr{m},\alpha}^{\lambda_m}(\vv{k}_\mr{m})$ by tracing out the orbital degree of freedom:
\begin{equation}
w_{\vv{G}_\mr{m}}^{\lambda_m}(\vv{k}_\mr{m}) = \sum_\alpha |c_{\vv{G}_\mr{m},\alpha}^{\lambda_m}(\vv{k}_\mr{m})|^2 \,.
\label{eq:momentum_weight_1}
\end{equation}
Here, $\lambda_m$ denotes the moiré band index. The momentum weights are not only useful for diagnostic purposes in case of a truncated moiré Hamiltonian, but also encode the information of an effective band structure. This enables the representation of the eigenvalues $\varepsilon^{\lambda_m}(\vv{k}_\mr{m})$ within the twisted monolayer BZ rather than the mBZ and thereby allows for a direct comparison with the familiar band structure of monolayers or untwisted bilayers without the additional complication of band folding. In order to obtain an effective band structure, we plot a given eigenvalue $\varepsilon^{\lambda_m}(\vv{k}_\mr{m})$ for fixed $\vv{k}_\mr{m},\lambda_m$ multiple times, i.e., at all momenta $\vv{k}_\mr{m} + \vv{G}_\mr{m}$, but with varying weight $w_{\vv{G}_\mr{m}}^{\lambda_m}(\vv{k}_\mr{m})$, which may be depicted by color or brightness. While, in principle, effective band structures are also accessible via DFT calculations, e.g., by introducing an unfolding-density operator, the described framework naturally encodes the corresponding small-scale phase modulations from the outset as a direct consequence of the reciprocal-space formulation of the TB model~\cite{popescu2012extracting,PhysRevB.89.041407,medeiros2015unfolding}. Furthermore, we note that only the reciprocal-space formulation enables a straightforward generalization to incommensurate twist angles.
In this case, the truncation scheme and the concept of effective band structures are no longer merely convenient tools, but instead become essential, since there is no well-defined mBZ for incommensurate twist angles and the exact TB basis would be infinitely large.

\section{Results}

We carry out 12 independent DFT calculations and subsequent Wannier constructions in total for homobilayer \ce{MoSe2} (see Appendix for computational details).
The 12 calculations are composed as follows: 
Three calculations with stacking vectors $\vv{\delta}_1,\vv{\delta}_2,\vv{\delta}_3$ are performed for the high-symmetry R-type and H-type stackings, respectively, shown in Fig.~\ref{fig:merging_figure_1}(a) and (d). The resulting Wannier Hamiltonians are used to construct a combined Hamiltonian $\tilde{h}^\mr{tb}_{\alpha\beta}(\vv{q})$ for the R- and H-type regime, respectively, as described in Section~\ref{ssec:interpolation_scheme_1}. The remaining three stackings for each stacking type are chosen as intermediate stackings, such that their stacking vectors $\vv{\delta}$ are given by $\vv{\delta}_1+(\vv{\delta}_2-\vv{\delta}_1)/2$, $\vv{\delta}_2+(\vv{\delta}_3-\vv{\delta}_2)/2$, and $\vv{\delta}_3+(\vv{\delta}_3-\vv{\delta}_2)/2$.
The DFT calculations for intermediate stackings are needed only to benchmark the combined Hamiltonians obtained from the high-symmetry stackings; accordingly, no Wannier projections are calculated in this case. The benchmark will focus on untwisted bilayers with an interlayer shift: Predictions from $\tilde{h}^\mr{tb}_{\alpha\beta}(\vv{q})$ based on R-type stackings will be compared to results obtained directly from all DFT+Wannier calculations including intermediate and H-type stackings. In the remainder of the manuscript, in order to achieve the highest possible accuracy, we will investigate bilayers with large and small twist angles using two independently derived $\tilde{h}^\mr{tb}_{\alpha\beta}(\vv{q})$, obtained from R- and H-type stackings, respectively, for their corresponding twist-angle regimes.

\subsection{Parametrization via R-type}
\label{ssec:stacking_type_trafos_2}
As a first step, we demonstrate the predictive power of our Wannier interpolation method based on only three high-symmetry-stacked Wannier Hamiltonians. To this end, we construct the combined interlayer Hamiltonian $\tilde{h}^\mr{tb}_{\alpha\beta}(\vv{q})$ based on the Wannier projections for the high-symmetry stackings of R-type, i.e., AABB, BA, and AB stacking. Notably, only two DFT+Wannier calculations must be carried out explicitly, since BA and AB stacking are symmetry related, as explained in more detail in Section~\ref{SI:h_inter_1} of the Appendix. Furthermore, from the R-based Hamiltonian, we derive a distinct combined interlayer Hamiltonian that mimics the orbital interlayer structure of H-type, \textit{without} relying on the H-type DFT+Wannier calculations. As explained in the previous section, this necessitates performing appropriate symmetry transformations in order to map some hopping matrix elements from R-type to H-type, see Section~\ref{SI:h_inter_1} of the Appendix.
There is an ambiguity in extracting the intralayer Hamiltonians $h^\mr{t}(\vv{k})$ and $h^\mr{b}(\vv{k})$ (see Eq.~(\ref{eq:h_bi_1})), corresponding to the two \ce{MoSe2} monolayers, from the DFT+Wannier calculations for a certain stacking. In the following, we use the data for AABB stacking.
If one also wishes to transfer the corresponding intralayer Hamiltonians to H-type, one has to apply a unitary transformation to the Hamiltonian of the top layer in order to account for the anti-aligned atomic basis defined in Fig.~\ref{fig:merging_figure_1}(a), as explained in more detail in Section~\ref{SI:h_inter_1} of the Appendix.
In accordance with model assumption \uproman{1}, keeping the intralayer Hamiltonian fixed implies to neglect any contribution to the band modulation that is based on locally varying crystal fields within the moiré supercell.
While such local variations could in principle be incorporated into our moiré Wannier Hamiltonian by adding suitable correction terms to the intralayer Hamiltonians, doing so lies beyond the scope of the present work.
Instead, we focus on moiré effects that emerge from interlayer hybridization, which makes them generally less likely to be explainable in terms of a low-energy continuum model. However, especially near the K-point, where interlayer hybridization is weak, locally varying crystal fields might constitute the dominant moiré effects whenever the symmetry between the two monolayers is broken. The reason is that for broken symmetry we might find different crystal fields for the two respective layers such that the corresponding bands get different global offsets/ band alignments, depending on the layer. We will point out the resulting discrepancies between our model and the DFT energies for the two remaining stackings AB and BA in the following discussion of band modulations in the case of R-type.
\\
\begin{figure*}[t]
\centering
\includegraphics[width=\textwidth]{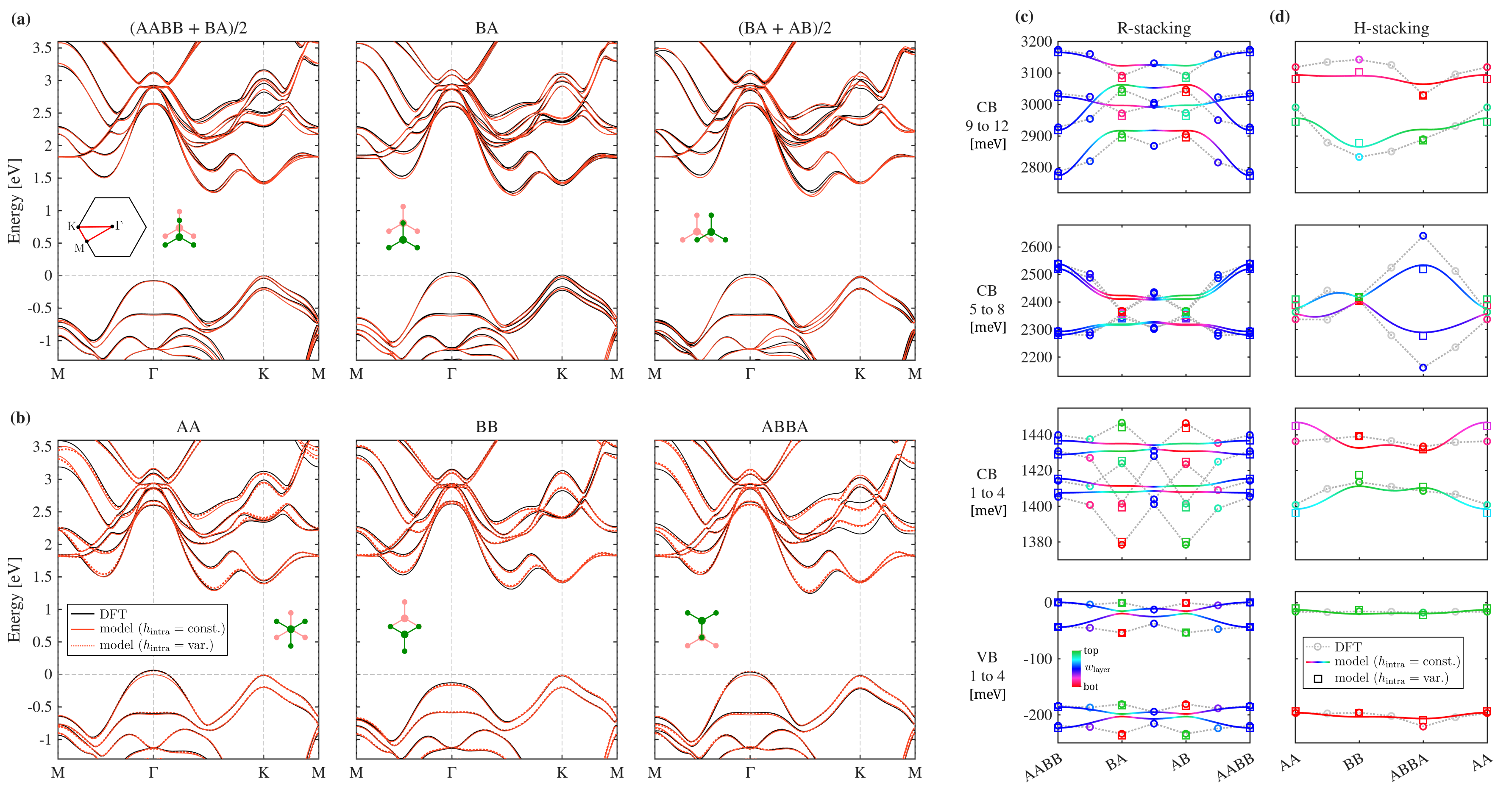}
\caption{\textbf{Comparison between DFT+Wannier calculations and the Wannier interpolation model for selected stackings of bilayer \ce{MoSe2}.}\\
Panels (a) and (b) show the band structures for untwisted R- and H-type stackings along the $\vv{k}$-path shown in panel (a). For H-type, the three high-symmetry stackings (AA, BB, ABBA) are shown. For R-type, only BA is used, supplemented by two intermediate stackings $(\mr{HS}_1 + \mr{HS}_2)/2$, where $\mr{HS}_1$ and $\mr{HS}_2$ denote high-symmetry configurations. Atomic arrangements are shown at the center of each plot: large circles represent transition metal atoms, small circles chalcogen atoms. Solid red lines show the model; black lines show DFT results. The model is derived entirely from three high-symmetry Wannier projections for R-type (intralayer Hamiltonian fixed to AABB). For H-type, a third set of bands (red dotted lines) uses the same interlayer Hamiltonian but with a stacking-dependent intralayer Hamiltonian.\\
Panels (c) and (d) show the band modulations at the K-point, resolved over a continuous interlayer translation (stacking vector $\vv{\delta}$ along the x-axis), for R- and H-type, respectively. Solid colored lines show the model; circle symbols connected by gray lines show DFT results. Square symbols show model results obtained using the true intralayer Hamiltonian for each high-symmetry stacking, analogous to the red dotted lines in panel (b). In each of the three cases, the color map (bottom of panel (c)) encodes the layer character. For H-type, a spin-polarized rotation is applied within the twofold degenerate subspace to define layer character unambiguously. Only bands with dominant spin-up component are shown; the degenerate partner exhibits inverted layer character due to inversion symmetry. Layer character is omitted for intermediate stackings in H-type, since we do not construct the Wannier projections for these structures and therefore do not have a straightforward way to define the same layer-revealing rotation within the degenerate subspace.}
\label{fig:band_struc_mod_R_1}
\end{figure*}\noindent
\\Fig.~\ref{fig:band_struc_mod_R_1} shows a comparison of the electronic properties derived from our model with the DFT data for a selection of stackings.
We choose the VB maximum (VBM) at the K-point for AABB stacking as the origin of the energy axis. Relative to this stacking, energy modulations are meaningful, for each band individually, since we have used the same pseudo-potentials within the DFT calculations, across all stackings.
Similarly, such energy modulations are meaningful in our Wannier model, although in this case there are no pseudo-potentials to be fixed, since the intralayer Hamiltonian is kept constant. Within H-type, different stackings are comparable in the same way, however we do enforce a common energy offset between R- and H-type, for both the DFT data and the model, in order to facilitate the comparison between the two.
More explicitly, we use our model to calculate the mean energy of the highest two non-degenerate VBs across all different H-type stackings, and shift the H-type DFT energies accordingly, such that the same mean value is aligned with the one derived from the model.
Panels (a) and (b) show the band structures for R- and H-type, respectively, for a selection of stackings. 
For H-type, we have chosen the three high-symmetry stackings. For R-type, we have chosen BA stacking as well as two intermediate stackings, since our model reproduces AABB stacking by construction. Furthermore, AB stacking is related to BA stacking via a an inversion with respect to the layer and thus does not provide additional information.
Panels (c) and (d) show the band modulations at the K-point as a function of the interlayer shift for R- and H-type, respectively. While the DFT calculations were carried out for six distinct interlayer shifts per stacking type, the Wannier model can be evaluated for an arbitrary shift vector.
\\
\\The most prominent difference between R- and H-type is the lifted degeneracy induced by the broken inversion symmetry, which gives rise to a richer structure in terms of band splittings. However, the band modulation across all stackings actually becomes more symmetric for R- than for H-type, due to the symmetry relation connecting AB and BA stacking, as pointed out at the beginning of this section. Further details on stacking-type-dependent band modulations can be found in Ref.~\cite{wang2017interlayer}.
For R-type, we find very good agreement between DFT band structures and model calculations for all stackings, which proves the predictive power of our model. This includes stacking-dependent energy shifts of up to $\SI{200}{\milli\eV}$, for the high-lying CBs (5 to 8). 
The band modulations in panel (c), especially near the band edge, show that AB and BA stacking exhibit significant band offsets that are not included in our model. Additional model calculations, in which the true intralayer Hamiltonian is used separately for all high-symmetry stackings (square symbols), reveal that the \textit{correct} intralayer Hamiltonian resolves this issue. This means that near the band edge at the K-point the assumption of a fixed intralayer Hamiltonian, i.e., assumption \uproman{1}, is not well justified.
At the same time, the offsets of all top-layer bands are approximately identical relative to those of all bottom-layer bands. Thus, the missing intralayer effects could be accounted for by adding stacking-dependent crystal fields rather than by implementing stacking-dependent intralayer Hamiltonians in full generality. While this would still leave out intralayer reconstruction effects, it would provide a first systematic correction to assumption \uproman{1}.
The scope of this work, however, is to explore the predictive power of a model that describes moiré effects only in terms of interlayer hopping. The latter leads to hybridization effects that reach values much larger than the band-alignment corrections, which are on the order of $25$ meV.
\\
\\For H-type, we again find a good agreement of band structures and K-point modulations, which is even more significant since we rely only on R-type data for the parametrization.
As a general observation in panel (b), the calculations with varying intralayer Hamiltonian allowed (red dotted lines) show, on average, similar deviations from both, the model with fixed intralayer Hamiltonian (solid red lines) as well as the DFT calculations (solid black lines). Thus, the \textit{correct} intralayer Hamiltonian yields only modest corrections in most cases, which validates model assumption (\uproman{1}) of keeping the intralayer Hamiltionan fixed.
Only for bands with very small modulations ($\sim\SI{10}{\milli\eV}$) do we enter the regime in which the stacking dependence of the intralayer Hamiltonian is in the same order of magnitude as the interlayer hopping strength. This can can be seen, e.g., in the band modulations of CB 1 to 4 in panel (d).
The largest deviation can be found for CB 5 to 8 for ABBA, where the model underestimates the band splitting. Interestingly, a similar issue arises the other way round for R-type if the entire parametrization is derived from H-type DFT+Wannier calculations.

\subsection{Moiré band projection for large twist angles}
\label{ssec:bands_large_twist_1}

Using the formalism introduced in Sec.~\ref{ssec:twisted_TB_1}, we now analyze band structures in the regime of large twist angles (small moiré supercells) based on the best possible Wannier parametrization of the interlayer Hamiltonian, i.e., with independent data sets for R- and H-type. We focus on enhanced moiré effects at certain high-symmetry points, which can be understood in the proposed picture of nearest-neighbor moiré off-site hopping.
\begin{figure*}[t]
\centering
\includegraphics[width=\textwidth]{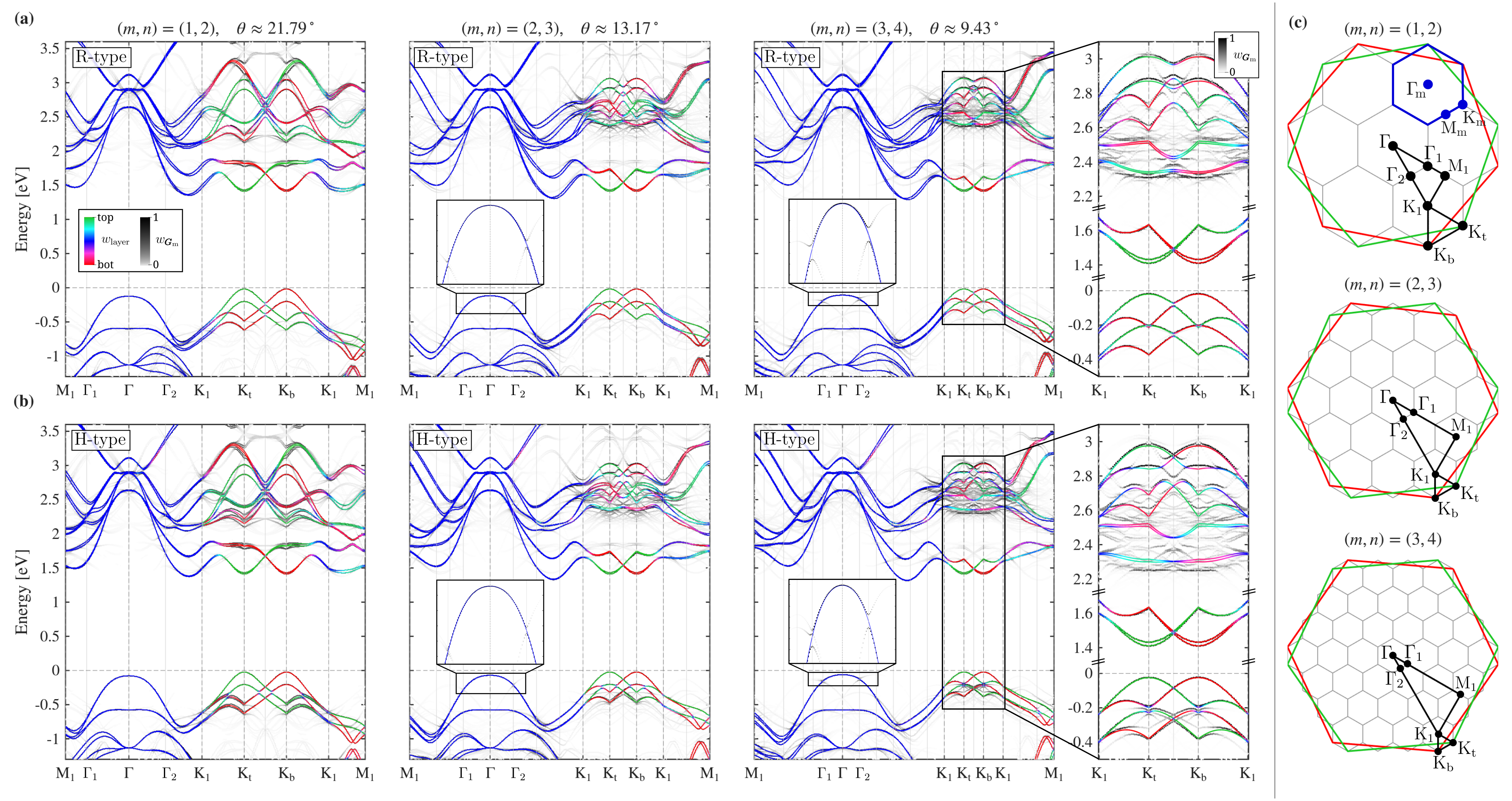}
\caption{\textbf{Effective band structures of twisted bilayer \ce{MoSe2} for the three smallest commensurate supercells of both stacking types.} Panels (a) and (b) show the corresponding results for R- and H-type, respectively, where twist angles are measured relative to $\theta = \SI{60}{\degree}$ in case of H-type. All band structures are calculated on a high-symmetry path with respect to the twisted monolayer BZ, as shown in panel (c) with green and red lines for the top and bottom layer BZ, respectively. Panel (c) also shows the extended zone scheme, in which the monolayer BZs are decomposed into multiple mBZs, allowing high-symmetry points to be identified not only with respect to the monolayer BZ but also with respect to the mBZ---exemplarily shown in blue in the top right corner, with its high-symmetry points labeled. Both types of high-symmetry points are depicted with dashed and solid vertical lines in panels (a) and (b), respectively. The projected band structure (within the twisted monolayer BZ) of the full moiré Hamiltonian is depicted by dots with varying brightness on the gray scale given on the left of panel (a), indicating the contributing weight $w_{\vv{G}_\mr{m}}$ of each $\vv{G}_\mr{m}$ cell to a given moiré Bloch state. The solid/colored lines show the band structure of the twisted bilayer within the on-site approximation, in which any real-space localization effects are neglected such that the original crystal momentum $\vv{k}$ remains a good quantum number. The weight $w_\mathrm{layer}$ associated with the two layers is depicted by color according to the colormap on the left of panel (a). The insets, shown for the two smaller twist angles, display a zoomed-in region around the $\Gamma$-point in which the moiré band splitting at $\Gamma_1$ and $\Gamma_2$ can be seen in detail. The rightmost subfigure in panels (a) and (b) shows a zoomed-in region of the band structure for $\theta = \SI{9.43}{\degree}$ around $\mr{K_{top}}$ and $\mr{K_{bot}}$ on a broken energy axis. The gray scale is adapted to best illustrate the large $\vv{G}_\mr{m}$ weights of the high-lying CBs and is shown at the top right of panel (a).}
\label{fig:bands_large_twist_1}
\end{figure*}\noindent
We explicitly consider the three smallest supercells that can be constructed for each of the two stacking regimes, corresponding to panel (a) and (b) in Fig.~\ref{fig:bands_large_twist_1}, respectively. For supercells of this size, we expect a significant reduction of the modulation amplitude of the interlayer distance.
Consequently, starting from the W90 calculations for the relaxed interlayer distances specific to each stacking, we must artificially adapt the interlayer hopping matrix elements to this reduced modulation amplitude.
We achieve this by constructing a continuous SK parametrization for adjacent chalcogen layers based on the given W90 matrix elements. In this way, the stacking dependence of the VBM at the $\Gamma$-point and the CB minimum (CBM) at the Q-point is strongly reduced. For a detailed explanation of this procedure, see Sections~\ref{SI:d_inter_1} and \ref{SI:SK_pp_1} of the Appendix.
Panel (c) shows the corresponding lattice geometries in reciprocal space, i.e., the twisted BZs of the individual monolayers as well as the mBZs in the extended zone scheme. 
The shown mBZs are sufficient to span the TB basis of the twisted bilayer in reciprocal space, as explained in Section~\ref{ssec:twisted_TB_1}.
In the following, we refer to this basis simply as the \textit{reciprocal basis}, since it can be constructed via a discrete Fourier transformation of the real-space TB basis. The reciprocal basis has the additional advantage that we can define a high-symmetry $\vv{k}$-path within the monolayer BZs (solid black lines in panel (c)), which is then mapped onto the mBZ, where we find the corresponding $\vv{k}_\mr{m}$-path on which to diagonalize the moiré Hamiltonian. The vector $\vv{k}_\mr{m}$ represents the exact crystal momentum with respect to which the moiré Hamiltonian is diagonal, while $\vv{k}$ is only an approximate quantum number that nevertheless captures important characteristics of the exact moiré Bloch states. The $\vv{k}$-path itself is constructed in such a way as to best mimic the high-symmetry path $\Gamma$--K--M--$\Gamma$ of the untwisted bilayer, while treating the top and bottom layer symmetrically. Consequently, the exact $\vv{k}$-path depends on the twist angle, but converges to the path of the untwisted case for $\theta \rightarrow 0$. Furthermore, by construction, the resulting $\vv{k}_\mr{m}$-path is a high-symmetry path within the mBZ, entirely composed of points along the path $\Gamma_\mr{m}$--$\mr{K_m}$--$\mr{M_m}$--$\Gamma_\mr{m}$. The high-symmetry points of the mBZ are defined in one blue-colored mBZ, shown in panel (c). After diagonalization, the reciprocal basis enables a straightforward decomposition of each Bloch state into the contributing points $\vv{k}_\mr{m} + \vv{G}_\mr{m}$ within the extended zone scheme. Using this procedure, we can recover an effective band structure on the originally chosen $\vv{k}$-path which is directly comparable to the previously discussed band structure of the untwisted bilayer (see Fig.~\ref{fig:band_struc_mod_R_1}). 

\subsubsection{Moiré on-site approximation: Concept}
For small supercells, much of the real-space localization effects (albeit not all of them) are suppressed, since the kinetic energy of the electrons dominates over the (small-scale) moiré potential. Thus, we should carefully analyze the resulting Bloch states for any remaining localization effects, which serves two objectives. First, it is useful to have a general understanding of where to look for such effects, even for large twist angles. As we will show in the following, the underlying localization mechanism has a different origin than in the limit of large supercells. Second, one can drastically reduce the computational cost in all other cases, i.e., cases for which we know from the start that they are composed purely of states with negligible momentum mixing between multiple mBZs, which inevitably accompanies real-space localization. Nevertheless, such states may still be of interest due to their twist-angle-dependent interlayer hybridization and spin texture.
To this end, as outlined in Section~\ref{ssec:twisted_TB_1}, we introduce moiré Bloch states in the \textit{on-site approximation}, which are eigenstates of the moiré Hamiltonian with only the dominant term of the interlayer Hamiltonian retained, i.e., in this case we consider only moiré on-site hopping and neglect moiré off-site hopping.
We refer to the resulting states as \textit{on-site states} or, if resolved over $\vv{k}$, as \textit{on-site bands}. By construction, the on-site approximation neglects any interlayer coupling between distinct mBZs (small gray hexagons in Fig.~\ref{fig:hopping_scheme_1}), such that the original crystal momentum $\vv{k}$ becomes a good quantum number. Consequently, the effective band structure becomes an exact band structure, with the trade-off that localization effects cannot be captured within this approximation. The band structure in on-site approximation can be interpreted as a first-order improvement over decoupled twisted monolayers: clearly, the decoupled picture is highly inaccurate, as interlayer hopping cannot be neglected when explaining moiré effects, but it nevertheless captures the physically relevant fact that a rotation in real space directly carries over into reciprocal space, leaving us with rotated monolayer band structures in which the corresponding high-symmetry points are generally misaligned. The reciprocal basis now reveals that this construction remains exact even if we include the dominant Fourier component of the interlayer hopping, i.e., moiré on-site hopping. Only second-order terms, i.e., moiré off-site hopping processes, break the original translation symmetry of the system, which forces us to work within the mBZ rather than the twisted monolayer BZs.

\subsubsection{Moiré on-site approximation: Results}
For the considered twist angles $\SI{9}{\degree} < \theta < \SI{22}{\degree}$, much of the electronic structure---especially near the band edge---is already captured by the on-site bands, as shown in Fig.~\ref{fig:bands_large_twist_1}. They are especially useful for understanding the valley structure near $\mr{K_{top}}$ and $\mr{K_{bot}}$, which is distinct for R- and H-type. As the twist angle decreases, R-type yields emergent band splitting, while H-type exhibits spin degeneracy---a phenomenon well known from untwisted bilayers but now traceable over a wide range of twist angles. We emphasize that this makes the on-site bands a computationally inexpensive tool for investigating the gradual emergence of certain symmetries, such as inversion symmetry in the case of H-type.
The large band splitting induced by spin-orbit coupling (SOC) in the VB near $\mr{K_{top}}$ and $\mr{K_{bot}}$ gives rise to another interesting phenomenon at large twist angles, which can already be partially understood within the approximation of on-site bands. The twist angles of $\SI{13.17}{\degree}$ and $\SI{9.43}{\degree}$ lead to just the right separation between the two K-points of adjacent layers to produce an energetic offset of approximately the SOC-induced VB splitting. Consequently, focusing e.g. on $\mr{K_{top}}$, the second-highest VB of the top layer coincides with the highest VB of the bottom layer. Being energetically close, these two bands strongly hybridize as long as they have the same spin, which is satisfied only for the H-stacked regime. This can be seen in panel (b) for the case of $\SI{13.17}{\degree}$ at some distance from the local valley maximum, leading to a significant flattening of the involved band (top layer in our example). For $\SI{9.43}{\degree}$, the intersection lines up with the local valley maximum, which leads to strong interlayer hybridization, as can be seen in the right-hand-side zoom-ins of panel (b). In addition, the gray lines indicate that this hybridization is accompanied by strong moiré off-site hopping such that the exact Bloch states branch off into effective bands (3 dominant moiré bands instead of 2 on-site bands) which deviate significantly from the on-site bands. 
\begin{figure*}[t]
\centering
\includegraphics[width=\textwidth]{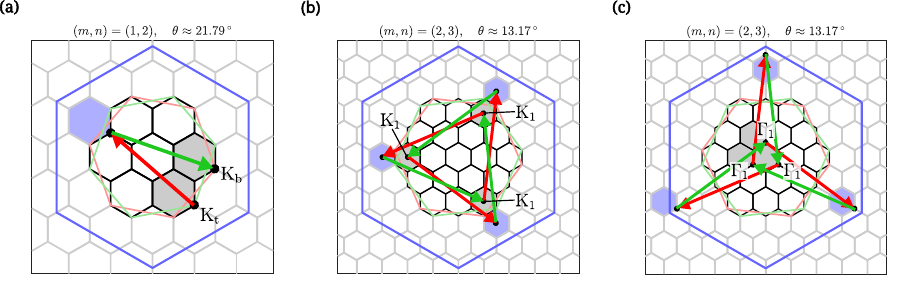}
\caption{\textbf{Geometric illustration of some of the dominant moiré off-site hopping processes.} Panel (a) shows direct coupling between two K-points of adjacent layers, present exclusively for the smallest supercell, illustrated similarly to the generic hopping process of Fig.~\ref{fig:hopping_scheme_1}. The process starts at the $\mr{K}_\mr{t}$-point and ends at the $\mr{K}_\mr{b}$-point, while the required Umklapp vectors appear in reversed order, starting with a red vector $\vv{G}_\mr{b}$ followed by a green vector $\vv{G}_\mr{t}$. The associated interlayer hopping momentum is shown by a dot at $\vv{q} = \vv{K}_\mr{t} + \vv{G}_\mr{b}$. Thus, three moiré cells are involved, colored gray for the start- and end-point and blue for the mediating point. The enlarged $\widetilde{\mr{BZ}}$ is shown by blue lines. Panels (b) and (c) show hopping processes near the K- and $\Gamma$-point, respectively, which can be found for any commensurate twist angle with $|n-m|=1$. The resonance condition for hopping between degenerate states in the on-site approximation is met exactly at the $\mr{K}_1$- and $\Gamma_1$-point in panels (b) and (c), respectively. The specific $\vv{k}$-points under consideration are defined in Fig.~\ref{fig:bands_large_twist_1}(c).}
\label{fig:off_site_hopping_1}
\end{figure*}\noindent
Another characteristic high-symmetry point, within this picture of twisted monolayer BZ, is the mid-point between $\mr{K_{top}}$ and $\mr{K_{bot}}$ along the considered $\vv{k}$-path. In the absence of any interlayer coupling, the bands of adjacent layers must intersect at this point, per construction. Focusing, once again, on the highest two VBs (one for each layer), we find almost no hybridization effects for the H-stacked regime (focusing on $\SI{9.43}{\degree}$), which can be explained by the opposite spin-character of the two bands, due to (near) anti-aligned monolayers. In contrast, for the same $\vv{k}$-path mid-point in the R-stacked regime, we find significant avoided crossing of the two bands, accompanied by strong interlayer hybridization. This is a direct consequence of the aligned spin directions of the two monolayers. A similar discussion holds for many other bands at the considered mid-point, most pronounced for the highest four CBs shown in Fig.~\ref{fig:bands_large_twist_1}. For these high-lying bands, we find a very drastic difference between the R- and H-stacked regime, implied by avoided/allowed band crossing, respectively.

\subsubsection{Breakdown of the moiré on-site approximation}
Independent of the twist angle and stacking type, all figures show that the high-lying CBs (starting from the fourth CB) exhibit very strong moiré effects over a broad range of $\vv{k}$-points around $\mr{K_{top}}$ and $\mr{K_{bot}}$. This is in stark contrast to the band-edge states near these K-points, which are known to exhibit only weak interlayer hybridization. We attribute the pronounced moiré response of the high-lying CBs to an interplay of three effects.
First, high-lying CBs generally show a much stronger sensitivity to interlayer coupling, as already observed for the untwisted bilayer in Fig.~\ref{fig:band_struc_mod_R_1}(c) and (d). This can be explained, at least partially, by the enhanced involvement of $p$-orbitals compared to the band-edge states near the K-point.
Second, many of the high-lying CBs are strongly non-parabolic and exhibit relatively flat dispersions---a property that generally favors strong coupling via moiré off-site hopping.
And third, the K-point is special in that moiré off-site hopping enables coupling between all three equivalent K-points within the monolayer BZ---a mechanism that is largely suppressed for most interior points of the BZ. We will discuss this resonant hopping process, along with two similar processes near the $\Gamma$- and M-point of the monolayer BZs, in Section~\ref{ssec:resonant_hopping_1}.
The combination of all three aspects leads to a much more intricate structure of the effective moiré bands compared to the on-site bands. Instead of discussing this structure in all of its details, we rather focus on one particularly interesting feature found for CB 5 and 6 for both the R- and H-stacked regime at $\SI{9.43}{\degree}$. While the on-site bands are already remarkably flat in this region, this property is enhanced even further by moiré off-site hopping and accompanied by a redshift of $\sim\SI{30}{\milli\eV}$ and $\sim\SI{50}{\milli\eV}$ relative to the on-site bands for R- and H-type, respectively. Below these flat moiré bands, we find effective off-branching bands featuring near-linear dispersions. Furthermore, we note that photoluminescence measurements on twisted bilayer \ce{WSe2} have revealed a very strong twist-angle dependence of high-lying excitons, which most likely involve CB 9 and 10~\cite{lin2021twist}. It is therefore valuable to identify the dominant mechanisms governing the properties of such high-lying bands. In particular, for describing high-lying excitons and trions in these bands, a localized Wannier basis has proven useful for identifying distinct species of these excitonic complexes based on their dominant layer character~\cite{lin2024ultraviolet}.

\subsubsection{Resonant moiré off-site hopping at high-symmetry points}
\label{ssec:resonant_hopping_1}
We now take a closer look at the $\mr{K}_1$-point, for which the previously mentioned coupling mechanism for equivalent K-points becomes most extreme.
The specific moiré off-site hopping process under consideration is illustrated in Fig.~\ref{fig:off_site_hopping_1}(b). Thus, all three degenerate on-site states located at the three equivalent $\mr{K}_1$-points, are coupled to each other via first-order moiré off-site hopping, which leads to lifted degeneracy, strong real-space localization, and the emergence of new effective valleys for specific high-lying CBs, most prominently for CB 11 and 12. The effect can be observed best for $\SI{13.17}{\degree}$ in the H-stacked regime.
A careful analysis of further high-symmetry points within the extended moiré zone scheme reveals that beyond $\mr{K}_1$, there are further $\vv{k}$-points which are equivalent/degenerate in the approximation of on-site states and nevertheless coupled via first-order moiré off-site hopping. The first such point is labeled $\Gamma_1$ in Fig.~\ref{fig:bands_large_twist_1}(c). On the given $\vv{k}$-path, it is the first high-symmetry point of the first mBZ, namely $\mr{K}_\mr{m}$, encountered when going from $\Gamma$ towards $\mr{M}_1$. With the exception of the smallest supercell, all band structures in Fig.~\ref{fig:bands_large_twist_1} show moiré band splitting at this point for the highest two (almost degenerate) VBs of the on-site bands.
The magnitude of this splitting grows with the size of the supercell. This enhanced band splitting is caused by an increasing modulation amplitude of the interlayer distance as the size of the supercell grows, which in turn leads to larger matrix elements associated with moiré off-site hopping. The specific model used to describe this twist-angle dependence of the interlayer distance modulation can be found in Section~\ref{SI:d_inter_1} of the Appendix. Consequently, among the twist angles shown in Fig.~\ref{fig:bands_large_twist_1}, the moiré band splitting is largest for $\SI{9.43}{\degree}$ and is shown in more detail in the inset above the $\Gamma$-point. The hopping process responsible for this band splitting is illustrated in Fig.~\ref{fig:off_site_hopping_1}(c) for $\SI{13.17}{\degree}$ as an example, although it can be constructed identically for any commensurate twist angle with $|n-m|=1$. Clearly, this resonant moiré off-site hopping process involves three equivalent $\Gamma_1$-points related by the $C_3$ symmetry. For this reason, one generally expects the formation of three effective subbands in the vicinity of the $\Gamma_1$-point. Indeed, this can be observed for H-type, as shown on the left-hand side (along the direction $\Gamma$-$\mr{M}_1$) of the insets of Fig.~\ref{fig:bands_large_twist_1}(b). By contrast, for R-type, one apparently finds only two subbands at this high-symmetry point. As it turns out, this can be explained by the fact that the higher subband is two-fold degenerate per spin component. This degeneracy is enforced by symmetry only for R-type. 
We provide a simple analytic model for the moiré band splitting arising from the hybridization of the three equivalent $\Gamma_1$-points in Section~\ref{SI:moire_band_splitting_1} of the Appendix. Beyond the general structure of the threefold band splitting, this model also explains the degeneracy for R-type in terms of symmetry considerations. Furthermore, the right-hand side (along the direction $\Gamma$-$\mr{K}_1$) of the insets in both panels (a) and (b) of Fig.~\ref{fig:bands_large_twist_1} shows a similar moiré band splitting, although in this case we find only two subbands, regardless of whether we consider R- or H-type. The corresponding high-symmetry point matches the $\mr{M}_\mr{m}$-point of the mBZ and is labeled $\Gamma_2$ in panel (c). Although we do not show the corresponding hopping process in Fig.~\ref{fig:off_site_hopping_1}, one can easily verify that, in contrast to the process discussed at the $\Gamma_1$-point, this process involves only two equivalent points in the extended moiré zone scheme, both located at the $\mr{M}_\mr{m}$-point of the mBZ, which explains why at most two subbands can occur. This is consistent with the lower symmetry of the $\mr{M}_\mr{m}$-point compared to the $\mr{K}_\mr{m}$-point of the mBZ.\\
\\Finally, we discuss the special role of the smallest supercell, in terms of Umklapp processes, in more detail. Not only is there an enhanced number of Umklapp processes associated with $\mr{K}_1$, but also with $\mr{K_{top}}$ and $\mr{K_{bot}}$. In fact, $\SI{21.79}{\degree}$ is the only commensurate angle for which $\mr{K_{top}}$ and $\mr{K_{bot}}$ are coupled directly, i.e., via moiré off-site hopping of first order, as shown in Fig.~\ref{fig:off_site_hopping_1}(a). We note that a similar momentum matching of the Dirac cones in twisted bilayer graphene leads to a characteristic imprint in the interlayer conductance that is sharply peaked exactly at $\SI{21.8}{\degree}$, as observed via the quantum twist microscope~\cite{inbar2023quantum}. Now, within our theoretical study of twisted bilayer \ce{MoSe2} at this particular commensurate twist angle, we find strong deviations between the on-site bands and the exact moiré bands for CB 3 to 6, as well as for CB 11 and 12, including the formation of effective moiré bands that bridge the two on-site bands between $\mr{K}_\mr{top}$ and $\mr{K}_\mr{bot}$.
However, it is noticeable that the strongest moiré effects do not appear at the band edge. For example, within the lowest four CBs at the $\mr{K}_\mr{top}$-point, only the bands of the bottom layer are strongly affected by moiré off-site hopping. These are exactly the states that do not form the CB edge, since $\mr{K}_\mr{top}$ is not a high-symmetry point of the layer in which they are dominantly localized. This phenomenon can also be understood from Fig.~\ref{fig:off_site_hopping_1}(a): while the figure clearly shows a valid hopping process from $\mr{K}_\mr{top}$ to $\mr{K}_\mr{bot}$, the red and green arrows indicate a hopping direction $\mr{bot} \rightarrow \mr{top}$, i.e., a direction exactly opposite to that of the involved K-points. In fact, one cannot construct a similar hopping process that starts from $\mr{K}_\mr{top}$ by making use of a green arrow, i.e., a reciprocal lattice vector $\vv{G}_\mr{t}$ of the top layer. While such a vector $\vv{G}_\mr{t}$ with non-vanishing interlayer hopping certainly exists, it does not yield coupling to a degenerate on-site states and thus does not result in strong moiré effects.

\subsubsection{Conclusion}
All of these findings show, that moiré band splitting (accompanied by real-space localization) is not exclusive to small twist angles and large supercells, although it is much more generic in these cases. In order to understand such small-scale moiré effects, one can no longer rely on the intuition gained from the continuum model, applicable to large-scale structures only. In such a view, one would expect localization effects only if the moiré lattice constant is large enough for the moiré potential to dominate over the kinetic energy $\hbar^2 k^2/(2m_\mr{eff})$ associated with the effective mass $m_\mr{eff}$ of the electrons in the monolayer valley under consideration. However, for small supercells, where the size of the mBZ is a significant fraction of the monolayer BZ, the picture of effective masses is no longer valid (since this effective mass would have to belong equally to $\vv{k}$ but also to some $\vv{k}+\vv{G}_\mr{m}$). Instead, at certain high-symmetry momenta, the Umklapp momentum $\Delta\vv{G}_\mr{m}$ is large enough to mediate between equivalent points of the monolayer BZ. This mechanism is independent of any effective mass and/or the moiré length scale, and relies entirely on the interlayer hopping strength (similar to the moiré potential depth) and the specific Umklapp geometry in the extended moiré zone scheme---a concept that can be understood as a resonance condition between equivalent monolayer momenta $\vv{k}$ and reciprocal moiré lattice vectors $\vv{G}_\mr{m}$.

\subsection{Moiré band projection for small twist angles}
\label{ssec:small_twist_angles}
\label{ssec:bands_small_twist_1}
\begin{figure*}[t]
\centering
\includegraphics[width=\textwidth]{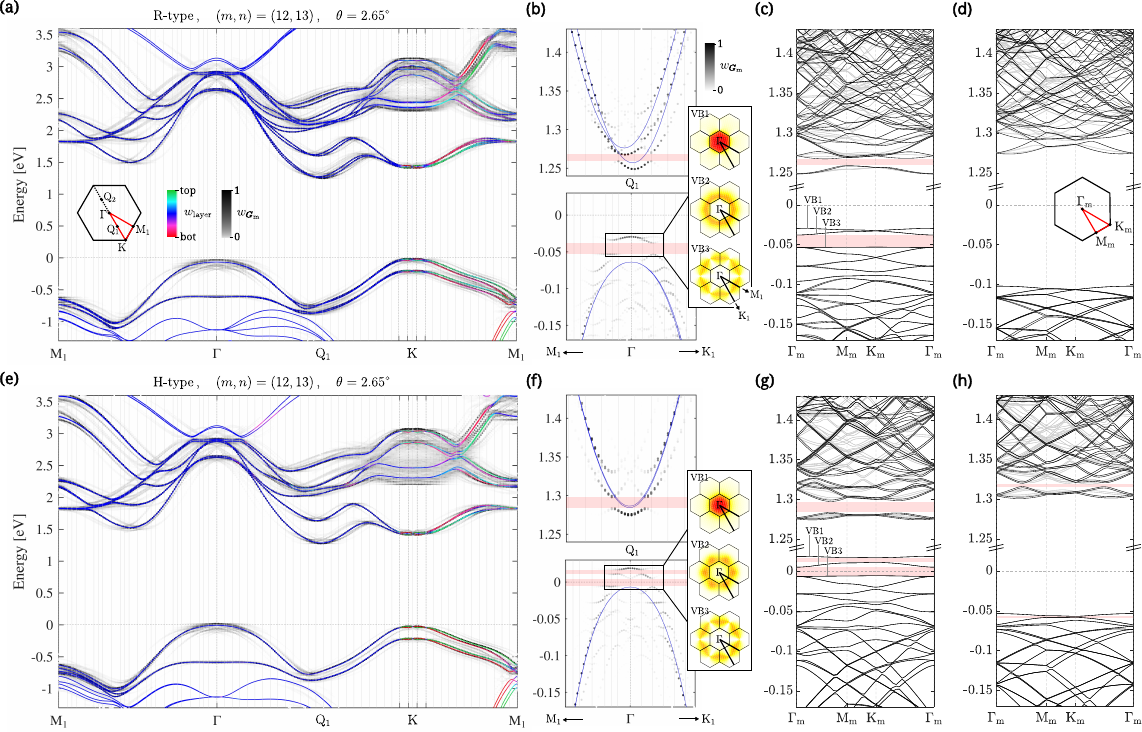}
\caption{\textbf{Electronic band structure of twisted bilayer \ce{MoSe2} for a twist angle of $\theta = \SI{2.65}{\degree}$.}\\
\textbf{(a) and (e):} Effective band structure along a high-symmetry path, analogous to Fig.~\ref{fig:bands_large_twist_1}(c), with the red path in the (nearly) untwisted monolayer BZ shown in panel (a). $\mr{K}_1$, $\mr{K}_\mr{t}$, and $\mr{K}_\mr{b}$ are collectively denoted as K, as they are not visually resolvable. Effective bands are shown as points of varying brightness (momentum weight), while on-site bands are solid lines with layer character encoded by color. Colormaps are shown in panel (a). Effective bands are computed after removing contributions from very low- or high-lying on-site bands, restricting the Hilbert space to 4 VB and 12 CB.\\
\textbf{(b) and (f):} Zoomed-in view of the effective band structure near the VB at $\Gamma$ and the CB at Q. A modified grayscale highlights the effective bands (top right of panel (b)). Red regions indicate emergent energy gaps from real-space localization. Insets on the right show a 2D view of the momentum weights for the upper three groups of mini valence bands (VB1–VB3), with large weights in red. Each group is quasi-two-fold degenerate; weights are averaged across both bands, which exhibit nearly identical momentum distributions. The black hexagons indicate the mBZ, while the solid black lines show the high-symmetry path of the effective band structures.\\
\textbf{(c) and (g):} Band structure along the red path in the mBZ, as shown in panel (c). VBs and CBs are $\Gamma$- and Q-derived, matching the effective bands in (b) and (f). To focus on these specific regions of the monolayer BZ, we make use of a truncation scheme described in the main text. For the CBs, additional light gray bands are shown, corresponding to truncation regions of symmetry-related Q-points. Only the bands corresponding to two out of six equivalent Q-points, labeled $\mr{Q}_1$ and $\mr{Q}_2$ in the inset of panel (a), are shown in black, as they map onto the effective bands of panels (b) and (f).\\
\textbf{(d) and (h):} Band structure as in (c) and (g), but with interlayer hopping between $p$-orbitals being described by a SK parametrization that mimics a constant interlayer distance. The reduced spatial dependence of the interlayer hopping results in reduced moiré off-site hopping, such that the emergence of energy gaps is drastically weakened or even entirely suppressed.}
\label{fig:bands_small_twist_1}
\end{figure*}\noindent
In the previous section, we demonstrated how moiré effects can arise at large twist angles whenever moiré off-site hopping couples (quasi-)degenerate on-site states. In that regime, this occurs only at certain high-symmetry points with respect to both the BZ and the mBZ. As the twist angle decreases, the same general mechanism leads to strong moiré effects in a much more generic way. Accordingly, the corresponding criterion undergoes a gradual change: while the coupling of (quasi-)degenerate states at large twist angles is mostly of geometric origin in reciprocal space, i.e., due to the previously discussed resonance condition, such coupling becomes increasingly generic as the twist angle decreases. This is because the on-site bands (or, for that matter, the monolayer bands) are smooth in $\vv{k}$, such that reciprocal moiré lattice vectors $\vv{G}_\mr{m}$ of decreasing length connect states with decreasing differences in energy---an effect that becomes most pronounced near the valleys of the on-site bands.
In Section~\ref{ssec:moire_subbands}, we explicitly analyze the influence of such effects on the electronic properties of twisted bilayer \ce{MoSe2} for a twist angle of $\SI{2.65}{\degree}$, which lies well within the twist-angle regime of strong localization effects. In this context, we emphasize the role of effective band structures in Section~\ref{ssec:momentum_patterns}. Finally, in Section~\ref{ssec:untwisted_limit}, we compare these results to the case of $\SI{1.20}{\degree}$ and discuss the general evolution of the electronic bands as one approaches the untwisted limit.
Notably, the numerical treatment of this evolution must rely on a combination of effective band structures and a truncation scheme, since the mBZ shrinks to a single point and the exact TB basis becomes infinitely large in the untwisted limit. The basic concept of such a truncation scheme has been briefly outlined in Section~\ref{ssec:twisted_TB_1}. Thus, we do not attempt a full diagonalization of the moiré Hamiltonian (\ref{eq:hamiltonian_blocks}) in the TB Hilbert space associated with the supercell, but rather split it into several diagonalizations in smaller subspaces that span local regions within the monolayer BZ. Nevertheless, we would like to analyze the effective band structures in the whole monolayer BZ, such that the eigenstates of multiple independent diagonalizations, each carried out for a different truncation center $\vv{G}_\mr{m}^0$, must be collected into a combined set of eigenstates. Following to the actual diagonalizations, we perform a post-orthogonalization procedure to ensure orthogonality and completeness of the collected set of states.
Once this set has been obtained, we apply the same projection method to derive the effective band structure as for large twist angles in the previous Section.

\subsubsection{Moiré subband formation}
\label{ssec:moire_subbands}
For a twist angle of $\theta = \SI{2.65}{\degree}$, the effective band structures for R- and H-type are shown in panels (a) and (e) of Fig.~\ref{fig:bands_small_twist_1}, with additional zoom-ins around the $\Gamma$- and Q-points in panels (b) and (f). The most prominent difference compared to the large twist angles shown in Fig.~\ref{fig:bands_large_twist_1} is given by the strong moiré effects near the $\Gamma$- and Q-valley in the VB and CB, respectively, which manifest themselves in large deviations between the projected bands (gray dots) and the on-site bands (solid lines). Both of these valleys are very sensitive to the interlayer distance, which is the origin of most of the observed moiré effects at these particular points. Furthermore, as suggested by the DFT calculations for the most stable high-symmetry stackings (AB/BA and ABBA), these valleys also constitute the VB maximum (VBM) and CB minimum (CBM), respectively, at least as the untwisted limit is approached. While this is correctly captured by the effective bands in the case of H-type, for R-type we find the local maximum at the $\Gamma$-point approximately $\SI{30}{\milli\eV}$ below the local maximum at the K-point. A similar discrepancy between the Wannier model and the DFT data is already apparent in Fig.~\ref{fig:band_struc_mod_R_1}(a) for an untwisted bilayer with BA stacking. It can be entirely attributed to the fact that, within the Wannier model, we have fixed the intralayer Hamiltonian to AABB stacking. Thus, if one wishes to capture this particular feature in more detail, one might fix the intralayer Hamiltonian to BA (or AB) stacking.
However, a small energy offset between the VB edge at the $\Gamma$- and K-point should not impact the overall strength of moiré effects and their evolution with the twist angle, which manifest locally in the respective valleys. 
Thus, we can use our truncation scheme to analyze the $\Gamma$-, K-, or Q-point separately to a very good approximation. Doing so, we also have access to the band structure in the mBZ, where we can select for particular valleys of the effective band structure to be projected back.\\
\\Such minibands are shown in Fig.~\ref{fig:bands_small_twist_1}(c) and (g) for R- and H-type, respectively. The VBs are $\Gamma$-derived, while the CBs are Q-derived. We note that the figure shows many more CB than VB minibands, which is due to the fact that the Q-point of the on-site bands is six-fold degenerate, in accordance with six symmetry-related points in the $\mr{mBZ}_\mr{ext}$. All six originally distinct Q-valleys must now be represented in a single mBZ, leading to a crowded miniband structure. To simplify the comparison between minibands and effective bands, we show only the minibands associated with two out of six equivalent Q-points as solid black lines, while the remaining bands are depicted in light gray. The preferred Q-points, corresponding to the solid black lines and denoted by $\mr{Q}_1$ and $\mr{Q}_2$ in the inset of panel (a), are chosen to match the shown high-symmetry path along which we plot the effective bands. More specifically, the vectors pointing to $\mr{Q}_1$ and $\mr{Q}_2$ are aligned and anti-aligned, respectively, with the depicted $\Gamma_\mr{m}$--$\mr{M}_\mr{m}$ high-symmetry path of the miniband structure shown in the inset of panel (d).\\
Panels (c) and (g) reveal emergent energy gaps in the VB and CB for both stacking types --- a phenomenon that can be explained by a spatially varying moiré potential in the language of a continuum model and now finds its microscopic origin in terms of moiré off-site hopping.
The gaps are illustrated by red regions in the plots of the minibands, as well as in the zoom-in regions of the effective band structure shown in the panels (b) and (f). Especially for the VB, such gaps and the accompanying dispersion of the minibands have been investigated by DFT calculations, continuum models and TB models~\cite{PhysRevLett.121.266401,venkateswarlu2020electronic,xian2021realization,zhang2021electronic,vitale2021flat}. In particular, we emphasize the very good agreement with the general VB dispersion, including its evolution with the twist angle, compared to recent DFTB calculations for twisted bilayer \ce{MoS2} for both stacking types~\cite{ARNOLD202496}. Although these calculations concern a different material than the twisted bilayer \ce{MoSe2} considered here, it is known that the miniband dispersion of the VB is very similar for both of these homobilayers~\cite{vitale2021flat}. Our investigations suggest that this can be explained by very similar phenomena governing the moiré physics near the $\Gamma$-point for both materials: the stacking dependence of the $\Gamma$-point is strongly determined by the modulation in interlayer distance, which itself impacts the electronic properties in a rather simple manner, i.e., via interlayer hopping between chalcogen atoms. This hopping, in turn, is well captured by a SK scheme via smoothly decaying $\sigma$- and $\pi$-hopping parameters between $p$-orbitals as a function of the hopping distance. In fact, as shown by Vitale et al.~\cite{vitale2021flat}, the most prominent difference between both materials in this regard is a more strongly pronounced flattening of the minibands in bilayer \ce{MoSe2} compared to bilayer \ce{MoS2}. This might explain why the minibands shown in panels (c) and (g) for a twist angle of $\theta = \SI{2.65}{\degree}$ match almost perfectly with the DFTB-derived minibands calculated for bilayer \ce{MoS2} with a twist angle of $\theta = \SI{2.00}{\degree}$.\\
In particular, our model confirms a finite splitting of the highest two valence minibands at the $\mr{K}_\mr{m}$-point, which is found only in the case of H-type and which leads to two separated gaps near the VBM as contrasted to a single gap in the case of R-type. We emphasize that a crucial ingredient for this good agreement is the varying interlayer distance, which is intrinsically included in our model, since the independent DFT+Wannier calculations were performed for \textit{relaxed} untwisted bilayers. To illustrate this point, panels (d) and (h) show the resulting minibands, where we model interlayer hopping between adjacent $p$-orbitals in terms of a SK parametrization that can be found in Section~\ref{SI:SK_pp_1} of the Appendix. This allows us to artificially fix the interlayer distance between adjacent chalcogen layers to $d = \SI{0.343}{\nano\meter}$. The $p$-orbitals associated with the chalcogen atoms, in turn, are known to be the main cause of the strong sensitivity of the $\Gamma$- and Q-valleys to the interlayer distance.
Indeed, panels (d) and (h) show a drastically altered miniband structure in which most of the discussed moiré effects can no longer be found. In particular, the emergence of flat bands and energy gaps is strongly suppressed.
Interestingly, we can now conclude that the modulation in interlayer distance is not only a necessary ingredient for capturing the electronic properties of moiré bilayers but, to a large extent, even a sufficient one. Our model suggests that, at least for the $\Gamma$-derived VBM, the electronic properties are correctly described even without reconstructions, as long as the varying interlayer distance is encoded in the interlayer hopping.
The bottom parts of panels (b) and (f) show the emergence of the same energy gaps that we discussed before, now represented in terms of effective band structures.

\subsubsection{Effective momentum patterns of moiré subbands}
\label{ssec:momentum_patterns}
The effective bands reveal many additional details that were hidden in the crowded minibands. Most prominently, we find that the moiré Bloch states are accurately described in terms of on-site bands for energies that are at least $\sim\SI{120}{\milli\eV}$ below the valley maximum of the on-site bands. In this regime, the original crystal momentum $\vv{k} \in \mr{mBZ}_\mr{ext}$ remains a rather good quantum number, although some mixing of different $\vv{k}$ can lead to the formation of accompanying side-bands in the effective band structure. Beyond that, i.e., for energies that are separated from the valley maximum by less than $\sim\SI{120}{\milli\eV}$, we enter a regime in which the electronic dispersion is governed by the large-scale moiré potential. In this regime, we must generally expect strong mixing of original crystal momenta $\vv{k}$, accompanied by flat dispersions and emergent energy gaps due to confinement. A flat dispersion is particularly pronounced for the third VB, labeled VB3 in panels (c) and (g). It constitutes the lower boundary of the (lower) energy gap for both stacking types and can also be found in the effective band structures, i.e., in the lower parts of the black boxes highlighting the VB edge in panels (b) and (f). It is important to note that only in this effective band structure does the flat band develop a strong anisotropy, i.e., it can be found to the left of the VBM, corresponding to the $\Gamma$--$\mr{M}_1$ direction, but not to the right of the VBM, which corresponds to the $\Gamma$--$\mr{K}_1$ direction. A strong anisotropy with respect to the original crystal momentum $\vv{k}$ seems to be a generic feature of minibands that undergo strong moiré effects, as long as these bands are well separated from the local valley maximum.
This imposes a limitation on projected bands plotted along high-symmetry paths with respect to the monolayer BZ, since such a view cannot fully capture the information in different momentum directions.\\
Therefore, we provide this missing information, i.e., a two-dimensional band projection around the $\Gamma$-point for the three highest VBs (VB1, VB2, VB3), in the insets on the right-hand side of panels (b) and (f). A red color indicates strongly contributing crystal momenta, while the energy of the associated bands is omitted in this illustration. It can be seen that the momentum pattern of VB3 is highly anisotropic and develops nodes of nearly vanishing weight along the high-symmetry direction $\Gamma$--$\mr{K}_1$.
Regarding the CBM at the Q-point, the general evolution of the effective bands follows a similar trend as one approaches the local minimum. However, while this also leads to an emergent band gap, the band dispersion does not become as flat as it does at the $\Gamma$-point. Furthermore, the differences between R- and H-type become much more pronounced compared to the $\Gamma$-point, which can be understood from the fact that only the H-type twisted bilayer approaches inversion symmetry and exhibits degenerate bands across the entire monolayer BZs in the untwisted limit. Thus, the small but finite twist angle of $\SI{2.65}{\degree}$ breaks this inversion symmetry only slightly, which manifests itself in a relatively homogeneous splitting of two almost identical bands by $\sim\SI{1}{\milli\eV}$, as can be seen in the minibands of panel (g). There are yet more effects revealed by the effective bands induced by the stronger symmetry of H-type compared to R-type. In particular, for H-type, we find the effective band structure to be nearly symmetric in both directions, i.e., along the Q--$\Gamma$ direction and the Q--$\mr{K}_1$ direction --- a symmetry that is strongly broken for R-type.
\begin{figure*}[t]
\centering
\includegraphics[width=\textwidth]{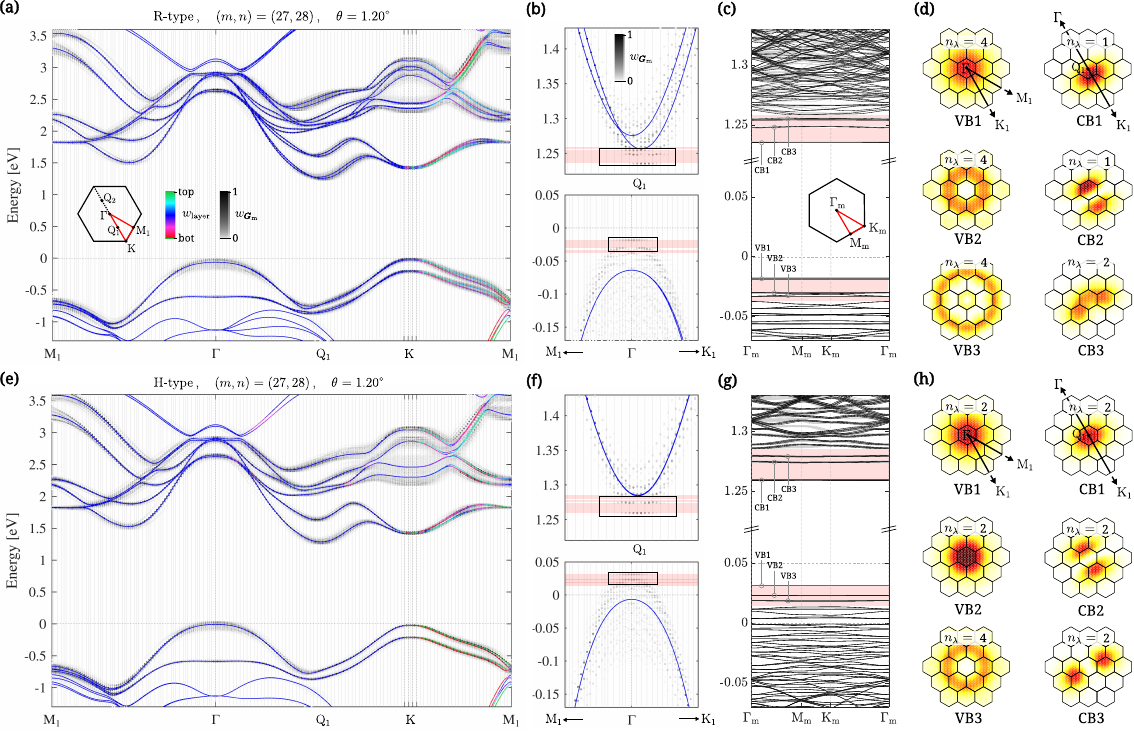}
\caption{\textbf{Electronic band structure of twisted bilayer \ce{MoSe2} for a twist angle of $\theta = \SI{1.20}{\degree}$.}\\
\textbf{(a) and (e):} Effective band structure along a high-symmetry path, analogous to Fig.~\ref{fig:bands_large_twist_1}(c), with the red path in the (nearly) untwisted monolayer BZ shown in panel (a). $\mr{K}_1$, $\mr{K}_\mr{t}$, and $\mr{K}_\mr{b}$ are collectively denoted as K, as they are not visually resolvable. Effective bands are shown as points of varying brightness (momentum weight), while on-site bands are solid lines with layer character encoded by color. Colormaps are shown in panel (a). Effective bands are computed after removing contributions from very low- or high-lying on-site bands, restricting the Hilbert space to 4 VB and 12 CB.\\
\textbf{(b) and (f):} Zoomed-in view of the effective band structure around the VB near the $\Gamma$-point and around the CB near the Q-point. For visual clarity, a modified grayscale is used for the effective bands and shown at the top of panel (b). The red regions indicate emergent energy gaps induced by real-space localization.\\
\textbf{(c) and (g):} Band structure along the red path in the mBZ, as shown in panel (c). VBs and CBs are $\Gamma$- and Q-derived, matching the effective bands in (b) and (f). To focus on these specific regions of the monolayer BZ, we make use of a truncation scheme described in the main text. For the CBs, additional light gray bands are shown, corresponding to truncation regions of symmetry-related Q-points. Only the bands corresponding to two out of six equivalent Q-points, labeled $\mr{Q}_1$ and $\mr{Q}_2$ in the inset of panel (a), are shown in black, as they map onto the effective bands of panels (b) and (f).\\
\textbf{(d) and (h):} 2D view of the momentum weights for the three highest mini VB groups (VB1–VB3) near $\Gamma$ and three lowest mini CB groups (CB1–CB3) near Q, with large weights in red. Colormaps are normalized separately for $\Gamma$- and Q-point regions. Energy and momentum ranges are indicated by black boxes in panels (b) and (f). Black hexagons denote the mBZs; the high-symmetry path is shown exemplarily. $n_{\lambda}$ is the number of quasi-degenerate bands per group. Momentum weights are averaged within each group.}
\label{fig:bands_small_twist_2}
\end{figure*}\noindent

\subsubsection{Approaching the untwisted limit}
\label{ssec:untwisted_limit}
For a twist angle of $\theta = \SI{1.20}{\degree}$, Fig.~\ref{fig:bands_small_twist_2} shows the effective band structure as well as the dispersion in the mBZ for both R- and H-type. Compared to $\theta = \SI{2.65}{\degree}$, the general tendency is that the energy window around the local valley extrema, within which the moiré Bloch states start to deviate from the on-site bands, increases. This can best be seen in the effective bands of panels (b) and (f), which display zoomed-in regions near the VBM and CBM of the total effective band structures shown in panels (a) and (e). Furthermore, while the mBZ becomes smaller with decreasing twist angle, the momentum distribution $w_{G_\mr{m}}$ of each individual Bloch state spreads over an increasing number of moiré cells. Both scaling effects combine to produce an effective band structure that is very densely filled with contributing states within a broad energy range around the respective on-site bands. This contrasts with the larger twist angle, where more structure can be identified within the effective bands. The most prominent difference for the small twist angle, in terms of the minibands shown in panels (c) and (g), are the increasingly flat bands near the band edge, accompanied by the formation of additional band gaps. For R-type, we find the VBM to be constituted by four near-degenerate bands, while for H-type we find only two spin-degenerate bands, with the lower VBs further separated. These two sets of states are denoted VB1 in panels (c) and (g). For the CBM, the difference compared to the larger twist angle is even more pronounced. While for the larger twist angle these states show a dispersion that is only slightly flattened compared to the on-site bands, we now obtain very flat bands and additional band gaps for the smaller twist angle, for both R- and H-type. Similar to the VBM, this leads to a series of well-separated and almost dispersionless minibands, which can be characterized by their momentum pattern.\\
As discussed before, a slice of this momentum pattern is already illustrated by the effective bands in panels (b) and (f), but the full information is revealed only by a two-dimensional view of the effective bands, which is shown in panels (d) and (h) for both VBM and CBM states. Clearly, the momentum patterns of the CBM show less symmetry than the momentum patterns of the VBM, since the CBM is associated with the Q-point, which imposes a preferred direction in momentum space. Interestingly, these momentum patterns show a particularly clear structure for the lowest three CBs, especially for H-type. While the lowest of these CBs exhibits a very simple s-like structure, the next two higher bands show p-like structures with well-defined symmetry axes aligned parallel and orthogonal to the $\Gamma$--$\mr{K}_1$ high-symmetry path of the effective band structure for the second and third CB, respectively. However, the two p-like momentum patterns are not associated with degenerate minibands, but instead show a small splitting due to the anisotropy of the Q-valley. The corresponding momentum patterns of R-type, shown in panel (d), exhibit a similar structure for the CBM. By contrast, for R-type, there is no quasi-spin degeneracy of each individual miniband, such that the momentum patterns are less symmetric than in H-type, due to non-trivial mixing between states of adjacent SOC-split branches.\\
Comparing the momentum patterns as well as the effective band structures of the two considered small twist angles shown in Fig.~\ref{fig:bands_small_twist_1} and Fig.~\ref{fig:bands_small_twist_2}, we identify the general evolution scheme that governs the untwisted limit: While for decreasing twist angle the momentum patterns generally spread out over an increasing number of moiré cells, this trend is overcompensated by the decreasing size of the mBZ. As a result, the momentum spread of each individual moiré Bloch state decreases in absolute terms, such that the original crystal momentum $\vv{k}$ becomes a \textit{better} quantum number as one approaches zero twist angle, consistent with $\vv{k}$ being an exact quantum number for the untwisted bilayer. Additionally, the flat bands increasingly mimic discrete energy levels and the corresponding band gaps decrease due to an increasing confinement length scale as the supercell grows. Both effects, i.e., the relative spread in momentum space and the reduced separation of discrete energy levels, combine to form an effective band structure that is densely filled with contributing states. At the same time, the finite width of these effective bands approximately covers the modulation of the exact band structures of the untwisted bilayer as one samples through different stackings, similar to our stacking analysis in Fig.~\ref{fig:band_struc_mod_R_1}. Of course, no specific stacking is preferred by the effective band structure in the untwisted limit, since the supercell necessarily encompasses all stackings to an equal amount as long as reconstructions are neglected. At first glance, this might seem like an incompatibility between the untwisted limit and an actually untwisted bilayer. However, from a practical point of view, this apparent contradiction is resolved by the fact that any experiment performed on an infinitely large superlattice must pick out one local region of the supercell, which corresponds to a locally well-defined stacking. Then, post-selecting only those Bloch states from the effective band structure of the untwisted limit that are localized within this particular local region of the supercell reduces the effective band structure to the known band structure of an untwisted bilayer with the selected stacking.

\section{Conclusion and Outlook}
In this work, we developed a Wannier-function-based microscopic description of twisted TMD homobilayers. The reciprocal-space formulation of interlayer coupling, as first proposed by Koshino, naturally combines with a Fourier interpolation between the Wannier Hamiltonians of untwisted bilayers with high-symmetry stacking. Thus, the leading-order interlayer coupling, which governs twisted bilayers at arbitrary twist angles, can be derived from only three DFT+Wannier calculations for untwisted bilayers per stacking type (R- and H-type). A further reduced model, optimized for high efficiency, requires only two independent DFT+Wannier calculations while already encompassing both R- and H-type. Furthermore, we showed how the resulting moiré Hamiltonian can be truncated around specific valleys of the monolayer BZ, thereby enabling highly efficient diagonalization that captures the dominant moiré effects. 
\\
\\We applied our model to twisted bilayer \ce{MoSe2} for both small and large twist angles.
In the latter case, it was demonstrated how the electronic properties could best be understood in terms of effective band structures. Although moiré effects are generally weaker in this regime, specific momenta remain sensitive to such moiré effects---a feature that is drastically more difficult to identify and explain in an exact band structure obtained in the mBZ.
The key result for small twist angles is the emergence of flat bands and energy gaps.
Here, our numerical results are in good agreement with calculations based on DFTB, while being computationally less demanding at the same time, such that smaller twist angles are within reach, as demonstrated for $\theta \approx \SI{1.2}{\degree}$.
In particular, the varying interlayer distance, which is intrinsically included in our model, already captures many features of the miniband dispersion that are usually attributed to atomic reconstruction. 
\\
\\The reciprocal-space formulation of the model provides useful insight into the dominant structure of moiré Bloch states. Thus, we found characteristic momentum patterns of the moiré Bloch states that were well localized around specific valleys of the individual monolayers --- an insight that could guide future improvements of the model, particularly for small twist angles where the mere focus on the energies of nearly dispersionless minibands might not provide enough information to meaningfully analyze deviations between the model and, e.g., DFT calculations. Such future improvements should focus particularly on reconstructions, which might become more important around the Q- and K-valleys than around the well-behaved $\Gamma$-valley. We emphasize that the reciprocal-space formulation of our model could still be retained in the presence of atomic reconstructions and might even guide their incorporation, since dominant contributions would manifest themselves in low-order Fourier components. These can be expressed as intralayer moiré off-site hopping that is short-ranged in reciprocal space but maps onto an effective long-range hopping in real space. Another interesting generalization of our model could address (twisted) TMD heterobilayers. While the model could be easily adapted to handle two monolayer BZs of different sizes, obtaining accurate hopping matrix elements for heterobilayers with mismatched lattice constants becomes more difficult, since even the untwisted structure has a much larger unit cell than the unit cells of the individual monolayers, unless strain is applied. Furthermore, due to the lower symmetry compared to homobilayers, twisted heterobilayers will generally exhibit a stronger spatial dependence of the interlayer band alignment.\\
\\Overall, the presented model, as well as its future generalizations, could provide a very useful foundation for the description of many-body phenomena in moiré structures, in which the dynamics of quasi-particles, such as moiré excitons, can be analyzed in close analogy to continuum approaches while still retaining much of the microscopic detail of the underlying DFT calculations.
\\
\\\textbf{Acknowledgements}
R.H. and A.S. acknowledge financial support from the Deutsche Forschungsgemeinschaft via SPP2244 (Project-ID: 443405595, STE 2943/1-2).
M.F. was supported through computational resources and services provided by Advanced Research Computing at the University of Michigan, Ann Arbor. ChatGPT 5.4, 5.5 (OpenAI), and Qwen3-30B-A3B (Alibaba) were used for minor improvements to text formulation and language.

\clearpage
\appendix
\onecolumngrid

\section*{Appendix}

\section{Symmetry relations for interlayer hopping}
\label{SI:h_inter_1}

\begin{figure}[htp]
\centering
\includegraphics[width=\textwidth]{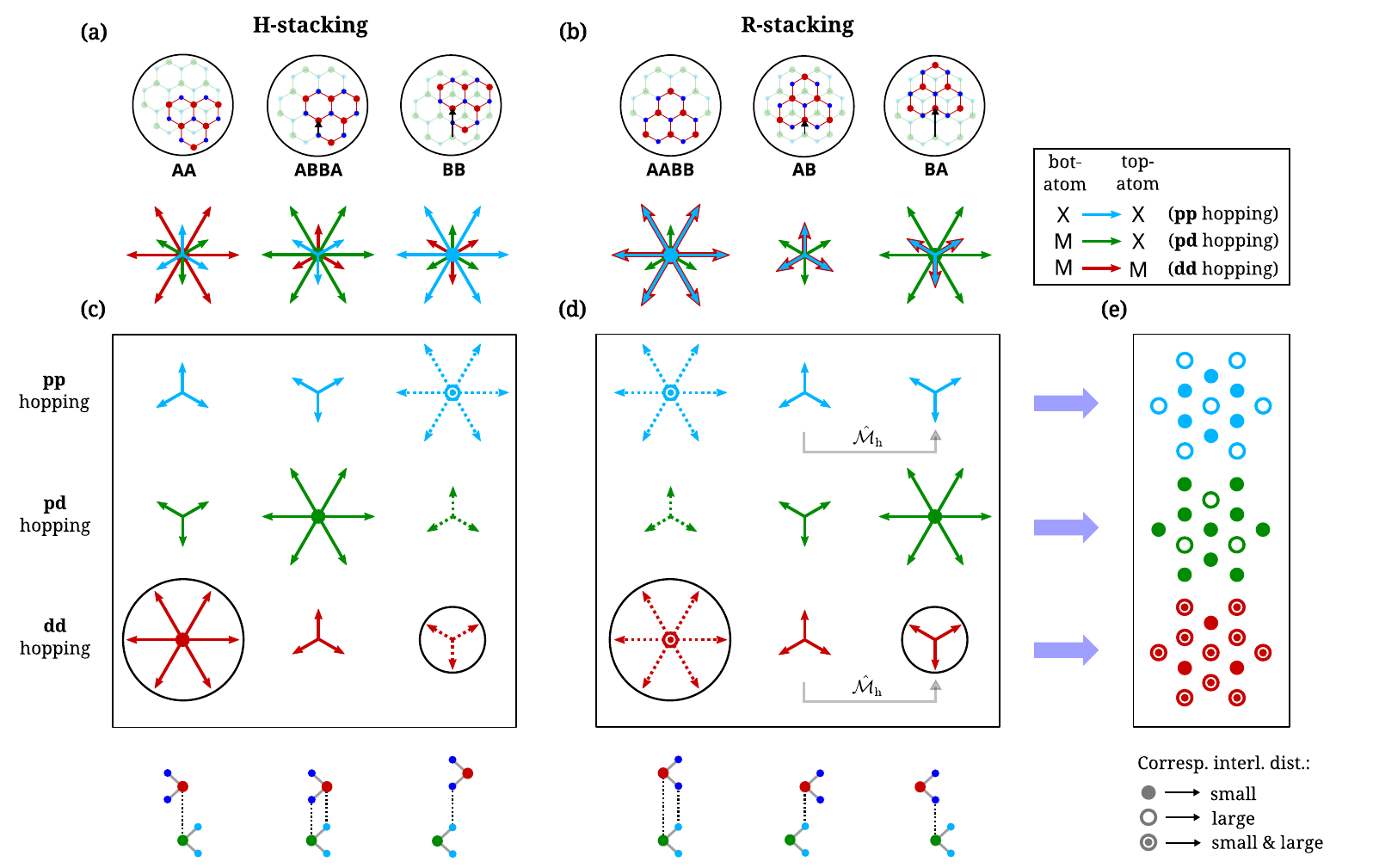}
\caption{
\textbf{Interlayer hopping vectors for the three high-symmetry stackings for both H-type and R-type.}
(a),(b): Top row: In-plane projection of the atomic positions for each stacking. Bottom row: Corresponding in-plane interlayer hopping vectors (with increasing length, starting from the nearest-neighbor case). The underlying atomic sites (and thus the implied orbitals) are encoded by color (see legend on the top right-hand side).
(c),(d): Grouping of the interlayer hopping vectors according to their associated stacking (columns) and involved orbitals (rows). An enhanced out-of-plane separation is indicated by dashed arrows and follows the side view shown at the bottom.
(e): Re-merging of the distinct interlayer hopping vectors separately for each orbital combination (color). The involved interlayer distance(s), encompassing both stacking types simultaneously, are encoded by different markers (see legend at the bottom).}
\label{fig:interlayer_hopping_1}
\end{figure}\noindent

\begin{figure}[t]
\centering
\includegraphics[width=\textwidth]{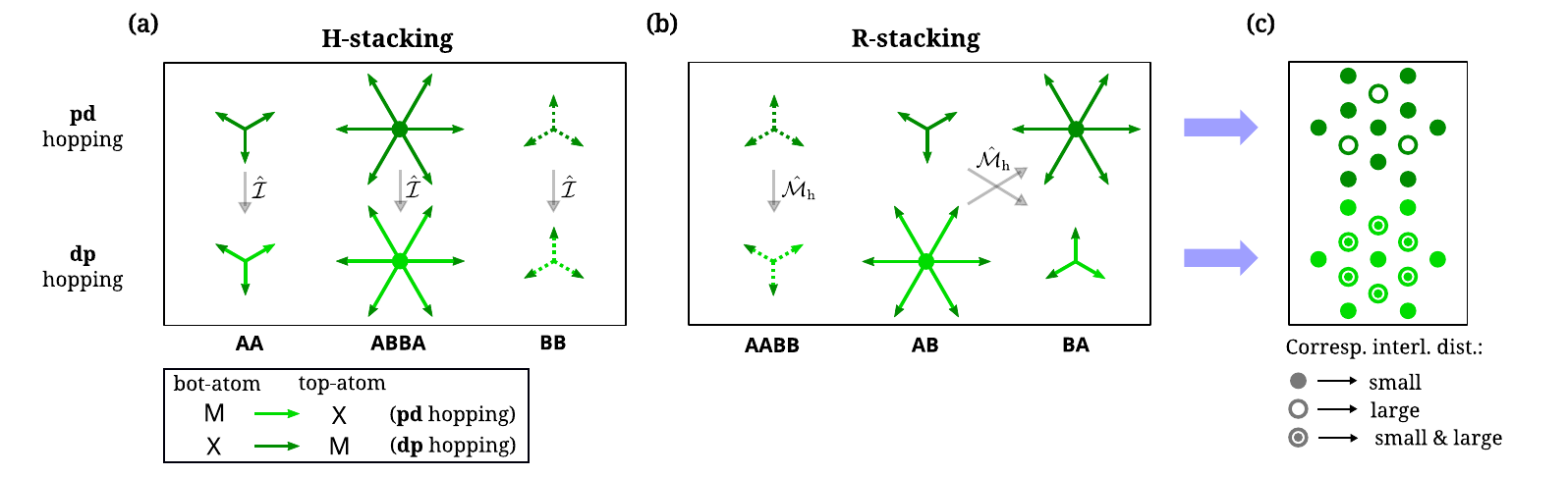}
\caption{
\textbf{Interlayer hopping vectors for the three high-symmetry stackings for both H-type and R-type.}
The schematic is similar to Fig.~\ref{fig:interlayer_hopping_1}(c),(d),(e), but focuses on the comparison between $pd$- and $dp$-hopping, which are symmetry-related in homobilayers. The specific symmetry operations involved are given by $\hat{\mathcal{I}}$ and $\hat{\mathcal{M}}_\mr{h}$, explained in the main text. Panel (c) shows one consistent set of interlayer distances that can be assigned to each hopping vector in the case of $pd$-hopping. In contrast, for $dp$-hopping, the panel shows doubly occupied points, indicating multiple interlayer distances for a single hopping vector, which results from combining R- and H-type.}
\label{fig:interlayer_hopping_2}
\end{figure}\noindent

For the proposed interpolation scheme, we are generally interested in the interlayer hopping matrix elements $h^\mr{tb}_{\alpha\beta}(\vv{\tilde{R}})$, defined on the merged hexagonal lattice $\vv{\tilde{R}} \in \mathcal{\widetilde{R}}$, as given by Eq.~(\ref{eq:R_union_set_1}). Crucially, this merging procedure relies on three distinct high-symmetry stackings $\vv{\delta}_i$, which can be taken from either H-type or R-type, as illustrated in Fig.~\ref{fig:interlayer_hopping_1}. For instance, let us focus on H-type. Panel (c) shows the in-plane projection of the interlayer hopping vectors for the three possible combinations of atomic sites within the involved monolayer unit cells. For example, the first row in panel (c) corresponds to hopping from a chalcogen atom in the bottom layer to a chalcogen atom in the top layer, associated with the overlap of two $p$-orbitals, and thus denoted as $pp$-hopping. The second and third rows concern $pd$- and $dd$-hopping, respectively. From the first to the last row, we generally expect decreasing hopping matrix elements based on the associated out-of-plane separation of the involved orbitals.\\
Besides this trivial out-of-plane separation, which is based on the positions of different atoms within each monolayer, the stacking can additionally influence the out-of-plane separation, as illustrated at the bottom of Fig.~\ref{fig:interlayer_hopping_1}. We find an enhanced interlayer distance for BB stacking due to the repulsion between aligned chalcogen atoms of the two monolayers. This is also reflected in the dashed appearance of the hopping vectors (arrows), which is exclusive to BB stacking (and AABB stacking for R-type).
Thus, to a first approximation, all six high-symmetry stackings can be assigned to one of two interlayer distances, which we denote by $d^\mathrm{min}$ and $d^\mathrm{max}$ in the following. Averaging over the DFT results for both stacking types yields the two values $d^\mathrm{min} \approx \SI{0.320}{\nano\meter}$ and $d^\mathrm{max} \approx \SI{0.371}{\nano\meter}$. The merging procedure, explained in Section~\ref{ssec:interpolation_scheme_1}, is illustrated in Fig.~\ref{fig:interlayer_hopping_1}(e) for each orbital combination separately. In each of the three cases, we arrive at the same hexagonal lattice with the reduced lattice constant $a/\sqrt{3}$. However, the correspondence between each individual point of this hexagonal lattice and the stacking depends on the specific orbitals under consideration. Consequently, the connection to the interlayer distance also depends on the orbitals, and we capture this by different markers, defined at the bottom of panel (e). For $pp$- and $pd$-hopping, this \textit{interlayer distance pattern} remains unchanged when going from H- to R-type. Only for $dd$-hopping do we find hopping vectors for which the interlayer distance depends on whether we consider H- or R-type. The critical stackings are circled in panels (c) and (d) and correspond to specific markers (circles with one infill point) in panel (e). However, as explained before, interlayer $dd$-hopping is weaker than the hopping processes involving $p$-orbitals. For this reason, one might hope that it is possible to derive $h^\mr{tb}_{\alpha\beta}(\vv{\tilde{R}})$ from either H- or R-type and use it universally to describe the other stacking type. The validity of such an approach is discussed in Section~\ref{ssec:stacking_type_trafos_2}.\\
We should also note another subtlety specific to $pd$-hopping. To see this, we first remark that Fig.~\ref{fig:interlayer_hopping_1} shows only the case of $pd$-hopping, but not that of $dp$-hopping. One might expect these two cases to be identical within a homobilayer, and indeed they are symmetry-related. However, the connection is not trivial, and we therefore provide a careful analysis in Fig.~\ref{fig:interlayer_hopping_2}. For H-type, when going from $pd$- to $dp$-hopping, the hopping vectors are indeed completely unaltered, as shown in Fig.~\ref{fig:interlayer_hopping_2}(a). For R-type, however, the different sets of hopping vectors are instead permuted among the three high-symmetry stackings. Naively, this breaks the consistent interlayer distance pattern across R- and H-type, as shown in panel (c). While for $pd$-hopping one can assign a unique interlayer distance to each hopping vector in panel (c), doubly occupied points occur for $dp$-hopping. Fortunately, this does not actually require fundamentally distinct $dp$-hopping matrix elements when comparing R- and H-type, since the $dp$-block can instead be derived entirely from the $pd$-block for each of the two stacking types separately. Due to the different symmetry properties of R- and H-type, the symmetry transformations needed for this operation differ, and we explain both of them in the following.\\
\\
For H-type, the transformation that generates $pd \rightarrow dp$ is particularly simple, since each of the three high-symmetry stackings satisfies inversion symmetry and, thus, the mapping of matrix elements does not alter the sublattice $\mathcal{R}_i$ under consideration. This is illustrated by the inversion operator $\hat{\mathcal{I}}$ in Fig.~\ref{fig:interlayer_hopping_2}(a). It introduces a factor of $+1$ for $d$-orbitals and a factor of $-1$ for $p$-orbitals, since these orbitals are symmetric and antisymmetric under inversion, respectively. Furthermore, panel (a) shows that this transformation relates identical hopping vectors in the $pd$- and $dp$-blocks and thereby does not appear to invert the hopping vector. In fact, the inversion of the hopping vector is compensated by the fact that we consider all interlayer hoppings only within the $h^\mr{tb}$ part of the interlayer Hamiltonian---a convenient restriction, since the corresponding $h^\mr{bt}$ part is implied by hermiticity. Panel (a) already summarizes these considerations: the action of $\hat{\mathcal{I}}$ (which also swaps the layers), as well as the Hermitian conjugation needed to remain within the $h^\mr{tb}$ part, manifests in both the reversed orbital order ($pd$ to $dp$) and the compensated inversion of the hopping vector. Thus, from an operational point of view, each gray arrow in panel (a) is implemented simply by the action of $\hat{\mathcal{I}}$ and Hermitian conjugation.\\
\\
For R-type, there is no corresponding symmetry that holds separately for all three high-symmetry stackings. However, for AABB stacking specifically, such a symmetry is given by the horizontal reflection $\hat{\mathcal{M}}_\mr{h}$ in the $xy$-plane, which effectively swaps the layers. Under this operation, $\hat{\mathcal{M}}_\mr{h}$ introduces a negative sign for the $d_{xz}$- and $d_{yz}$-orbitals, as well as for the $p_z$-orbitals. Furthermore, in contrast to inversion, a reflection is associated with a non-trivial transformation of spinors, whose spin part is represented by $i\hat{\sigma}_z$ for spin quantized along the $z$-direction. Consequently, basis states with spin up and spin down acquire additional phase factors of $+i$ and $-i$, respectively.
Following similar arguments to those discussed for inversion symmetry in the H-type case, we derive a simple rule for the transformation that generates $pd \rightarrow dp$, as indicated by the gray arrow in Fig.~\ref{fig:interlayer_hopping_2}(b) for AABB stacking: we simply apply $\hat{\mathcal{M}}_\mr{h}$, followed by Hermitian conjugation. The resulting matrix elements correspond to the $dp$-block, while the sublattice changes from $\mathcal{R}_1$ to $\mathcal{R}_2$. In contrast to H-type, this symmetry does not hold separately for the other two high-symmetry stackings, i.e., AB and BA stacking, but instead relates the two, as indicated by the crossing gray arrows in panel (b). This symmetry relation between AB and BA stacking is not exclusive to the hopping between $p$- and $d$-orbitals, but rather constitutes a strict symmetry relation between the two crystal structures. This explains why we only need to carry out two independent DFT+Wannier calculations for R-type, whereas H-type requires three.\\
\\
With these tools at hand, let us discuss how one can start from only the interlayer hopping matrix elements of R-type and derive the corresponding matrix elements for H-type. As a first approximation, to which we will return shortly, let us assume that interlayer hopping depends only on the in-plane hopping vector $\vv{\tilde{R}}$ and the associated interlayer distance. Then, any given interlayer distance pattern in Fig.~\ref{fig:interlayer_hopping_1}(e) that is unambiguous in the sense that no doubly occupied points (circles with infills) occur has only one associated set of interlayer hopping matrix elements, independent of the stacking type. As discussed previously, this is the case for $pp$- and $pd$-hopping. Consequently, we can derive these matrix elements from R-type and directly transfer them to H-type. Only for $dp$-hopping do we need a different procedure, since we have to derive two different sets of matrix elements, each corresponding to a different interlayer distance pattern specific to its stacking type, as illustrated in Fig.~\ref{fig:interlayer_hopping_2}(c) by doubly occupied points. The procedure is as follows: The two different sets of matrix elements are derived by applying stacking-type-dependent transformations to the $pd$-block, i.e., those transformations explained above and illustrated by gray arrows in Fig.~\ref{fig:interlayer_hopping_2}. This works because the problem of doubly occupied points in panel (c) arises only for the $dp$-block, but not for the $pd$-block. Having constructed these two different sets of matrix elements, the \textit{correct} one required for any given moiré structure must not merely be postulated, but is instead implied by the geometry of the moiré structure, i.e., by the interlayer distance pattern intrinsic to the relaxed structure. We formalize these stacking-type-dependent interlayer distance patterns in Section~\ref{SI:d_inter_1}. Of course, the same procedure also works the other way round, i.e., starting from H-type and deriving R-type. Only for $dd$-hopping do the two stacking types yield fundamentally distinct information in terms of interlayer hoppings, which cannot be recovered even by symmetry transformations, as can be seen at the bottom of Fig.~\ref{fig:interlayer_hopping_1}. When deriving H- from R-type, we are forced to work with the given interlayer distance pattern, although this implements the \textit{correct} interlayer distance only for sublattice $\mathcal{R}_1$. When deriving R- from H-type, we can at least ensure that the symmetry between AB and BA stacking is not broken by applying $\hat{\mathcal{M}}_\mr{h}$ in order to recover sublattice $\mathcal{R}_2$ from $\mathcal{R}_1$, as indicated by an arrow at the bottom of panel (d).\\
\\
As a remaining step, let us reflect on the assumption that, for a fixed interlayer distance pattern, the corresponding hopping matrix elements can simply be used interchangeably between R- and H-type. In general, this does not correctly restore the symmetry of both stacking types, which is especially noticeable when deriving H- from R-type, since a broken inversion symmetry also lifts the otherwise perfectly two-fold degeneracy of all bands. While we derived a similar model in which the interlayer hopping matrix elements were enforced to satisfy both symmetries strictly and simultaneously, i.e., $\hat{\mathcal{I}}$ and $\hat{\mathcal{M}}_\mr{h}$, this additional constraint leads to slightly worse results than the ones shown in the benchmark Fig.~\ref{fig:band_struc_mod_R_1}.
We therefore allow for what one might think of as \textit{symmetry-induced orbital relaxation}, which leads to additional differences between R- and H-stacking that go beyond mere differences in the interlayer distance pattern. For example, when deriving H- from R-type, we construct a slightly altered set of matrix elements even for $pp$-hopping, despite the fact that both stacking types share a common interlayer distance pattern for this specific orbital subblock. The symmetry is enforced by the same operation $\hat{\mathcal{I}}$ that we introduced to generate the $dp$- from the $pd$-block of H-type. Applied to $pp$-hopping between adjacent chalcogen layers, this symmetry yields a constraint for each sublattice $\mathcal{R}_i$ individually. In general, $pp$-hoppings derived from R-type break this symmetry only modestly, and it can be enforced by simply taking the average of the original matrix elements and those transformed by $\hat{\mathcal{I}}$. We apply this procedure to all orbitals of the interlayer Hamiltonian. While this post-symmetrization procedure introduces an additional dependence on the stacking type that goes beyond the distinct interlayer distance patterns, it is nevertheless systematic. That is, the matrix elements of one stacking type can, to a good approximation, be predicted from the adjacent stacking type by means of well-defined symmetry operations, without the need for any additional DFT calculations or fitting parameters.\\
\\
Finally, we comment on the impact of the aligned/anti-aligned atomic basis of each monolayer encountered for R- and H-type, respectively. While we neglect the relatively small orbital rotations in twisted bilayers, as discussed in the context of Eq.~(\ref{eq:h_intra_moire_1}), the $\frac{\pi}{3}$ rotation between the bottom and top layer, which distinguishes H- from R-type, should not be neglected in order to restore the correct symmetries of both stacking types and to remain consistent with the interlayer Hamiltonian discussed above. This remark can be ignored if one performs independent DFT+Wannier calculations for the two stacking types, but it becomes important for our benchmarking procedure, i.e., the prediction of H- from R-type, and vice versa. Following the atomic basis convention of Fig.~\ref{fig:merging_figure_1}(a) and (d), the two stacking types differ by a $\pi$-rotation of the top layer, while the bottom layer is kept fixed in its orientation.
The $\pi$-rotation is particularly simple to implement, since it can equivalently be regarded as two vertical reflections, one with respect to the $xz$-plane and the other with respect to the $yz$-plane. Each of them is constructed similarly to the reflection $\hat{\mathcal{M}}_\mr{h}$ discussed above. We associate their combined action, i.e., the $\pi$-rotation, with the operator $\hat{\mathcal{I}}_{xy}$, which takes $(x,y,z)$ to $(-x,-y,z)$.
Acting on the Wannier orbitals, the operator $\hat{\mathcal{I}}_{xy}$ introduces a factor of $(-1)$ for the $d_{xz}$- and $d_{yz}$-orbitals, as well as for the $p_x$- and $p_y$-orbitals. Additionally, the two spin components acquire complex phases of $+i$ and $-i$ for spin up and down, respectively, as discussed for $\hat{\mathcal{M}}_\mr{h}$.

\section{Modulation of the interlayer distance}
\label{SI:d_inter_1}
Within the reciprocal-space formulation of our model, the fundamental quantity of interest is the Fourier transform $\tilde{h}^\mr{tb}_{\alpha\beta}(\vv{q})$ of the combined interlayer Hamiltonian $h^\mr{tb}_{\alpha\beta}(\vv{\tilde{R}})$, as given by Eq.~(\ref{eq:h_union_1}) in the main text. By construction, $\tilde{h}^\mr{tb}_{\alpha\beta}(\vv{q})$ already contains the information on varying interlayer distance across different high-symmetry stackings, since the individual DFT+W90 calculations were performed for untwisted bilayers with relaxed interlayer distance. While, from an operational point of view, the resulting $\tilde{h}^\mr{tb}_{\alpha\beta}(\vv{q})$ is already very useful, the information on the varying interlayer distance is somewhat hidden within it. This section aims to provide a better understanding of how this information is implicitly contained in $\tilde{h}^\mr{tb}_{\alpha\beta}(\vv{q})$ by considering three-dimensional interlayer hopping vectors $\vv{\tilde{R}}^\mr{3D}_{\alpha\beta} := [\vv{\tilde{R}}, d_{\alpha\beta}(\vv{\tilde{R}})]$ instead of merely the in-plane component $\vv{\tilde{R}}$. In this way, we formalize how the distinct interlayer distance patterns of Section~\ref{SI:h_inter_1} for R- and H-type give rise to two distinct sets of matrix elements, which one might denote by $\tilde{h}^\mr{tb,R}_{\alpha\beta}(\vv{q})$ and $\tilde{h}^\mr{tb,H}_{\alpha\beta}(\vv{q})$. Furthermore, we provide a systematic way to generalize $\tilde{h}^\mr{tb}_{\alpha\beta}(\vv{q})$ to reduced modulations of the interlayer distance, which becomes important for small supercells, where the stacking-specific local regions of the supercell are not large enough to allow for the full relaxation corresponding to the untwisted structure. To make full use of this generalization, one would have to perform additional DFT+Wannier calculations for intermediate interlayer distances. While we do not pursue this route in the current work, we nevertheless provide a prototypical example of suppressed interlayer distance modulations by modeling interlayer $pp$-hopping between adjacent chalcogen layers with a continuous SK parametrization.
This approach can capture the dominant effects of suppressed interlayer distance modulations, since interlayer hopping between $p$-orbitals accounts for much of the strong sensitivity of the band structure to the interlayer distance, i.e., the energetic shift of the $\Gamma$- and Q-valley, as demonstrated in panels (d) and (h) of Fig.~\ref{fig:bands_small_twist_1}. The continuous SK parametrization is fitted to reproduce the given Wannier matrix elements for the high-symmetry stackings and is described in more detail in Section~\ref{SI:SK_pp_1}.\\
\\
In order to keep $\tilde{h}^\mr{tb}_{\alpha\beta}(\vv{q})$ as the fundamental quantity of interest, we are forced to work with a two-dimensional Fourier transform that maps $\{\vv{\tilde{R}}\} \rightarrow \{\vv{q}\}$. Nevertheless, in real space, we can still consider the hopping matrix elements $h^\mr{tb}_{\alpha\beta}(\vv{\tilde{R}})$ as functions of three-dimensional hopping vectors $\vv{\tilde{R}}^\mr{3D}_{\alpha\beta}$, as long as there is a definite correlation between the in- and out-of-plane components, given by $d_{\alpha\beta}(\vv{\tilde{R}})$. In this more extensive notation, the real-space hopping matrix elements may be written as $h^\mr{tb}_{\alpha\beta}(\vv{\tilde{R}}^\mr{3D}_{\alpha\beta})$ with $\vv{\tilde{R}}^\mr{3D}_{\alpha\beta} := [\vv{\tilde{R}}, d_{\alpha\beta}(\vv{\tilde{R}})]$. As the notation $d_{\alpha\beta}(\vv{\tilde{R}})$ for the $\vv{\tilde{R}}$-dependent interlayer distance already suggests, this dependence varies with the orbitals $\alpha,\beta$ under consideration. This is exactly what we depicted as distinct interlayer distance patterns for the individual orbital subblocks in Fig.~\ref{fig:interlayer_hopping_1}(e). While the function $\vv{\tilde{R}}^\mr{3D}_{\alpha\beta} = \vv{f}(\vv{\tilde{R}})$ does not carry direct physical meaning, in the sense that one certainly cannot expect atomic positions to be modulated this drastically as $\vv{\tilde{R}}$ changes, we can nevertheless interpret it. Geometrically, it is the direct result of our procedure for combining multiple stackings into a single set of matrix elements, as depicted in Fig.~\ref{fig:interlayer_hopping_1}. For a twisted bilayer with small twist angle, this captures the fact that certain interlayer hopping vectors $\vv{\tilde{R}}$ occur only in specific local regions of the supercell, which in turn correspond to a specific interlayer distance. In reciprocal space, $\tilde{h}^\mr{tb}_{\alpha\beta}(\vv{q})$ does not feature any relation between specific $\vv{q}$ and specific interlayer distances. Instead, large variations in the interlayer distance generally lead to enhanced hopping amplitudes $\tilde{h}^\mr{tb}_{\alpha\beta}(\vv{q})$ at large momenta outside the monolayer BZs, i.e., for $\vv{q} \notin \mr{mBZ}_\mr{ext}$. As discussed in Section~\ref{ssec:twisted_TB_1}, such matrix elements are directly associated with moiré off-site hopping and thereby with localization effects. This qualitative behavior is also expected from the continuum-model perspective, since a large variation of the interlayer distance generally results in a relatively deep moiré potential. Next, let us be more specific about the functional dependence of $d_{\alpha\beta}(\vv{\tilde{R}})$. For this purpose, we write
\begin{align}
d_{\alpha\beta}(\vv{\tilde{R}}) = d^0_{\alpha\beta}(\vv{\tilde{R}}) + \Delta d_{\alpha\beta}\,,
\end{align}
where $d^0_{\alpha\beta}(\vv{\tilde{R}})$ denotes the interlayer distance of adjacent chalcogen layers, and $\Delta d_{\alpha\beta}$ is the trivial additional interlayer distance arising purely from the thickness $h$ of the individual monolayers, which becomes relevant only if we go beyond nearest-neighbor hopping in the out-of-plane direction (thus, e.g., for $pd$- and $dd$-hopping).
The term $\Delta d_{\alpha\beta}$ depends only on the atoms associated with $\alpha$ and $\beta$, such that we define the function $\mr{atom}(\alpha) \in \{\mr{M},\mr{X}_1,\mr{X}_2\}$ (with the $z$-coordinate of $\mr{X}_1$ greater than the one of $\mr{X}_2$). As before, we take $\alpha$ and $\beta$ to correspond to the top and bottom layer, respectively, which yields:
\begin{align}
\Delta d_{\alpha\beta} = h \left( \frac{1}{2} \delta_{\mr{atom}(\alpha),\mr{M}} + \delta_{\mr{atom}(\alpha),\mr{X}_1} + \frac{1}{2} \delta_{\mr{atom}(\beta),\mr{M}} + \delta_{\mr{atom}(\beta),\mr{X}_2} \right) \,.
\end{align}
To understand the physical origin of $d^0_{\alpha\beta}(\vv{\tilde{R}})$, we first recall that, at least for large supercells, we can estimate the modulation of the interlayer distance $d^0(\vv{r})$ as a function of the position $\vv{r}$ within the supercell based on different stackings for the untwisted bilayer. For this purpose, it is convenient to define the local region corresponding to the largest interlayer distance, i.e., BB and AABB for H- and R-type, respectively, as the origin of the supercell. We will use this convention to formulate an explicit model for the modulation $d^0(\vv{r})$ of the interlayer distance, which ultimately results in expressions for the interlayer distance patterns $d^0_{\alpha\beta}(\vv{\tilde{R}})$ presented in Eq.~(\ref{eq:d_final_1p1}). Once these patterns have been derived, the convention no longer appears explicitly in our model. In particular, one can still use the atomic basis vector conventions defined in panels (a) and (d) of Fig.~\ref{fig:merging_figure_1}. In that case, real-space wave functions derived from the eigenvectors of the presented Wannier model are defined with respect to a different origin, i.e., AA and AABB stacking for H- and R-type, respectively. Nevertheless, as far as the modulation $d^0(\vv{r})$ is concerned, we stick with the first coordinate convention (BB and AABB at $\vv{r} = \vv{0}$). In this convention, $\vv{r} = \vv{0}$ corresponds to the largest interlayer distance, i.e., $d^\mr{max}$. Consequently, the smallest interlayer distance, denoted by $d^\mr{min}$, corresponds to the two remaining high-symmetry stackings, located at the relative positions $\vv{r}/a_\mr{m} = [1/\sqrt{3},0]$ and $\vv{r}/a_\mr{m} = \frac{1}{2} [1/\sqrt{3},1]$ within the supercell of lattice constant $a_\mr{m}$.
Given these basic constraints, we model the interlayer distance as:
\begin{align}
d^0(\vv{r}) = d^\mr{min} + \frac{2}{3} d^\mr{mod} (1-\eta(\theta)) + d^\mr{mod} \eta(\theta) (1 - |\tilde{f}_0(\vv{r})|^2) \,.
\label{eq:d_ansatz_1}
\end{align}
The first two terms implement an offset to the interlayer distance modulation, which depends on the twist angle in order to ensure that the mean interlayer distance over the supercell remains constant regardless of the twist angle.
The third term implements the spatial modulation by making use of the first-order Fourier sum:
\begin{align}
\tilde{f}_0(\vv{r}) = \frac{1}{3} \left( 1 + \expi{\vv{b}_\mr{m}^1 \cdot \vv{r}} +\expi{\vv{b}_\mr{m}^2 \cdot \vv{r}} \right) \,.
\label{eq:f_mod_1}
\end{align}
Here, $\vv{b}_\mr{m}^1$ and $\vv{b}_\mr{m}^2$ denote the reciprocal lattice vectors of the moiré lattice. Within Eq.~(\ref{eq:d_ansatz_1}), we include a twist-angle dependence via the scaling function $\eta(\theta)$. For $\theta \rightarrow \SI{0}{\degree}$, we expect $\eta \approx 1$, indicating that the full range of the interlayer modulation $d^\mr{mod}$, derived from the untwisted case, is explored across the supercell. We assume $\eta(\theta)$ to be symmetric across the two stacking types, such that the limit $\theta \rightarrow \SI{60}{\degree}$ does not have to be discussed separately. This regime of fully relaxed interlayer distances is known to be valid at least for $\theta \lesssim \SI{3.9}{\degree}$~\cite{vitale2021flat}. As the twist angle increases and the size of the supercell decreases, a competition emerges between energetically favored interlayer distances and the intralayer strain within each monolayer that necessarily accompanies a spatially varying interlayer distance in a finite supercell. Consequently, there are two twist-angle regimes governing the qualitative modulation of the interlayer distance: For sufficiently small twist angles, the amplitude of the modulation is limited by the interlayer distances found across the untwisted bilayers, i.e., $d^\mr{mod}$, whereas for large twist angles, the induced intralayer strain is the limiting factor for the reduced modulation amplitude, i.e., $\eta(\theta) d^\mr{mod}$. While the transition between these two regimes leads to a non-trivial angle dependence of the suppression factor $\eta(\theta)$, the fully strain-limited regime is rather simple to describe. We assume this regime to be valid approximately for $\theta \gtrsim \SI{7.3}{\degree}$~\cite{vitale2021flat}. To estimate the suppression factor within this regime, we assume the induced intralayer strain to be constant as a function of the twist angle $\theta$, such that $\eta(\theta)$ scales linearly with the size of the supercell. Thus, given a reference twist angle $\theta_0$, which also lies within the discussed linear-scaling regime, we have:
\begin{equation}
\frac{\eta(\theta)}{\eta(\theta_0)} = \frac{a_\mr{m}(\theta)}{a_\mr{m}(\theta_0)} = \frac{2m+1}{2m_0+1} \,.
\end{equation}
In the last step, we assumed commensurate twist angles determined by Eq.~(\ref{eq:com_angles_1}) with $|n-m|=1$, in which case the size of the supercell scales with $2m+1$. The twist angle $\theta$ corresponds to $(m,m+1)$, while $\theta_0$ corresponds to $(m_0,m_0+1)$. This allows us to calculate the suppression factor via:
\begin{equation}
\eta(\theta) = \frac{2m+1}{2m_0+1} \eta_0 \,.
\end{equation}
Based on the results of Vitale et al.~\cite{vitale2021flat}, we estimate $\eta_0 = \eta(\theta_0) \approx 0.6$ for $\theta_0 \approx \SI{7.34}{\degree}$, which corresponds to $m_0 = 4$. For the three large twist angles considered in this work, shown in Fig.~\ref{fig:bands_large_twist_1} and corresponding to $m_0 = 1,2,3$, this yields three suppression factors of $\eta \approx 0.2$, $\eta \approx 0.33$, and $\eta \approx 0.47$, which have been used to calculate the interlayer $pp$-hopping in the presented band structures.\\
\\
Finally, we recall that there is a mapping between the relative position $\vv{r}/a_\mr{m}$ in the supercell and the stacking vector $\vv{\delta}$, as illustrated in Fig.~\ref{fig:scheme}. The stacking vector, in turn, is related to a subset of interlayer hopping vectors $\vv{\tilde{R}}$ (with the subsets given by the previously defined sublattices $\mathcal{R}_i$), once two Wannier orbitals $\alpha,\beta$ between which interlayer hopping is considered have been specified. For readability, let us assume short vectors $\vv{\tilde{R}}$ that are contained in the unit cell of the untwisted bilayer. Then, normalizing $\vv{\tilde{R}}$ with respect to this unit cell of size $a$, we can write
\begin{align}
\frac{\vv{r}}{a_\mr{m}} = R_{\pi/6} \left( \frac{\vv{\tilde{R}} + \vv{\delta}_{i(\alpha,\beta)}}{a} \right) \,,
\label{eq:connect_r_R_1}
\end{align}
where $R_{\pi/6}$ denotes a rotation matrix for an angle of $\SI{30}{\degree}$. The vector $\vv{\delta}_i$ corresponds to one of the three high-symmetry stackings and must be chosen appropriately depending on the orbital combination $\alpha,\beta$. For example, for $pp$-hopping, Fig.~\ref{fig:interlayer_hopping_1} shows that the stacking at the supercell origin, which we have defined to be BB and AABB for H- and R-type, respectively, corresponds to $\vv{\tilde{R}} = \vv{0}$. Thus, since they already match the origin naturally, we do not need an additional shift in this case, which implies $\vv{\delta}_i = \vv{0}$. Similarly, the mapping for any orbital combination $\alpha,\beta$ can be determined from Fig.~\ref{fig:interlayer_hopping_1} and Fig.~\ref{fig:interlayer_hopping_2}. Furthermore, the procedure can be formalized such that the mapping can be summarized comprehensively in a table. For this purpose, we use Eq.~(\ref{eq:connect_r_R_1}) to express $\vv{r}$ in terms of $\vv{\tilde{R}}$ within Eq.~(\ref{eq:d_ansatz_1}). This yields the final result for the modulation of the interlayer distance as a function of the in-plane interlayer hopping vector $\vv{\tilde{R}}$:
\begin{align}
d^0_{\alpha\beta}(\vv{\tilde{R}}) &= d^\mr{min} + \frac{2}{3} d^\mr{mod} (1-\eta(\theta)) + d^\mr{mod} \eta(\theta) (1 - |f_M(\vv{\tilde{R}})|^2) \,,
\label{eq:d_final_1p1}\\
f_M(\vv{\tilde{R}}) &= \frac{1}{3} \left( 1 + \expi{(\vv{b}_1 \cdot \vv{\tilde{R}} + \frac{2\pi}{3}M)} +\expi{(\vv{b}_2 \cdot \vv{\tilde{R}} + \frac{4\pi}{3}M)} \right)
\,,\quad\text{with}\quad M = M_{\alpha\beta}^{\mr{type}(\theta)} \,.
\label{eq:d_final_1p2}
\end{align}
Here, $M_{\alpha\beta}^{\mr{type}(\theta)} \in \{-1,0,1\}$ implements a translation of the modulation function $f_M(\vv{\tilde{R}})$ and thereby plays the role of an additional shift $\vv{\delta}_i$. The value of $M$ depends on the orbitals and the stacking type under consideration, as discussed previously. Therefore, we introduce the \textit{stacking type function} $\mr{type}(\theta)$, which yields R-type for $\SI{0}{\degree} \leq \theta < \SI{30}{\degree}$ and H-type for $\SI{30}{\degree} \leq \theta \leq \SI{60}{\degree}$. We note that this definition does not impose any unphysical discontinuity at $\theta = \SI{30}{\degree}$, as long as $\eta(\theta)$ vanishes for $\theta \approx \SI{30}{\degree}$.
The modulation function $f_M(\vv{\tilde{R}})$, given by Eq.~(\ref{eq:d_final_1p2}), makes use of the reciprocal lattice of an untwisted monolayer, spanned by the basis vectors $\vv{b}_1$ and $\vv{b}_2$. Defining them as $\vv{b}_1 = [0,\frac{4\pi}{\sqrt{3}a}]^\mr{T}$ and $\vv{b}_2 = R_{\pi/3} \vv{b}_1$, the mapping underlying $M_{\alpha\beta}^{\mr{type}(\theta)}$ can be determined from Fig.~\ref{fig:interlayer_hopping_1} and Fig.~\ref{fig:interlayer_hopping_2} and is presented in Table~\ref{tab:M_mapping_1}. Using these $M$ values, the resulting modulation $d^0_{\alpha\beta}(\vv{\tilde{R}})$ of the interlayer distance reproduces exactly the patterns of Fig.~\ref{fig:interlayer_hopping_1}(e) in the case of small twist angles, which imply $\eta = 1$. If we were interested only in this case, we could equally well omit any explicit modeling of the interlayer distance and simply use the combined set of matrix elements derived from the high-symmetry stackings of the untwisted case. Then, the correct dependence between the interlayer hopping vector and the interlayer distance would be implicit in this combined set, as discussed at the beginning of this section.
\begin{table}[t]
\centering
\begin{tabular}{c|cc}
& H & R \\
\hline
$pp$ &  $0$ &  $0$ \\
$pd$ & $+1$ & $+1$ \\
$dp$ & $+1$ & $-1$ \\
$dd$ & $-1$ &  $0$
\end{tabular}
\caption{Definition of the integer values of $M_{\alpha\beta}^{\mr{type}(\theta)}$ as used in the modulation function (\ref{eq:d_final_1p1}) of the interlayer distance. The rows correspond to different orbital subblocks and thus to $\alpha\beta$. The columns specify the two values that the stacking-type function $\mr{type}(\theta)$ can take, i.e., H and R.}
\label{tab:M_mapping_1}
\end{table}\\
\\
We note that for twist angles $\theta \lesssim \SI{6}{\degree} - \SI{7}{\degree}$ (slightly lower for most other TMD bilayers), atomic reconstructions occur, which affect both the monolayer geometry itself and the modulation $d^0(\vv{r})$ of the interlayer distance~\cite{nielsen2023accurate,li2024relaxation}. While the inclusion of both effects is beyond the scope of this work, we nevertheless point out conceptual differences between them. A change in the monolayer geometry breaks the original translation symmetry of the individual monolayers and thus introduces moiré off-site hopping even within a single monolayer, whereas our current model includes only \textit{interlayer} moiré off-site hopping. Furthermore, such reconstructions are known to form rather sharply separated stacking domains~\cite{nielsen2023accurate,cao2022interlayer,rosenberger2020twist,rupp2023imaging}. Thus, moiré off-site hopping induced by such reconstructions is expected to exhibit higher-order momentum contributions, which can only be captured if $\widetilde{\mr{BZ}}$ is further enlarged. Similarly, when reconstructions occur, the interlayer distance is modulated more abruptly. One might attempt to capture this effect by including higher-order terms in the modulation function given by Eq.~(\ref{eq:d_final_1p2}). However, it is important to note that this increase in order has a meaningful impact within our model only if the grid $\vv{\tilde{R}}$ of all considered interlayer hopping vectors is sampled more finely accordingly. Only then can we capture the more abrupt modulation of the interlayer distance within the reciprocal hopping matrix elements $\tilde{h}^\mr{tb}_{\alpha\beta}(\vv{q})$, where $\vv{q}$ now runs over a further enlarged $\widetilde{\mr{BZ}}$, as explained previously. While the impact of such improvements to our model should be quantified in future studies, our results for small twist angles presented in Section~\ref{ssec:bands_small_twist_1} suggest that the qualitative effects on the miniband dispersion may be relatively modest. This can be explained from a perturbative perspective, in which moiré effects tend to modify the dispersion of on-site bands: moiré off-site hopping of increasing order couples on-site states with increasingly different energies, at least near the valley extrema where moiré effects dominate. This increasing energy mismatch leads to a decreasing impact of such higher-order hopping processes on the dispersion.

\section{Slater-Koster parametrization for $p$-orbitals}
\label{SI:SK_pp_1}
\begin{figure}[t]
\centering
\includegraphics[width=0.6\textwidth]{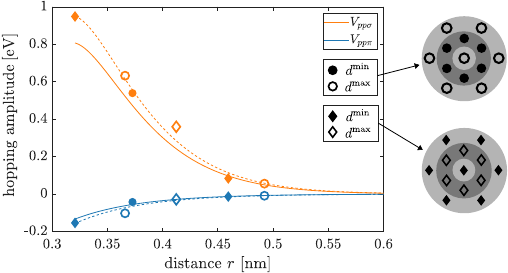}
\caption{\textbf{Spatial decay of the SK parameters for interlayer $pp$-hopping as a function of distance.} SK parameters for $\sigma$- and $\pi$-bonds are shown by orange and blue data points and lines, respectively. The DFT+Wannier-derived data points (taken from H-type) are shown with or without infill, depending on their interlayer distance, which can be roughly grouped into a smaller value $d^\mr{min}$ and a larger value $d^\mr{max}$. For each bonding type, three such data points are shown, corresponding to the three groups of interlayer hopping vectors with the shortest in-plane components $\vv{\tilde{R}}$, as indicated by the three gray regions in the upper inset on the right-hand side. The structure of this inset follows the interlayer distance pattern shown at the top of Fig.~\ref{fig:interlayer_hopping_1}(e). Additional data points are depicted in a similar way as diamond markers. They represent an estimate for the hopping parameters corresponding to an inverted interlayer distance pattern, shown in the lower inset on the right-hand side. The dashed and solid lines show fits to the data points, which are explained in more detail in the main text.}
\label{fig:SK_decay_1}
\end{figure}\noindent
In contrast to interlayer $pd$- and $dd$-hopping, interlayer $pp$-hopping matrix elements of the Wannierized DFT band structure follow a SK scheme quite accurately. A good indicator of the compatibility with the SK scheme is the agreement of the corresponding SK matrix elements with the Wannier matrix elements for the six shortest hopping vectors, corresponding to the sublattices $\mathcal{R}_1$ and $\mathcal{R}_2$, i.e., the ring of six filled blue points in Fig.~\ref{fig:interlayer_hopping_1}(e). Note that the same schematic interlayer distance pattern can also be found in the upper inset on the right-hand side of Fig.~\ref{fig:SK_decay_1}. For instance, we can construct the $3\times3$ subblock for interlayer $pp$-hopping between adjacent chalcogen layers according to the SK scheme for these specific hopping vectors, which is fully determined by the two SK parameters $V_{pp\sigma}$ and $V_{pp\pi}$~\cite{slater_koster}.
In this case, the relative deviation between the SK-derived hopping matrix elements and the Wannierized matrix elements is below $\SI{7}{\percent}$, which corresponds to $\sim\SI{30}{\milli\eV}$ for both stacking types. Having verified this compatibility, we proceed to estimate the distance dependence of both SK parameters based on the first three sets of interlayer hopping vectors with distinct lengths, as indicated by the three gray regions in the upper inset on the right-hand side of Fig.~\ref{fig:SK_decay_1}. The corresponding three pairs of SK parameters are shown as orange and blue dots for $V_{pp\sigma}$ and $V_{pp\pi}$, respectively. The dots are shown without infill in the cases where the corresponding interlayer distance is increased compared to the mean interlayer distance, consistent with the schematic shown in the upper inset. Furthermore, Fig.~\ref{fig:SK_decay_1} shows three additional data points per bonding type, depicted by diamond markers. They provide an initial estimate for the remaining hopping amplitudes that would be found for an inverted interlayer distance pattern, as shown in the lower panel on the right-hand side. They are estimated by a uniform scaling of the hopping amplitudes of the original interlayer distance pattern (shown in the upper inset) such that the VBM at the $\Gamma$-point remains approximately constant across all high-symmetry stackings, as long as the interlayer distance is held constant. We find a scaling factor of $\sim 1.5$ between hopping amplitudes for small and large interlayer distance in order to satisfy this criterion approximately. Thus, we have six data points per bonding type that guide an analytic continuation of the decay of the two SK parameters. In order to obtain such an analytic continuation, we fit functions of the form 
\begin{equation}
V_{pp}(r) = (a r + b) \expr{-\gamma r} \,,
\label{eq:SK_decay_1}
\end{equation}
which is motivated by the exponential decay expected for hopping matrix elements between localized atomic-like orbitals, together with a low-order polynomial prefactor that provides additional flexibility at shorter distances. The results of this fit are shown as dashed lines in Fig.~\ref{fig:SK_decay_1}, separately for the two bonding types. They serve as the starting point for obtaining the final decaying functions, shown as solid lines, which are optimized in a similar way as the diamond points discussed before: they are chosen such that the VBM at the $\Gamma$-point remains approximately constant across all high-symmetry stackings, as long as the interlayer distance is held constant. For this purpose, we allow for a uniform scaling of the parameters $a$ and $b$ of Eq.~(\ref{eq:SK_decay_1}) with respect to the initial parameters corresponding to the dashed lines. In this way, we obtain the final parameters $a=\SI{7.60e4}{\electronvolt\per\nano\meter}$, $b=\SI{-2.12e4}{\electronvolt}$, and $\gamma=\SI{25.81}{\per\nano\meter}$ for $V_{pp\sigma}(r)$, and $a=0$, $b=\SI{-29.6}{\electronvolt}$, and $\gamma=\SI{16.84}{\per\nano\meter}$ for $V_{pp\pi}(r)$. These parameters are derived from the DFT data for H-type bilayers, but also generalize well to the description of R-type bilayers.

\section{Resonant moiré band splitting near the $\Gamma$-point}
\label{SI:moire_band_splitting_1}
As discussed in Section~\ref{ssec:bands_large_twist_1} in the context of the extended zone scheme, the three $\mr{K}_\mr{m}$-points closest to the monolayer $\Gamma$-point hybridize strongly via moiré off-site hopping, which in turn gives rise to the moiré band splitting visible in the insets of Fig.~\ref{fig:bands_large_twist_1}(a) and (b). Here, we analyze this band splitting in a minimal basis, which can be thought of as the perturbative treatment of $h^{\mr{tb},\mr{off}}_{\vv{G}_\mr{m} \vv{G}_\mr{m}\p}(\vv{K}_\mr{m})$ in the basis of three on-site states $\ket{\vv{\Gamma}_i,\lambda_\mr{on}}$ with $i = 1,2,3$. The three $\vv{\Gamma}_i$ are symmetry related by the $C_3$-symmetry and $\lambda_\mr{on}$ denotes the on-site band index. In Fig.~\ref{fig:off_site_hopping_1}(c), all three points are labeled as $\Gamma_1$. Now, within the vector notation $\vv{\Gamma}_i$, we consider the $\Gamma_1$ point of Fig.~\ref{fig:off_site_hopping_1}(c) with the largest $k_y$-component as the vector $\vv{\Gamma}_1$, and then proceed in mathematically positive direction to generate $\vv{\Gamma}_2 = C_3 \vv{\Gamma}_1$ and $\vv{\Gamma}_3 = (C_3)^2 \vv{\Gamma}_1$. In principle, the on-site band index $\lambda_\mr{on}$ can be chosen arbitrarily, but our numerical results show a particularly interesting effect for the highest two (quasi spin-degenerate) VBs near the $\Gamma$-point, as discussed in Section~\ref{ssec:bands_large_twist_1}. Furthermore, for R-type, we can make use not only of the $C_3$-symmetry but also of the $C_2^y$-symmetry, i.e., a $\pi$-rotation around the $y$-axis, in the coordinate system defined in Fig.~\ref{fig:merging_figure_1}(d), with the $z$-axis along the out-of-plane direction. While Fig.~\ref{fig:merging_figure_1}(d) shows only the untwisted approximations to a local region within a supercell, we note that the $C_2^y$-symmetry remains exact even for a twisted R-type bilayer. In the basis spanned by $\vv{\Gamma}_i$, the $C_3$- and $C_2^y$-rotations can be expressed as
\begin{equation}
C_3 =
\begin{pmatrix}
0 & 0 & -1 \\
-1 & 0 & 0 \\
0 & -1 & 0
\end{pmatrix} \,,\quad
C_2^y =
\begin{pmatrix}
i & 0 & 0 \\
0 & 0 & i \\
0 & i & 0
\end{pmatrix} \,,
\label{eq:sym_model_1}
\end{equation}
respectively,
where $C_2^y$ effectively acts as a reflection with respect to the $k_y$-axis, since our basis states are defined only in a two-dimensional vector space, without explicitly including the out-of-plane direction. The negative entries in the matrix for $C_3$ are required in order to reproduce the transformation behavior $(C_3)^3 = -1$ of spin-$1/2$ Bloch states. Similarly, we introduce imaginary matrix elements for $C_2^y$ in order to satisfy $(C_2^y)^2 = -1$. Furthermore, one can easily verify that $C_3$ and $C_2^y$ combine in a way that is consistent with the point-group symmetry. In particular, $C_2^y$ can be used to effectively reverse the rotation direction of $C_3$, i.e., $C_2^y C_3 (C_2^y)^\dagger = (C_3)^\dagger$. In order to obtain the structure of the moiré off-site hopping Hamiltonian $H_\mr{m}^\mr{off}$ in the given basis, we can make use of the three hopping processes depicted in Fig.~\ref{fig:off_site_hopping_1}(c). For example, we see that $\vv{\Gamma}_1$ couples to $\vv{\Gamma}_2$, and we characterize the corresponding coupling strength by the hopping parameter $t^\ast$. Exploiting the $C_3$ symmetry of the three shown hopping processes, this is the only hopping parameter we need, and together with the constraint of hermiticity we find:
\begin{equation}
H_\mr{m}^\mr{off} =
\begin{pmatrix}
0 & t & t^\ast \\
t^\ast & 0 & t \\
t & t^\ast & 0 \\
\end{pmatrix} \,.
\label{eq:H_model_1}
\end{equation}
Strictly speaking, the three involved hopping processes are symmetric only up to complex phases, which we have set to unity in (\ref{eq:H_model_1}). These phases can be absorbed into a unitary transformation, such that the eigenvalues of $H_\mr{m}^\mr{off}$ remain unchanged. By contrast, the corresponding eigenvectors do change, but in a way that can be expressed by simply remapping their assignment to the eigenvalues. We account for this effect in the mapping between the eigenvectors and their corresponding real-space localizations, which will be discussed at the end of this Section. The origin of these additional complex phases is two-fold. The first contribution results from the plane-wave factor within the interlayer Hamiltonian (\ref{eq:h_inter_moire_1}), associated with the atomic basis vectors $\vv{\tau}_\nu^l$ of the individual monolayers. As discussed previously, this phase factor depends on the local stacking found at the origin of the supercell and is thus merely an issue of defining the coordinate system. The second reason for the appearance of additional complex phases has physical significance and is not merely an issue of defining coordinate systems. It can be motivated from the perspective of a gauge freedom that arises in the context of the degenerate perturbation theory by which we have formally constructed (\ref{eq:H_model_1}), as explained at the beginning of this section. While the underlying basis states are well defined as our on-site states, they result from independent diagonalizations of the on-site Hamiltonian (\ref{eq:h_on_site_1}), such that each of them carries a global phase that cannot be determined a priori. Notably, the same gauge freedom does not arise if one instead diagonalizes the full moiré Hamiltonian (\ref{eq:hamiltonian_blocks}). This seeming discrepancy can be resolved by deriving two out of the three underlying basis states of (\ref{eq:H_model_1}) from the remaining basis state via crystal symmetry operations ($C_3$ in the present case), such that no independent diagonalizations have to be performed and the relative phases between different basis states are fixed. These additional phases of the basis states acquired under $C_3$ depend on the angular momentum of the specific basis states involved and thereby ultimately on the specific monolayer $\vv{k}$-valley and band indices under investigation. We refer to Ref.~\cite{wang2017interlayer} and Ref.~\cite{ruiz2019interlayer} for more details on such $C_3$-related phases. In particular, Ref.~\cite{ruiz2019interlayer} finds a very similar $3\times3$ Hamiltonian to (\ref{eq:H_model_1}) in terms of a hybridization approach in the extended zone scheme, although constructed for the monolayer K-point, whereas our investigation focuses on the monolayer $\Gamma$-point. One advantage of our approach is that we can numerically evaluate the coupling parameter $t$ by making use of the on-site states and the off-site hopping Hamiltonian within (\ref{eq:hamiltonian_blocks}). This not only determines the overall coupling strength $|t|$, but also intrinsically includes complex phases of $t$ associated with the particular symmetry properties of the monolayer $\vv{k}$-valley and band indices under consideration. This could potentially be of interest for low-symmetry $\vv{k}$-valleys such as the Q-valley, where no exact angular momentum quantum number can be defined.\\
Let us now continue with the analytic evaluation of the Hamiltonian (\ref{eq:H_model_1}). One easily verifies that $H_\mr{m}^\mr{off}$ indeed commutes with $C_3$ of Eq.~(\ref{eq:sym_model_1}). Furthermore, this commutation implies the existence of a common set of eigenvectors of $H_\mr{m}^\mr{off}$ and $C_3$. The corresponding $C_3$ eigenvalues are given by $\lambda_{M_\mr{m}} = -\expii{\frac{2\pi}{3}M_\mr{m}}$ with $M_\mr{m} \in \{-1,0,1\}$, such that $M_\mr{m}$ serves as a quantum number associated with an angular momentum arising from phase modulations of the moiré Bloch states. This can be understood similarly to the previously discussed $C_3$ quantum number of certain high-symmetry monolayer Bloch states, although it now involves coherent phases on the length scale of the supercell. In the given basis, the moiré Bloch states are represented by the eigenvectors of $H_\mr{m}^\mr{off}$, which can be parametrized by the quantum number $M_\mr{m}$:
\begin{equation}
\vv{v}_{M_\mr{m}} = \frac{1}{\sqrt{3}}
\begin{pmatrix}
1 \\
-\lambda_{M_\mr{m}} \\
-(\lambda_{M_\mr{m}})^\ast
\end{pmatrix} = \frac{1}{\sqrt{3}}
\begin{pmatrix}
1 \\
\expii{\frac{2\pi}{3}M_\mr{m}} \\
\expii{\frac{4\pi}{3}M_\mr{m}}
\end{pmatrix} \,.
\label{eq:EV_model_1}
\end{equation}
In real space, these phase modulations correspond to different localization centers of the moiré Bloch states. As mentioned previously, the mapping between a given $M_\mr{m}$ and its real-space localization center depends on additional phases that may enter the Hamiltonian in Eq.~(\ref{eq:H_model_1}) and is provided at the end of this section.
The eigenenergies of $H_\mr{m}^\mr{off}$ describe the magnitude of the moiré band splitting relative to the energy $\varepsilon_\mr{on}$ of the three degenerate on-site basis states. They are given by:
\begin{equation}
\varepsilon_{M_\mr{m}} = (2-3|M_\mr{m}|) \mr{Re}(t) + \sqrt{3} M_\mr{m} \mr{Im}(t) \,.
\label{eq:EV_model_2}
\end{equation}
The fact that $M_\mr{m}$ establishes a relation between real-space localization and energy can already be understood intuitively from the viewpoint of untwisted bilayers, since Fig.~\ref{fig:band_struc_mod_R_1}(a) and (b) show a clear relation between the stacking, i.e., the in-plane displacement, and the energetic position of the highest VB near the $\Gamma$-point. Furthermore, as discussed in Section~\ref{ssec:bands_large_twist_1}, we find only two distinct moiré subbands specifically for R-type, such that $\varepsilon_{M_\mr{m}}$ must contain two degenerate states associated with the larger of the two distinct energy eigenvalues. This, in turn, constrains the hopping parameter to $t = -|t|\expii{\frac{2\pi}{3}n}$ with $n \in \{-1,0,1\}$. The restriction of the hopping parameter to specific phases can also be understood formally within our simple model, since it is a consequence of the $C_2^y$-symmetry. Within our basis convention of Fig.~\ref{fig:merging_figure_1}(a) and (d), this symmetry is satisfied only for R-type, while H-type instead satisfies the $C_2^x$ symmetry. In our minimal basis, spanned by the $\vv{\Gamma}_i$, the $C_2^x$ operation effectively acts like a reflection about the $k_x$-axis and thus does not, by itself, relate different vectors among the $\vv{\Gamma}_i$. However, it can be combined with time-reversal symmetry, which inverts the momentum of our basis states and thereby effectively generates a $C_2^y$ symmetry in terms of related basis states. As a crucial difference to R-type, however, this symmetry operation is anti-unitary due to the anti-unitary time-reversal operator. Consequently, while for R-type the Hamiltonian $H_\mr{m}^\mr{off}$ must satisfy
\begin{equation}
C_2^y H_\mr{m}^\mr{off} (C_2^y)^\dagger = H_\mr{m}^\mr{off} \,,
\label{eq:sym_condition_R}
\end{equation}
for H-type we have
\begin{equation}
C_2^y \left(\hat{K} H_\mr{m}^\mr{off}\right) (C_2^y)^\dagger = H_\mr{m}^\mr{off} \,,
\label{eq:sym_condition_H}
\end{equation}
where $\hat{K}$ denotes the complex conjugation operator. Carrying out these matrix multiplications using (\ref{eq:sym_model_1}) and (\ref{eq:H_model_1}) yields the constraint $\mr{Im}(t) = 0$ only for R-type, while Eq.~(\ref{eq:sym_condition_H}) for H-type is satisfied for general values of $t$. So far, the symmetry analysis of the simple model Hamiltonian (\ref{eq:H_model_1}) is useful for identifying the general structure of the corresponding eigenvalues and eigenvectors, as well as the degeneracy that emerges for R-type. However, as discussed above, we have neglected additional phase factors that might enter the model Hamiltonian and depend on the symmetry properties of the specific on-site band under consideration (in fact, depending on the gauge convention, one can choose to absorb the additional phases into either the model Hamiltonian (\ref{eq:H_model_1}) or the symmetry operations of Eq.~(\ref{eq:sym_model_1})). Numerically we find the $C_3$-associated quantum number $M_0$ of the highest two quasi spin-degenerate valence on-site bands near the monolayer $\Gamma$-point to take the value $M_0 = -1$ for spin up and $M_0 = 1$ for spin down. Furthermore, the hopping parameter $t$ acquires complex phases when switching from the $\mr{K}_\mr{m}$- to the $\mr{K}_\mr{m}\p$-valley (still near the $\Gamma$-point of the monolayer BZ but evaluated at the three equivalent $\mr{K}_\mr{m}\p$- rather than $\mr{K}_\mr{m}$-points). All of these phases can be expressed as unitary transformations that leave the energetically sorted eigenvalues of Eq.~(\ref{eq:EV_model_2}) unchanged, but lead to a permuted order of the associated quantum numbers $M_\mr{m}=-1,0,+1$. However, due to the phase-factor dependence on both the spin index ($\uparrow$, $\downarrow$) and the valley index ($\mr{K}_\mr{m}$, $\mr{K}_\mr{m}\p$), it is cumbersome to capture all of these relations in a simple analytic model.
\begin{table}[t]
\centering
\begin{minipage}[t]{0.48\linewidth}
\centering
\vspace{0pt}
\renewcommand{\arraystretch}{1.2}
\begin{tabular}{c|c|cc|cc|c}
energy & local. & $(\mr{K}_\mr{m}\uparrow)$ & $(\mr{K}_\mr{m}\downarrow)$ & $(\mr{K}_\mr{m}\p\uparrow)$ & $(\mr{K}_\mr{m}\p\downarrow)$ & $\nu\Delta M$ \\ \hline
$\varepsilon_\mr{on}$ & --- & $-1$ & $+1$ & $-1$ & $+1$ & --- \\ \hline
\multirow{2}{*}{$\varepsilon_\mr{B}=\varepsilon_\mr{C}$}
& AB & $+1$ & $0$ & $0$ & $-1$ & $-1$ \\
& BA & $0$ & $-1$ & $+1$ & $0$ & $+1$ \\
$\varepsilon_\mr{A}$ & AABB & $-1$ & $+1$ & $-1$ & $+1$ & $0$ \\ \hline
\multicolumn{1}{c}{} & & \multicolumn{2}{c|}{cycl.} & \multicolumn{2}{c|}{anti-cycl.} &
\end{tabular}
\\[3pt] (a) R-type
\end{minipage}
\hfill
\begin{minipage}[t]{0.48\linewidth}
\centering
\vspace{0pt}
\renewcommand{\arraystretch}{1.2}
\begin{tabular}{c|c|cc|cc|c}
energy & local. & $(\mr{K}_\mr{m}\uparrow)$ & $(\mr{K}_\mr{m}\downarrow)$ & $(\mr{K}_\mr{m}\p\uparrow)$ & $(\mr{K}_\mr{m}\p\downarrow)$ & $\nu\Delta M$  \\ \hline
$\varepsilon_\mr{on}$ & --- & $-1$ & $+1$ & $-1$ & $+1$ & --- \\ \hline
$\varepsilon_\mr{C}$ & AA   & $-1$ & $+1$ & $-1$ & $+1$ & $0$ \\
$\varepsilon_\mr{B}$ & ABBA & $+1$ & $ 0$ & $ 0$ & $-1$ & $-1$ \\
$\varepsilon_\mr{A}$ & BB   & $ 0$ & $-1$ & $+1$ & $ 0$ & $+1$ \\ \hline
\multicolumn{1}{c}{} & & \multicolumn{2}{c|}{cycl.} & \multicolumn{2}{c|}{anti-cycl.} &
\end{tabular}
\\[3pt] (b) H-type
\end{minipage}
\caption{$C_3$-related quantum numbers ($-1,0,+1$) for moiré band splitting near the monolayer $\Gamma$-point, evaluated at $\mr{K}_\mr{m}$ ($\nu=1$) and $\mr{K}_\mr{m}\p$ ($\nu=-1$) of the mBZ for both spin directions separately. Tables (a) and (b) show the results for R- and H-type, respectively. The first row of the results shows $M_0$, corresponding to moiré Bloch states in the on-site approximation (on-site bands), which are delocalized by construction and has the energy $\varepsilon_\mr{on}$. The three subsequent rows show $M_\mr{m}$, corresponding to the three moiré Bloch states (sorted by energy) that result from the subspace in which the resonant moiré off-site hopping is constructed. In general, the coupling gives rise to three energetically split bands that are associated with the three high-symmetry stackings, as specified in the second column. The three corresponding energies, given in the first column, are defined relative to $\varepsilon_\mr{on}$ and can be obtained from Eq.~(\ref{eq:EV_model_2}) with hopping parameters chosen as explained at the end of Appendix Section~\ref{SI:moire_band_splitting_1}. The resulting three energies $\varepsilon_{-1}$, $\varepsilon_{0}$, $\varepsilon_{1}$ are sorted by energy, and we denote the sorted values as $\varepsilon_\mr{A} < \varepsilon_\mr{B} < \varepsilon_\mr{C}$. The last column shows the product $\nu\Delta M$, where $\Delta M = M_\mr{m} - M_0$ (defined modulo $3$ with representatives in the set $\{-1,0,1\}$), which is uniquely correlated with the three high-symmetry localization centers in real space, assigned in the second column. This correlation can be understood by noting that $M_0$ distinguishes the two spin orientations (see first row), while $\nu$ specifies the valley. Specifically, the three values of $M_\mr{m}$ undergo a cyclic permutation when switching from spin up to spin down, whereas they undergo an anti-cyclic permutation when switching the valley index, as indicated in the last row.}
\label{tab:M_mapping_moire_1}
\end{table}\\
Nevertheless, we evaluate the involved phases numerically and summarize the results in Table~\ref{tab:M_mapping_moire_1}. In particular, the discussed mapping of the $M_\mr{m}$ values can still be cast into the form of the simple model Hamiltonian of Eq.~(\ref{eq:H_model_1}) by effectively mapping out the complex phases of the hopping parameter $t$ (as a function of spin and valley index) along with the relation between $M_\mr{m}$ and the real-space localization center of a given moiré Bloch state. Of course, the additional complex phases cannot alter the fact that the hopping parameter $t$ is more strongly constrained by symmetry for R-type than for H-type. However, additional phases compared to the symmetry analysis above (where $t$ is real-valued) now enforce $t_\uparrow = |t| \expi{\pi/3}$ for R-type, while we find $t_\uparrow = |t| \expii{(\pi-\Delta)}$ for H-type, where $\Delta \neq 0$ ensures a lifted degeneracy. Notably, if we switch from the $\mr{K}_\mr{m}$- to the $\mr{K}_\mr{m}\p$-valley (still near the $\Gamma$-point of the monolayer BZ but evaluated at the three equivalent $\mr{K}_\mr{m}\p$- rather than $\mr{K}_\mr{m}$-points), the hopping parameter changes according to $t_\uparrow\p = (t_\uparrow)^\ast \, \expi{\frac{2\pi}{3}}$, which has an impact for H-type but not for R-type, i.e., we have $t_\uparrow\p = t_\uparrow$ only for R-type. Independently of the valley index, switching from the dominant spin-up to the dominant spin-down subspace introduces a constant phase offset, i.e., $t_\downarrow = t_\uparrow \, \expii{\frac{2\pi}{3}}$ and $t_\downarrow\p = t_\uparrow\p \, \expii{\frac{2\pi}{3}}$. These phases, along with the eigenvalues given by Eq.~(\ref{eq:EV_model_2}), result in Table~\ref{tab:M_mapping_moire_1}.
Furthermore, we evaluate the corresponding localization centers numerically, which are given by one of the three high-symmetry stacking regions for each moiré Bloch state. For H-type, this results in a unique mapping between the localization centers and the associated energies of the moiré-split bands, as expected from the VBM modulations of the untwisted bilayer, shown in Fig.~\ref{fig:band_struc_mod_R_1}(a) and (b). For R-type, this relation is more subtle due to the degeneracy associated with the symmetry-related stackings AB and BA. Here, one must specify the valley and spin indices along with the $M_\mr{m}$ value in order to distinguish AB from BA stacking. More generally, the real-space localization can be recovered from $M_\mr{m}$ if one has additional knowledge about the on-site quantum number $M_0$, which was introduced above and is also listed in Table~\ref{tab:M_mapping_moire_1}. In particular, the difference $\Delta M := M_\mr{m}-M_0$ (defined modulo $3$ with representatives in the set $\{-1,0,1\}$) consistently yields $\Delta M = 0$ for AABB (AA) stacking for R-type (H-type). We can use $\Delta M$ to construct phase-adjusted eigenvectors $\vv{v}_{\Delta M}$ according to Eq.~(\ref{eq:EV_model_1}). By means of a Fourier transformation with respect to the involved momenta of the on-site basis states ($C_3$ rotations of $\vv{K}_\mr{m}$ and $\vv{K}_\mr{m}\p$), we obtain first-order Fourier components of the moiré Bloch states in real space:
\begin{equation}
\Psi_{\vv{K}_\mr{m}^\nu,\Delta M}(\vv{r}) = \frac{1}{\sqrt{A_\mr{m}}} \frac{1}{\sqrt{3}} \left(
  \expi{\vv{K}_\mr{m}^\nu \cdot \vv{r}}
+ \expi{(C_3\vv{K}_\mr{m}^\nu \cdot \vv{r} - \frac{2\pi}{3}\Delta M)}
+ \expi{((C_3)^2\vv{K}_\mr{m}^\nu \cdot \vv{r} - \frac{4\pi}{3}\Delta M)} \right) \,.
\label{eq:WF_real_space_1}
\end{equation}
Here, $A_\mr{m}$ denotes the area of the moiré supercell on which the wave function $\Psi_{\vv{K}_\mr{m}^\nu,\Delta M}(\vv{r})$ is taken to be normalized. We introduced the superscript $\nu$ within $\vv{K}_\mr{m}^\nu$ to distinguish between the $\mr{K}_\mr{m}$-valley ($\nu = 1$) and the $\mr{K}_\mr{m}\p$-valley ($\nu = -1$). The resulting wave functions of Eq.~(\ref{eq:WF_real_space_1}) are $C_3$-symmetric up to phase factors. However, a spatial inversion, which may be represented by substituting $\nu \rightarrow -\nu$, leaves only the wave function associated with $\Delta M = 0$ invariant. The remaining two wave functions switch roles, such that we conclude that $\nu \rightarrow -\nu$ is equivalent to $\Delta M \rightarrow -\Delta M$. Thus, we can finally identify the product $\nu\Delta M$ as a quantum number that encodes real-space localization. The values $\nu\Delta M = 0, 1, -1$ (in this order) correspond to AABB, BA, and AB stacking for R-type, and AA, BB, and ABBA stacking for H-type, as shown in the last column of Table~\ref{tab:M_mapping_moire_1}.

\section{Smoothening the edge of the interlayer hopping region $\widetilde{\mr{BZ}}$}
\label{SI:decay_function_1}
For a generic vector $\vv{k}$ of the monolayer BZ (more precisely, $\mr{mBZ}_\mr{ext}$), we find three interlayer hopping momenta $\vv{q} = \vv{k} + \vv{G}_\mr{b}$ that lie inside the enlarged $\widetilde{\mr{BZ}}$, as illustrated in Fig.~\ref{fig:scheme}(d). In this figure, two of the resulting $\vv{q}$ are explicitly indicated by a blue infill of their corresponding moiré cells. The third hopping process is the trivial on-site hopping, where the interlayer hopping momentum is identical to the considered (quasi) crystal momentum, i.e., $\vv{q} = \vv{k}$. As briefly mentioned at the end of Section~\ref{ssec:interpolation_scheme_1}, the technical issue arises of how to deal with edge cases encountered for momenta $\vv{k}$ close to the $\Gamma$-point. Geometrically, one easily verifies that, for such momenta, the six corresponding non-trivial interlayer hopping momenta, denoted $\vv{q}_i$ with $i=1,2,\ldots,6$ in the following, all lie very close to the edge of $\widetilde{\mr{BZ}}$. Thus, in order to avoid nonphysical discontinuities near the $\Gamma$-point, we should not discard four out of these six $\vv{q}_i$ a priori merely to maintain the generic \textit{rule} of three hopping processes in total. Since we are essentially dealing with a discrete Fourier transform and the (formally periodic) region $\widetilde{\mr{BZ}}$, one naturally expects weighting factors for equivalent points of $\widetilde{\mr{BZ}}$. Thus, each corner of $\widetilde{\mr{BZ}}$ should be associated with a weighting factor of $1/3$, while each remaining edge point should be associated with a weighting factor of $1/2$. This, however, raises the question of how to implement such weighting factors in practice, since one certainly cannot rely on any criterion that checks for an exact match of $\vv{q}_i$ lying on an edge or a corner of $\widetilde{\mr{BZ}}$. We resolve these issues by introducing a decay function $f(\vv{q}_i)$, accompanied by a weighting that depends on the number and amount of contributing points within the region in which $f(\vv{q}_i)$ has not yet fully decayed. In the following, we describe this approach in more detail.\\
In general, the goal is to derive a set of seven weights $w_i$ with $i=0,1,\ldots,6$, corresponding to the single moiré on-site hopping process as well as the six moiré off-site hopping processes to the six nearest neighbors of $\vv{k}$, constructed as $\vv{k} + \vv{G}_\mr{m}$. The corresponding interlayer hopping momenta are denoted $\vv{q}_i$, as mentioned previously. The weights $w_i$ must satisfy the normalization constraint $\sum_{i=0}^6 w_i = 3$, in accordance with the prefactor $\frac{1}{3}$ of the interlayer hopping matrix elements in (\ref{eq:h_inter_moire_1}). For the single moiré on-site hopping process, it is ensured that $\vv{q}_0 = \vv{k} \in \mr{mBZ}_\mr{ext}$ and thus $\vv{q}_0$ lies well inside $\widetilde{\mr{BZ}}$. Therefore, we can trivially assign the weight $w_0 = 1$. For the remaining weights with $i=1,\ldots,6$, each individual weight should scale proportionally to the value of the decay function $f(\vv{q}_i) \in [0,1]$. The decay function should not change the interpolation of hopping matrix elements well inside $\widetilde{\mr{BZ}}$ and thus takes the value $1$ in its interior. By contrast, outside of $\widetilde{\mr{BZ}}$ the function should smoothly approach zero as the distance to the edge of $\widetilde{\mr{BZ}}$ increases. We will motivate an analytic form for this decay at the end of the current section, but for now simply absorb it into the quantity $\tilde{f}(\Delta q_i)$, where $\Delta q_i$ is the distance of $\vv{q}_i$ to the edge of $\widetilde{\mr{BZ}}$. The considerations so far can be summarized as:
\begin{equation}
f(\vv{q}_i) =
\begin{cases}
1 \,, & \text{if } \vv{q}_i \in \widetilde{\mr{BZ}} \\
\tilde{f}(\Delta q_i) \,, & \text{if } \vv{q}_i \notin \widetilde{\mr{BZ}} \,.
\end{cases}
\end{equation}
Using this function together with the normalization constraint for the weights, we find:
\begin{equation}
w_i = \frac{2 f(\vv{q}_i)}{\sum_{j=1}^6 f(\vv{q}_j)} \,,\quad\text{for}\quad i=1,\ldots,6 \,.
\end{equation}
Numerically, we find that the specific form of the remaining decay function $\tilde{f}(\Delta q)$ only mildly affects the resulting electronic properties near the monolayer $\Gamma$-point, as long as the continuity constraints $\tilde{f}(0) = 1$ and $\tilde{f}\p(0) = 0$ are satisfied. Nevertheless, we can take a physically motivated approach in order to derive a simple analytic form for $\tilde{f}(\Delta q)$. As discussed previously, especially near the monolayer $\Gamma$-point, moiré off-site hopping is dominated by $pp$-hopping between adjacent chalcogen layers. Furthermore, as is evident, for example, from the SK parametrization provided in Section~\ref{SI:SK_pp_1}, the dominant part of this interlayer hopping is given by the $\sigma$-bonding contribution. Thus, in real space we are schematically concerned with hopping matrix elements of the form
\begin{equation}
h^\mr{tb}(\vv{r}) = V_{pp\sigma}(r) \frac{d^2}{r^2+d^2} \,,
\end{equation}
where $\vv{r} = [x,y]^\mr{T}$ is the in-plane component of the interlayer hopping vector and $d$ is the interlayer distance. We consider a simplified exponential decay for the SK parameter, i.e., $V_{pp\sigma}(r) \sim \expr{-\gamma r}$, where the exponential decay is implemented with respect to $r$ rather than $\sqrt{r^2+d^2}$. Using polar coordinates for the Fourier transform, the angular part can be evaluated, and for the radial part there remains an integral over the Bessel function $J_0(qr)$ of zeroth order, also known as the Hankel transform of zeroth order:
\begin{equation}
h^\mr{tb}(q) \sim \int_0^\infty \frac{\expr{-\gamma r}}{r^2+d^2} J_0(qr)\, r \mr{d}r \,.
\label{eq:hankel_trafo_1}
\end{equation}
The large-$q$ behavior of $h^\mr{tb}(q)$ is determined by the behavior of the integrand for small $r$. A Taylor expansion around $r=0$ up to quadratic order yields:
\begin{equation}
\frac{\expr{-\gamma r}}{r^2+d^2} = \frac{1}{d^2} - \frac{\gamma}{d^2} r + \left( \frac{\gamma^2}{2d^2} - \frac{1}{d^4} \right) r^2 + \mathcal{O}(r^3) \,.
\label{eq:taylor_1}
\end{equation}
If we were to use $V_{pp\sigma}(\sqrt{r^2+d^2}) = \expr{-\gamma\sqrt{r^2+d^2}}$ instead, we would obtain a Taylor expansion containing only even powers of $r$. In that case, the Hankel transform (\ref{eq:hankel_trafo_1}) would yield an exponential tail for large $q$. However, our aim is not to reproduce the strict large-$q$ asymptotics of the interlayer hopping, but rather to obtain a physically motivated decay profile over the intermediate-$q$ range relevant to our model. We therefore employ the simplified radial dependence $\expr{-\gamma r}$, motivated by the approximation $\sqrt{r^2+d^2} \approx r$ for intermediate lateral separations that are nevertheless large compared to the interlayer distance $d$. Thus, we keep the expansion (\ref{eq:taylor_1}) and now consider its Hankel transform according to (\ref{eq:hankel_trafo_1}). For polynomials, it is known that only terms with an odd power of $r$ yield a non-vanishing Hankel transform that scales as $q^{-(n+2)}$, where $n$ is the corresponding odd exponent. Given this property of the Hankel transform, the leading term in (\ref{eq:taylor_1}) is the linear term $-\frac{\gamma}{d^2} r$, such that the resulting tail scales as $h^\mr{tb}(q) \sim q^{-3}$. Given this large-$q$ tail behavior, as well as the continuity constraints mentioned above, a natural form of the remaining decay function is given by:
\begin{equation}
\tilde{f}(\Delta q) = \frac{1}{1 + \left(\frac{\Delta q}{\Delta q_0}\right)^3} \,.
\end{equation}
In addition to the constraints $\tilde{f}(0) = 1$ and $\tilde{f}\p(0) = 0$, this function also ensures continuity of the second derivative through $\tilde{f}\pp(0) = 0$. The function depends on a single free parameter $\Delta q_0$, which can be interpreted as the distance from the edge of $\widetilde{\mr{BZ}}$ at which the decay function reaches the value $\frac{1}{2}$. We find that a value of $\Delta q_0 = \SI{1.5}{\per\nano\meter}$ provides a good compromise between a smooth decay that avoids discontinuities near the monolayer $\Gamma$-point and a sufficiently fast decay such that other regions of the monolayer BZ are not altered significantly beyond the physically meaningful stacking dependence intrinsic to our interpolation scheme.

\section{Density functional theory calculations}
\label{SI:DFT_W90_1}
Density functional theory (DFT) calculations for bilayer \ce{MoSe2} were performed using \textsc{Quantum Espresso}~\cite{giannozzi_quantum_2009, giannozzi_advanced_2017}. We apply the generalized gradient approximation (GGA) by Perdew, Burke, and Ernzerhof (PBE)~\cite{perdew_generalized_1996, perdew_generalized_1997} and use optimized norm-conserving Vanderbilt pseudopotential~\cite{van_setten_pseudodojo_2018} at a plane-wave cutoff of $80$~Ry. Spin-orbit coupling is taken into account by performing noncollinear DFT calculations and using fully relativistic pseudopotentials. Uniform meshes (including the $\Gamma$-point) with $12\times12\times1$ $\vv{k}$-points are combined with a Fermi-Dirac smearing of $5$~mRy.
For each stacking we use a fixed lattice constant of a = $\SI{3.29}{\angstrom}$ and a cell height of at least $\SI{35}{\angstrom}$. Structural relaxations were performed until the forces were smaller than $\SI{0.02}{\electronvolt\per\angstrom}$. The D3 Grimme method~\cite{GrimmeD3} is used to include van-der-Waals corrections. We utilize the Wannier90 package~\cite{pizzi_wannier90_2020} to construct the lattice Hamiltonian of Eq.~(\ref{eq:h_bi_1}) in a 44-dimensional localized basis of Wannier orbitals including spin (d$_{z^2}$, d$_{xz}$, d$_{yz}$, d$_{x^2-y^2}$, and d$_{xy}$ for Mo, respectively, p$_x$, p$_y$ and p$_z$ for Se) from the DFT results.

\bibliography{refs_1}

\end{document}